\pdfoutput=1

\documentclass[reprint,aps,prmaterials,superscriptaddress,nofootinbib,floatfix]{revtex4-2}

\newif\ifSIseparate
\SIseparatetrue  %
\usepackage{graphicx}
\usepackage{amsmath,amssymb}
\usepackage{booktabs}
\newcommand{\arraybackslash}{\let\\\tabularnewline}
\usepackage{multirow}
\usepackage{xcolor}
\usepackage{tikz}
\usetikzlibrary{positioning,arrows.meta,fit,calc,backgrounds}



\newcommand{\rSCAN}{r$^2$SCAN}
\newcommand{\TC}{gen$-$TC3}
\newcommand{\trMDS}{MDS native}
\newcommand{\trNTC}{native~$H$\,+\,\TC}
\newcommand{\trR}{\rSCAN\,+\,MDS}
\newcommand{\trRTC}{\rSCAN\,+\,\TC}
\newcommand{\at}{\,at.\%}
\newcommand{\nElements}{21}
\newcommand{\elListText}{Ag, Al, Au, Cu, Hf, Ir, Mo, Nb, Ni, Os, Pd, Pt, Re, Ru, Ta, Ti, V, W, Y, Zn and Zr}
\newcommand{\nRefNoData}{54}

\newcommand{\refPendingText}{Ag--Zn, Mo--Ru and Pd--Zn}
\newcommand{\refNoGasText}{Ag--W and V--Zn}
\newcommand{\elSgteText}{Ag, Ir, Os, Pd, Pt, Re, Ru and Zn}
\newcommand{\elSgteShort}{Ag, Ir, Os, Pd, Pt, Re, Ru, Zn}

\newcommand{\meltLowWordLc}{fourteen}
\newcommand{\meltHighWord}{seven}
\newcommand{\meltHighNames}{Zn, V, Ru, Ni, Os, Cu and Al}
\newcommand{\meltHighText}{Zn (\dTmZn\,K), V (\dTmV\,K), Ru (\dTmRu\,K), Ni (\dTmNi\,K), Os (\dTmOs\,K), Cu (\dTmCu\,K) and Al (\dTmAl\,K)}
\newcommand{\meltLowRange}{\dTmAg\,K (Ag) to \dTmPt\,K (Pt)}
\newcommand{\TmAgWithin}{3}
\newcommand{\elPotcarText}{Ag\_pv, Al, Au, Cu\_pv, Hf\_sv, Ir, Mo\_sv, Nb\_sv, Ni\_pv, Os\_pv, Pd\_pv, Pt\_pv, Re\_pv, Ru\_sv, Ta\_pv, Ti\_sv, V\_sv, W\_sv, Y\_sv, Zn and Zr\_sv}
\newcommand{\potCutLo}{202.6}
\newcommand{\potCutHi}{368.6}
\newcommand{\auditMdTraj}{1{,}068}
\newcommand{\elLateOr}{Ag, Ir, Os, Pd, Pt, Re, Ru or Zn}
\newcommand{\nPairs}{210}
\newcommand{\nTDB}{780}
\newcommand{\nYPairs}{20}
\newcommand{\nMDJobs}{63}
\newcommand{\nTDBfour}{190}
\newcommand{\nEquilibria}{15{,}121{,}477}
\newcommand{\nTieLines}{781{,}779}

\newcommand{\pctHullCorrected}{0.22}
\newcommand{\nUnverified}{18}

\newcommand{\maxDxIdeal}{7.5\times10^{-12}}
\newcommand{\nRefPairs}{148}

\newcommand{\nRefEq}{5{,}289{,}899}
\newcommand{\nRefUnverified}{295}
\newcommand{\nRefMinicalphad}{55}
\newcommand{\nRefDatasets}{151}
\newcommand{\nRefPycalphad}{93}
\newcommand{\nRefNotLB}{60}
\newcommand{\maeMain}{116}
\newcommand{\maeNative}{281}

\newcommand{\maeMainAll}{111}
\newcommand{\nMaeElements}{20}

\newcommand{\nSolSol}{67}
\newcommand{\nContrast}{116}
\newcommand{\nContrastCompound}{49}
\newcommand{\unaryMin}{$-$222}
\newcommand{\unaryMax}{+297}
\newcommand{\mixMin}{$-$592}
\newcommand{\mixMax}{+470}
\newcommand{\totMin}{$-$377}
\newcommand{\totMax}{+631}
\newcommand{\totMAE}{165}
\newcommand{\unaryMAE}{115}
\newcommand{\mixMAE}{151}
\newcommand{\nOpposite}{39}
\newcommand{\nCrossings}{84}
\newcommand{\maxCrossingDev}{0.05}

\newcommand{\nSolidPts}{816}
\newcommand{\nSolidUsed}{617}
\newcommand{\nLiquidPts}{84}
\newcommand{\ftLambda}{19.52}
\newcommand{\ftChi}{45.0}
\newcommand{\ftN}{45}
\newcommand{\ftNorm}{4.39}
\newcommand{\ftMaxRes}{2.96}
\newcommand{\ftTerms}{100}
\newcommand{\ftUnaryTerms}{84}
\newcommand{\ftExcessTerms}{16}
\newcommand{\ftPerTerm}{0.44}
\newcommand{\ftExcessPairs}{6}

\newcommand{\eptMain}{1.38}
\newcommand{\eptMainMeV}{14}
\newcommand{\eptNative}{2.98}

\newcommand{\eptN}{25}
\newcommand{\qNormMain}{4.39}
\newcommand{\qNormNative}{7.57}
\newcommand{\lcPairs}{139}
\newcommand{\lcN}{377}
\newcommand{\lcRscan}{325}
\newcommand{\lcGGA}{52}

\newcommand{\lcConvex}{87}
\newcommand{\lcRmsMed}{1.9}
\newcommand{\lcRmsMax}{9.0}

\newcommand{\lcStable}{371}
\newcommand{\lcNever}{6}
\newcommand{\lcMatched}{181}

\newcommand{\lcMatchedNeverText}{every matched compound appears}
\newcommand{\lcWithin}{19}
\newcommand{\lcEarly}{136}
\newcommand{\lcEarlyThree}{78}
\newcommand{\lcHigh}{26}
\newcommand{\lcMedian}{$-$246}

\newcommand{\lcLiqThreeN}{8}
\newcommand{\lcLLn}{96}
\newcommand{\lcLLmed}{$-$374}

\newcommand{\lcLLmedAbs}{374}
\newcommand{\lcLLdir}{below}
\newcommand{\lcTraces}{520}
\newcommand{\lcUnver}{747}

\newcommand{\lcRefractoryN}{9}

\newcommand{\lcscMatched}{181}

\newcommand{\lcscWithin}{48}
\newcommand{\lcscEarly}{75}
\newcommand{\lcscHigh}{58}
\newcommand{\lcscMedian}{$-$27}

\newcommand{\lcscLLmed}{$-$179}

\newcommand{\nLeftOutDiffusive}{175}
\newcommand{\nLeftOutEnergy}{8}

\newcommand{\nLeftOutTransformed}{11}

\newcommand{\dTmAg}{$-$2}

\newcommand{\dTmAl}{+248}

\newcommand{\dTmCu}{+185}

\newcommand{\dTabHf}{+34}

\newcommand{\dTmNi}{+166}

\newcommand{\dTmOs}{+182}

\newcommand{\dTmPt}{$-$242}

\newcommand{\dTmRu}{+99}

\newcommand{\dTabTi}{$-$60}

\newcommand{\dTmV}{+82}

\newcommand{\TabY}{1{,}563}
\newcommand{\dTabY}{$-$188}

\newcommand{\dTmZn}{+22}

\newcommand{\dTabZr}{$-$9}
\newcommand{\pycGdev}{8\times10^{-4}}
\newcommand{\pycNtdb}{780}
\newcommand{\pycLCdev}{2\times10^{-4}}
\newcommand{\pycNlc}{520}
\newcommand{\pycNlcNfp}{659}
\newcommand{\pycLCdevNfp}{1\times10^{-3}}

\newcommand{\tcRaiseMax}{319}
\newcommand{\tcLowerList}{Zn}
\newcommand{\tcLowerMax}{25}
\newcommand{\tcLowerWord}{that}
\newcommand{\rLowerList}{Ni, Pd and Pt}
\newcommand{\ciMedMelt}{53}

\newcommand{\TgridMAE}{49}

\newcommand{\nMainWithInv}{140}
\newcommand{\ctNbTiU}{$-$119}
\newcommand{\ctNbTiM}{+122}
\newcommand{\ctNbTiTot}{+4}
\newcommand{\ctCuNiU}{+167}
\newcommand{\ctCuNiM}{$-$28}

\newcommand{\lcNiTiTop}{375}

\newcommand{\lcAlNiTop}{517}
\newcommand{\lcAlNiTopOurs}{1{,}436}

\newcommand{\lcNbNiThreeTop}{309}

\newcommand{\lcNbNiMuTop}{227}

\newcommand{\lcNamedMissingText}{Of the compounds named after an assessed phase, $\theta'$ (Al$_{2}$Cu) (Al--Cu), Pd$_{2}$Zn (Pd--Zn) and PdZn$_{2}$ (Pd--Zn) are missing from this set, because their assessed diagrams do not show those phases.}
\newcommand{\lcNiTiOffThree}{12}
\newcommand{\lcNiTiOffOne}{2}
\newcommand{\lcNiTiOffTwo}{5}
\newcommand{\lcTiNiTopOurs}{890}
\newcommand{\lcTiNiTopRef}{1{,}578}
\newcommand{\lcTiTwoNiTopOurs}{681}
\newcommand{\lcTiTwoNiTopRef}{1{,}258}
\newcommand{\lcMoTiTop}{2{,}203}
\newcommand{\lcRefLow}{481}
\newcommand{\lcRefHigh}{2{,}203}
\newcommand{\lcRefNames}{TiMo$_{3}$, TaMo, VMo}
\newcommand{\lcLLNiTi}{675}
\newcommand{\lcLLNiTiRef}{1{,}215}

\newcommand{\lcLLMoTi}{1{,}567}
\newcommand{\lcLLMoTiRef}{1{,}941}
\newcommand{\lcAssessedTot}{387}
\newcommand{\lcAssessedHit}{181}
\newcommand{\lcAssessedNear}{239}

\newcommand{\lcStableFromLowText}{all of them}

\newcommand{\lcLiqN}{81}
\newcommand{\lcLiqDeeper}{74}
\newcommand{\lcLiqDiffMed}{10.1}
\newcommand{\lcLiqOursMed}{$-$19.1}
\newcommand{\lcLiqRefMed}{$-$8.0}
\newcommand{\lcEfN}{182}
\newcommand{\lcEfDiffMed}{2.8}

\newcommand{\lcLiqAlNi}{$-$58}
\newcommand{\lcLiqAlNiRef}{$-$32}
\newcommand{\lcLiqNbNi}{$-$23}
\newcommand{\lcLiqNbNiRef}{$-$22}
\newcommand{\lcLiqMoTi}{$-$10}
\newcommand{\lcLiqMoTiRef}{$-$1}
\newcommand{\ftYshift}{188}
\newcommand{\ftTracedK}{0.42}
\newcommand{\ftTracedX}{7\times10^{-4}}
\newcommand{\ftTracedN}{45}
\newcommand{\ftNpure}{25}
\newcommand{\ftNbinT}{9}
\newcommand{\ftNbinX}{11}
\newcommand{\ftExcessList}{Au--Mo: liquid, fcc, bcc; Au--Ni: fcc, liquid; Au--V: liquid, fcc, bcc; Mo--Ti: bcc, hcp, liquid; Ti--V: liquid, bcc; Ti--W: bcc, hcp, liquid}
\newcommand{\ftArtAuFT}{25--44}
\newcommand{\ftArtAuFP}{6--16}
\newcommand{\ftArtAlFT}{78--87}
\newcommand{\ftArtAlFP}{42--63}
\newcommand{\nUpperLimit}{19}
\newcommand{\limPdN}{19}
\newcommand{\limHi}{5{,}500}
\newcommand{\limPdT}{5{,}558}
\newcommand{\znBccTop}{448}
\newcommand{\znBccDiff}{497}
\newcommand{\atomsMin}{84}
\newcommand{\atomsMax}{256}
\newcommand{\lcCongN}{67}
\newcommand{\lcScale}{0.90}

\newcommand{\lcCongOneMed}{$-$282}

\newcommand{\lcCongOneMAE}{389}
\newcommand{\lcCongOneWithin}{8}

\newcommand{\lcCongScMed}{$-$94}

\newcommand{\lcCongScMAE}{292}
\newcommand{\lcCongScWithin}{12}

\newcommand{\lcCongScFtN}{67}
\newcommand{\lcCongScFtMed}{$-$1}

\newcommand{\lcCongScFtMAE}{201}

\newcommand{\lcFstarN}{67}
\newcommand{\lcFstarMed}{0.89}
\newcommand{\lcFstarQlo}{0.79}
\newcommand{\lcFstarQhi}{0.97}
\newcommand{\lcFstarBelow}{7}
\newcommand{\lcFstarAbove}{12}
\newcommand{\lcRatioN}{67}
\newcommand{\lcRatioH}{0.88}
\newcommand{\lcRatioG}{0.62}
\newcommand{\lcRatioHlo}{0.64}
\newcommand{\lcRatioHhi}{1.03}
\newcommand{\lcRatioGlo}{0.43}
\newcommand{\lcRatioGhi}{0.76}
\newcommand{\lcSxsNeg}{59}
\newcommand{\lcSxsMed}{$-$4.9}
\newcommand{\lcscftLambda}{49.69}
\newcommand{\lcscftChi}{24.9}
\newcommand{\lcscftN}{25}
\newcommand{\lcscftNorm}{3.14}

\newcommand{\lcscftPairs}{139}

\newcommand{\lcFtTmAu}{199}
\newcommand{\mdJobs}{6}
\newcommand{\mdLiqRuns}{16}
\newcommand{\mdLiqRms}{0.74}

\newcommand{\mdSolidPts}{9}

\newcommand{\mdTmNb}{2{,}586}
\newcommand{\mdTmNi}{1{,}894}

\newcommand{\mdDTmNb}{$-$156}
\newcommand{\mdDTmNi}{+166}
\newcommand{\mdThreeRtwo}{$-$8.0}
\newcommand{\mdThreeGfNoRtwo}{$-$26.7}
\newcommand{\mdThreeRuns}{13}
\newcommand{\mdThreeGf}{$-$36.0}

\newcommand{\mdThreeSf}{$-$0.6}
\newcommand{\mdThreeMP}{$-$28.2}

\newcommand{\mdMuRtwo}{$-$6.0}
\newcommand{\mdMuGfNoRtwo}{$-$17.4}
\newcommand{\mdMuRuns}{13}
\newcommand{\mdMuGf}{$-$25.2}

\newcommand{\mdMuSf}{$-$0.3}
\newcommand{\mdMuMP}{$-$19.9}

\newcommand{\mdThreeMelt}{1{,}965}

\newcommand{\mdNbInNi}{1.0}

\newcommand{\mdHullNbInNi}{0.008}

\newcommand{\mdRefThreeMelt}{1{,}675}

\newcommand{\mdRefNbInNi}{12.4}

\newcommand{\mdFtThreeMelt}{1{,}689}

\newcommand{\mdDLMuThree}{+70}
\newcommand{\mdDNbLMu}{$-$6}
\newcommand{\mdDNiLThree}{$-$214}

\newcommand{\mdInvLo}{$-$214}
\newcommand{\mdInvHi}{+70}
\newcommand{\mdNbSideMax}{70}
\newcommand{\mdNiEutLow}{214}

\newcommand{\mdLiqTlo}{1{,}565}
\newcommand{\mdLiqThi}{2{,}722}
\newcommand{\mdUnverText}{one unverified point}
\newcommand{\mdFtLowMin}{82}
\newcommand{\mdFtLowMax}{399}
\newcommand{\mdFtDropMin}{119}
\newcommand{\mdFtDropMax}{185}
\newcommand{\mdFtTmNb}{2{,}735}
\newcommand{\mdFtTmNi}{1{,}733}
\newcommand{\mdFtThreeTarget}{1{,}675}
\newcommand{\mdFtThreeStart}{1{,}912}
\newcommand{\mdFtThreeB}{+1.93}
\newcommand{\mdFtThreeOff}{14}
\newcommand{\mdMuMelt}{1{,}563}
\newcommand{\mdMuGap}{0.1}
\newcommand{\mdHullMuMelt}{1{,}341}

\newcommand{\mdGdevMin}{2.6}
\newcommand{\mdGdevMax}{4.7}
\newcommand{\mdGhullMax}{4.0}

\newcommand{\pnRef}{148}
\newcommand{\pnCommon}{148}

\newcommand{\pnAvailSix}{139}
\newcommand{\pnAvailSeven}{210}

\newcommand{\pnAvailTwelve}{148}

\newcommand{\pnNSix}{96}

\newcommand{\pnBeatSeven}{40}
\newcommand{\pnBeatNSeven}{139}

\newcommand{\pnCLiqMedOne}{183}
\newcommand{\pnCSolOne}{42.4}

\newcommand{\pnCDOne}{0.73}
\newcommand{\pnCDBeatOne}{25}

\newcommand{\pnCLiqMedTwo}{172}

\newcommand{\pnCLiqMedThree}{165}
\newcommand{\pnCSolThree}{38.2}

\newcommand{\pnCDThree}{0.68}

\newcommand{\pnCLiqMedFour}{280}
\newcommand{\pnCSolFour}{25.6}

\newcommand{\pnCDFour}{0.64}

\newcommand{\pnCLiqMedFive}{240}

\newcommand{\pnCLiqMedSeven}{278}
\newcommand{\pnCSolSeven}{10.9}

\newcommand{\pnCDSeven}{0.50}
\newcommand{\pnCDBeatSeven}{97}
\newcommand{\pnCDBeatNSeven}{148}

\newcommand{\pnCLiqMedEight}{235}

\newcommand{\pnCLiqMedNine}{200}

\newcommand{\pnCDNine}{0.43}

\newcommand{\pnPwTwoOneBetter}{81}
\newcommand{\pnPwTwoOneWorse}{63}
\newcommand{\pnPwTwoOneN}{146}

\newcommand{\pnPwNineEightBetter}{90}
\newcommand{\pnPwNineEightWorse}{49}
\newcommand{\pnPwNineEightN}{139}

\newcommand{\progA}{Cu--Ni}
\newcommand{\progB}{Ti--W}
\newcommand{\progC}{Al--Nb}
\newcommand{\pnCuNiGapSeven}{675}
\newcommand{\pnCuNiGapRef}{642}
\newcommand{\pnTiWGapSeven}{1{,}939}
\newcommand{\pnTiWGapRef}{1{,}492}
\newcommand{\dfNoHull}{52}
\newcommand{\dfTenAll}{0.42}
\newcommand{\dfCap}{5}

\newcommand{\dfFitNineBefore}{0.43}
\newcommand{\dfFitNineAfter}{0.19}

\newcommand{\dfFitElevenBefore}{0.45}
\newcommand{\dfFitElevenAfter}{0.23}
\newcommand{\dfFitScopeText}{each of the 148 pairs it changes in panel~9 and each of the 65 it changes in panel~11}
\newcommand{\dfKeptText}{In one pair of panel~11 no fit that passes the checks comes closer, and the diagram stays as it was.}
\newcommand{\dfCfirstText}{it is the one kept for Pd--Ti in panel~9 and for Al--Re, Hf--Ni, Ni--Y, Pd--Ti, Ru--Zr and V--Zr in panel~11}
\newcommand{\dfTwiceNine}{62}
\newcommand{\dfTwiceEleven}{46}
\newcommand{\dfNopureNine}{48}
\newcommand{\dfNopureEleven}{40}

\newcommand{\genScale}{0.5}
\newcommand{\sconfScale}{0.8}
\newcommand{\gwN}{201}
\newcommand{\gwT}{298}
\newcommand{\gwNu}{5}
\newcommand{\gwBarrier}{4}
\newcommand{\gwRmsGen}{3.5}
\newcommand{\gwRmsVacf}{3.7}
\newcommand{\gwRmsMid}{0.37}
\newcommand{\gwMaxMid}{0.63}
\newcommand{\gwBestW}{0.52}

\newcommand{\gwQGen}{+0.26}
\newcommand{\gwQVacf}{$-$0.29}
\newcommand{\gwQMid}{$-$0.01}
\newcommand{\gwQTlo}{100}
\newcommand{\gwQThi}{2{,}000}
\newcommand{\ljN}{15}
\newcommand{\ljRuns}{5}

\newcommand{\ljDenseN}{11}

\newcommand{\ljMaeScaled}{1.0}
\newcommand{\ljMaeFull}{2.0}
\newcommand{\ljMaxScaled}{3.7}

\newcommand{\ljFullBetterN}{3}

\newcommand{\ljRhoLo}{0.70}
\newcommand{\ljRhoHi}{0.88}
\newcommand{\ljTLo}{0.72}
\newcommand{\ljTHi}{1.99}
\newcommand{\fpN}{148}
\newcommand{\fpDA}{0.285}
\newcommand{\fpDB}{0.236}
\newcommand{\fpGA}{4.4}
\newcommand{\fpGB}{4.2}
\newcommand{\fpMoveN}{115}
\newcommand{\fpDAmove}{0.135}
\newcommand{\fpDBmove}{0.134}
\newcommand{\fpCBsame}{115}
\newcommand{\fpHostSD}{35}
\newcommand{\fpLSdiff}{2.6}
\newcommand{\fpMoOurs}{25.3}
\newcommand{\fpWOurs}{34.7}
\newcommand{\fpMoAss}{26.5}
\newcommand{\fpWAss}{32.6}
\newcommand{\fpMoSgte}{11.6}
\newcommand{\fpWSgte}{14.8}
\newcommand{\codeLines}{60{,}000}

\newcommand{\msTwoPointN}{154}
\newcommand{\msPhaseN}{630}
\newcommand{\nLatePairs}{132}
\newcommand{\nUnreviewedPairs}{74}
\newcommand{\fixLaterN}{16}
\newcommand{\fixLaterGroups}{5}
\newcommand{\borrowSigma}{6.6}

\newcommand{\cmNSix}{44}
\newcommand{\cmPairsSix}{26}
\newcommand{\cmLambdaSix}{2.2}
\newcommand{\cmChiSix}{43.3}
\newcommand{\cmNormSix}{25.9}

\newcommand{\cmNeighSix}{49}

\newcommand{\cmElemN}{35}
\newcommand{\cmElemShiftAbsMed}{59}
\newcommand{\cmElemShiftQlo}{$-$68}
\newcommand{\cmElemShiftQhi}{$-$14}
\newcommand{\cmElemShiftMax}{97}
\newcommand{\cmStartMed}{189}
\newcommand{\agMeshN}{51}
\newcommand{\agOldFccHcpMeV}{15}
\newcommand{\agFccHcpMeV}{3}
\newcommand{\agLimN}{12}
\newcommand{\YhcpLowA}{73}
\newcommand{\YhcpLowB}{50}
\newcommand{\YabDH}{$-$0.4}
\newcommand{\YabDS}{$-$0.3}
\newcommand{\YfccStepE}{131}
\newcommand{\YfccStepS}{22.1}
\newcommand{\YfccNextE}{47}
\newcommand{\YfccNextS}{5.4}
\newcommand{\xCap}{3.8}
\newcommand{\xCapAtN}{17}

\newcommand{\xRefitText}{the fcc and hcp phases of Al, the bcc and fcc phases of Zn and the bcc phases of Ag and Pd}
\newcommand{\xRefitMaxDG}{24}
\newcommand{\xDefText}{Nb, Pt, Re and Ta}
\newcommand{\xDefMax}{0.7}
\newcommand{\xDefEl}{Ta}
\newcommand{\xDefTo}{330}
\newcommand{\YmeltOtherText}{1{,}007\,K (\trMDS), 1{,}379\,K (\trNTC) and 1{,}555\,K (\trR)}
\newcommand{\YmeltPub}{1{,}795}

\newcommand{\mdTenPairsWord}{67}
\newcommand{\mdRunPairsWord}{56}

\newcommand{\mdSubstText}{Materials Project lacks three phases of the assessments, which run on its cells of other compounds with the same structure. Nb--Re's $\chi$ (Nb$_{5}$Re$_{24}$) runs on the Ti$_{5}$Re$_{24}$ cell with Nb on the Ti sites, Ni--V's $\sigma$ (Ni$_{10}$V$_{20}$) on the OsW$_{2}$ cell with Ni on the Os sites and V on the W sites, and Re--W's $\chi$ (W$_{5}$Re$_{24}$) on the Re$_{24}$Mo$_{5}$ cell with W on the Mo sites. For $\sigma$, this is the ordering of Ni and V over its five kinds of site that is lowest in uMLIP energy within the assessed composition range.}
\newcommand{\mdRunExcText}{A few second jobs were placed otherwise. Al--Hf's B33 compound ran at 1{,}500 and 2{,}000\,K and its 50\,at.\% liquid at 2{,}000 and 2{,}300\,K, so that both are sampled at 2{,}000\,K. Al--Ni's B2 ran at 1{,}900\,K, the temperature of its liquid's job, and Al--V's 50\,at.\% liquid at 1{,}800\,K, 250\,K below the assessed liquidus there, supercooled across the melting range of its compounds.}
\newcommand{\mdLiqTestText}{Al--Re's liquid also includes three undercooled runs, at 50, 58 and 75\,at.\% Re and 1{,}800, 2{,}000 and 2{,}300\,K, 784--886\,K below the assessed liquidus. They were made beside solid runs at the same compositions and temperatures to compare solid and liquid directly, and those solid runs enter no database.}
\newcommand{\mdFallSameRiseText}{The distance falls in 41 pairs, is unchanged in Cu--Ti, Ni--Re, Pt--Ti and Ru--Zr, and rises in 21, seven of them with Al.}
\newcommand{\mdRunCmpWord}{116}
\newcommand{\mdRunCmpPairsWord}{42}
\newcommand{\mdRunLiqWord}{48}
\newcommand{\mdRunTwoTCmpWord}{47}
\newcommand{\mdRunTwoTLiqWord}{26}
\newcommand{\mdRunThreeXWord}{22}

\newcommand{\mdRunStableWord}{98}
\newcommand{\mdRunNeverWord}{eighteen}

\newcommand{\mdRunDSevenMed}{0.61}
\newcommand{\mdRunDTenMed}{0.51}

\newcommand{\mdFtKeyNWord}{38}
\newcommand{\mdFtKeyPairsWord}{23}
\newcommand{\mdHfVDSeven}{1.09}
\newcommand{\mdHfVDTen}{0.28}
\newcommand{\mdHfVTop}{1{,}566}
\newcommand{\mdHfVRefMelt}{1{,}808}
\newcommand{\mdHfVGap}{240}
\newcommand{\mdMoIrLo}{690}
\newcommand{\mdMoIrHi}{2{,}375}
\newcommand{\mdMoIrRefLo}{664}
\newcommand{\mdMoIrRefHi}{2{,}389}
\newcommand{\mdZrVGf}{2.2}
\newcommand{\mdZrVT}{1{,}000}
\newcommand{\mdZrVDSeven}{1.00}
\newcommand{\mdZrVDTen}{0.66}
\newcommand{\mdNoCmpWord}{six}
\newcommand{\mdNoCmpList}{Ag--Mo, Mo--Y, Au--Ni, Ti--Y, V--Y and Au--Ru}
\newcommand{\mdNoCmpGapText}{Only V--Y's separates into two (at 2{,}072--2{,}327\,K), while the assessed liquids of Ti--Y, V--Y and Au--Ru do.}
\newcommand{\mdAllHullList}{Ag--Au, Al--Hf, Al--Nb, Al--Ni, Al--Ru, Al--Ti, Al--W, Al--Zr, Au--Zr, Hf--Ni, Hf--Ru, Mo--Re, Nb--Re, Ni--Re, Ni--Zr and Ru--Ti}
\newcommand{\mdNeverNoRefWord}{two}
\newcommand{\mdAgAuDSeven}{0.90}
\newcommand{\mdAgAuDTen}{0.68}
\newcommand{\mdReplacedN}{67}
\newcommand{\mdReplacedPairsWord}{29}
\newcommand{\mdNoRefWord}{eleven}
\newcommand{\mdNoRefList}{Ag$_{3}$Au and AgAu$_{3}$ in Ag--Au, AlCu$_{3}$ in Al--Cu, Al$_{3}$Mo ($C2/m$) in Al--Mo, Zr$_{4}$Al$_{3}$ in Al--Zr, AuTi ($P4/nmm$) in Au--Ti, HfIr in Hf--Ir, HfNi$_{3}$ ($P6_3/mmc$) in Hf--Ni, IrZr ($Cmcm$) in Ir--Zr, NbRe in Nb--Re, and Re$_{3}$Ni in Ni--Re}
\newcommand{\mdNameGainList}{Al--Hf, Mo--Re, Ni--Ti and Ni--V}
\newcommand{\mdRunDSevenNamedMed}{0.59}
\newcommand{\mdNameOnlyText}{the falls of Al--Hf and Mo--Re disappear (Al--Hf: 0.92 to 0.86, 0.84 in panel~7; Mo--Re: 0.74 to 0.42, 0.38 in panel~7)}

\newcommand{\mdChiMoReT}{2{,}600}
\newcommand{\mdChiMoReTop}{2{,}269}
\newcommand{\mdAfifteenT}{1{,}300}
\newcommand{\mdAfifteenTop}{1{,}319}
\newcommand{\mdTenRefWord}{66}
\newcommand{\mdTenNoRefList}{Hf--Zn}
\newcommand{\mdTenStandInWord}{eighteen}
\newcommand{\mdSsPhaseWord}{24}
\newcommand{\mdSsPairWord}{sixteen}
\newcommand{\mdSsOnlyWord}{ten}

\newcommand{\mdSsOneXWord}{three}
\newcommand{\mdSsGrowWord}{five}

\newcommand{\mdSsDilText}{Such a run was added to fcc Al--Nb, and the other larger misses, in Mo--Ti and Nb--Zn, have extrapolated references.}
\newcommand{\mdSsFarText}{Because this check reaches only an element's own lattice, a run at 12.5\,at.\% from the other end was also added where the fit opened a field of the phase near an element of another lattice with no run near it, in hcp Cu--Zn.}
\newcommand{\mdSsFrameText}{So far every phase has both, except bcc Al--Zr and bcc Cu--Zn, whose runs lack the \TC{} increment.}
\newcommand{\mdSsThreeXWord}{two}
\newcommand{\mdHotText}{Above the temperatures shown, the bcc solution of Al--Hf and the hcp and bcc solutions of Al--Zr are still stable at 4{,}000\,K, above both elements' computed melting points. The solution terms carry no excess entropy, whereas the computed liquids of these pairs have a negative one ($-$7.2 and $-$8.6\,J\,mol$^{-1}$\,K$^{-1}$), so the solids gain on the liquid as temperature rises. Some computed compounds also melt congruently above the temperatures shown, B2 HfIr at 2{,}929\,K and Ni$_{7}$Zr$_{2}$ and Ni$_{5}$Zr at 2{,}906 and 2{,}902\,K.}
\newcommand{\meltBias}{$-$17}

\newcommand{\corrAlNative}{$-$9}
\newcommand{\corrAlRtwo}{195}

\newcommand{\rTwoRmsN}{83}
\newcommand{\rTwoRmsMed}{2.8}
\newcommand{\rTwoRmsMax}{8.1}
\newcommand{\rTwoRmsMaxWhat}{liquid Y}
\newcommand{\msMpN}{166}
\newcommand{\msMpMedAbs}{27}
\newcommand{\msMpBias}{21}
\newcommand{\msMpWithin}{92}
\newcommand{\msMpMaxAbs}{130}
\newcommand{\pnCDOneCI}{0.67--0.87}
\newcommand{\pnCDFourCI}{0.59--0.67}
\newcommand{\pnCDSevenCI}{0.42--0.58}
\newcommand{\pnCDOneSevenDiff}{$-$0.24}
\newcommand{\pnCDOneSevenDiffCI}{$-$0.35 to $-$0.19}

\newcommand{\mdRunDiff}{$-$0.08}
\newcommand{\mdRunDiffCI}{$-$0.16 to $-$0.02}

\newcommand{\dShiftFifty}{0.06}
\newcommand{\dShiftHundred}{0.11}
\newcommand{\dShiftTwoHundred}{0.24}

\newcommand{\dSplitOneLiq}{0.53}
\newcommand{\dSplitOneSol}{0.90}
\newcommand{\dSplitFourLiq}{0.24}
\newcommand{\dSplitFourSol}{0.82}
\newcommand{\dSplitSevenLiq}{0.26}
\newcommand{\dSplitSevenSol}{0.61}

\newcommand{\dSplitMdSevenSol}{0.89}

\newcommand{\dSplitMdTenSol}{0.55}

\newcommand{\dSplitMdLiqText}{changes from 0.26 to 0.27}
\newcommand{\fusHeatMed}{$-$2}
\newcommand{\fusHeatLo}{$-$16}
\newcommand{\fusHeatHi}{+5}
\newcommand{\fusN}{21}
\newcommand{\fusWithinTen}{10}
\newcommand{\fusLowList}{Hf, Zr, Au and Ag}

\newcommand{\fusHighList}{Zn, Y, Ru, Mo, Nb and Al}

\newcommand{\fusAgOurs}{6.8}
\newcommand{\fusAgSgte}{9.1}
\newcommand{\fusLowMin}{37}
\newcommand{\refLasGText}{Cu--Pd}
\newcommand{\refLasGWord}{six}
\newcommand{\pycEqPairs}{148}
\newcommand{\pycEqPoints}{3{,}611}
\newcommand{\pycEqSame}{3{,}606}

\newcommand{\pycEqTwo}{2{,}210}
\newcommand{\pycEqExceptText}{At two points, in Ni--Zr, pycalphad does not converge, even on a denser grid. At three points, in Mo--Pt, Pd--Ti and Ta--V, pycalphad returns other phases on its default grid but the tracer's on a denser one. There the tracer's phases are never higher in Gibbs energy (lower by up to 12.5\,J\,mol$^{-1}$).}
\newcommand{\pycEqDxOther}{2\times10^{-6}}

\ifSIseparate
  \newcommand{\siref}[1]{\ref{S-#1}}

\else
  \newcommand{\siref}[1]{\ref{#1}}

\fi

\usepackage[colorlinks,allcolors=blue!60!black]{hyperref}
\newcommand{\sipage}[1]{\clearpage\noindent
  \vbox to \textheight{\vss\hbox to \textwidth{\hss\hypertarget{si.#1}{}%
    \includegraphics[page=#1,width=\paperwidth,height=\paperheight,keepaspectratio]{si.pdf}\hss}\vss}}

\makeatletter\renewcommand{\p@subsection}{}\renewcommand{\p@subsubsection}{}\makeatother

\begin{document}
\typeout{TEXTWIDTH=\the\textwidth}

\title{Automated first-principles phase diagram calculations}

\author{Qi-Jun Hong}
\email{qijun.hong@asu.edu}
\affiliation{Materials Science and Engineering, Arizona State University, Tempe, AZ 85287, USA}

\begin{abstract}
The liquid has long been the bottleneck of computed phase diagrams. Here one trajectory-based method, MDS
(molecular dynamics entropy), gives the entropy of liquids and solids alike from molecular dynamics with a universal
machine-learning potential (uMLIP), run by the SLUSCHI-UP service. From these data an automated pipeline builds CALPHAD
databases for \nElements{} metals and their \nPairs{} binary systems, without experimental data in the Gibbs
energies. Melting points differ from experiment by \maeMainAll\,K on average. The binaries are built in stages, each
scored against \pnRef{} assessed diagrams. Solution terms from the uMLIP reduce the terminal-solubility error from
\pnCSolOne{} to \pnCSolSeven\,at.\% and the phase-fraction distance from \pnCDOne{} to \pnCDSeven, and alloy molecular
dynamics of liquids, compounds and solid solutions in \mdTenPairsWord{} systems lowers it further. Every choice is a
stated rule, every equilibrium is verified against all phases, and fits to published data are reported separately.
\end{abstract}


\maketitle

\section{Introduction}\label{sec:intro}

Phase diagrams tell the materials designer which phases form, at which compositions and temperatures, and
in what proportions. The CALPHAD method~\cite{Kaufman1970,Saunders1998,Lukas2007} encodes them as Gibbs
energy models for each phase, fitted to measured phase equilibria and thermochemistry and stored in
databases that any equilibrium code can read. Its success rests on the assessment, in which an expert weighs the
available experiments, chooses the models and fits their parameters, one system at a time. Where experiments are
missing, as for metastable phases, high temperatures and refractory or reactive systems, first-principles
calculations have long supplied the missing quantities, such as the formation energies of ordered compounds, mixing
energies from special quasirandom structures~\cite{Zunger1990} and cluster expansions~\cite{Sanchez1984}, and phonon
free energies~\cite{Liu2009,Turchi2007}. Automated first-principles phase-diagram calculations have a long
history~\cite{vandeWalle2002JPE,vandeWalle2002ATAT,vandeWalle2017}, and alloy-specific calculations can also resolve excess
mixing and ordering, as shown for W--Ti~\cite{Angqvist2019}.

The liquid has remained the bottleneck. Because its free energy has no harmonic reference, it has to be obtained
from molecular dynamics (MD), by thermodynamic integration or with a trajectory-based entropy estimator.
Simulations of solid--liquid coexistence give the melting point directly, without constructing both free-energy
functions over a range of temperatures~\cite{Alfe1999,Grabowski2009,Widom1963,Lin2003,Hong2012,Hong2013}. With
forces from density-functional theory (DFT), however, sampling the liquid and the competing solids at many
temperatures and compositions is expensive.

Two recent developments have changed this. Universal machine-learning interatomic potentials (uMLIPs) trained on
large DFT databases~\cite{Chen2022,Deng2023,MatterSim2024,Batatia2024} make MD much cheaper, although their accuracy
depends on how well they transfer to the system at hand. In addition, entropies can now be obtained from a single MD
run at each temperature. Our trajectory-based method, MDS (molecular dynamics entropy)~\cite{HongLiu2025}, gives the
vibrational entropy of a solid or a liquid from its velocity-autocorrelation spectrum with quantum harmonic weights,
and the configurational entropy of a liquid from the information entropy of the atoms' numbers of nearest
neighbours. Solids and liquids are therefore treated by the same method, with no reference state and no integration
path. The SLUSCHI-UP web service was developed for coexistence calculations~\cite{HongUP2026,Hong2013,Hong2016,Hong2022CMS,CampBell2026}. Its
entropy workflow runs solid- and liquid-started MD for a candidate structure at a series of temperatures and
publishes, for each temperature, the energy, the vibrational and configurational entropies, an anharmonic entropy
correction and \rSCAN{}~\cite{Sun2015,Furness2020} single-point energies.

Automated workflows already compute free energies of solids and liquids from atomistic
simulations~\cite{Menon2021calphy}, fit CALPHAD parameters to first-principles and experimental
data~\cite{Bocklund2019ESPEI} and build CALPHAD models of alloys from machine-learning
potentials~\cite{Zhu2025PhaseForge}. What has been missing is a route from published job data to phase diagrams
that uses the data as they are, converts them to Gibbs energies by explicit rules and checks every computed
equilibrium. Here we build such a route and apply it to \nElements{} metals (\elListText),
which form \nPairs{} binary systems. The route proceeds in stages, and this paper presents a
first version of each. The elements come first, because every binary diagram is built on their Gibbs functions.
Next come the intermediate compounds on the Materials Project convex hull~\cite{Jain2013}, which enter with their
computed formation energies, together with a liquid whose excess energy is fitted to the same hull. The third stage
gives the solid solutions, and the homogeneity ranges of the compounds, excess terms computed from the energies of
dilute limits and special quasirandom structures~\cite{Zunger1990} with a uMLIP (here MatterSim~\cite{MatterSim2024}),
relative to our own phases. In the last stage, the alloy liquid and the compounds themselves are computed by MD on
the same platform as the elements. We apply this stage to Nb--Ni, including its liquid, and to \mdRunPairsWord{}
further pairs, whose compounds and liquids an automatic run selects and computes one at a time. It also computes the
solid solutions with large fields on our own diagrams, so far in \mdSsPairWord{} pairs. Every system
therefore has a first-principles diagram at each of the first three stages. The website shows each of them next to
the same database with an adjusted liquid, its fine-tuned version, the diagram from SGTE pure elements with ideal
mixing and the assessed description, twelve diagrams in all (Section~\ref{sec:panels}).

Three contributions follow from this route. One method, MDS, gives the entropy of solids and liquids alike, so the
liquid is computed like any solid, and the alloy liquids, compounds and solid solutions of the last stage are computed
on the energy reference of the elements. The stages are scored over all \pnRef{} pairs with an assessment, so the
paper can state what each physical ingredient adds to the diagrams and where the remaining error lies. Every choice
that an assessment leaves to judgement, such as which points belong to which phase and how far a fit may
extrapolate, is a stated rule, and every computed equilibrium is checked against all phases, so the databases can be
rebuilt and extended whenever the data change.

Much of this work is software. The code that reads the job pages, fits the Gibbs functions, builds and traces the
databases, runs the stages and the comparisons and generates the website has about \codeLines{} lines. It was
written with Claude Code, an AI coding agent~\cite{ClaudeCode}, in parallel sessions directed by the author, who set
every physical rule and made every decision (Section~\ref{sec:pipeline} and Methods). With such an agent, a single
researcher can build a platform of this size and keep it up to date; the numbers, figures and tables of this paper,
for instance, are regenerated by scripts from a frozen snapshot of the data whenever the platform changes.

We distinguish two kinds of evidence (Table~\ref{tab:evidence}). Numerical verification shows that the diagrams
represent the data to stated tolerances. It covers the Gibbs functions stored in the databases, the computed
equilibria and the closed-form limit of ideal solutions, but it does not show that the data are right. Comparison
with measured transition temperatures and with assessed CALPHAD descriptions addresses that question less directly,
and we report it as a benchmark. Adjustments to published data, mainly a regularized fit to evaluated transition
temperatures and compositions, are reported separately as in-sample sensitivity tests.

\section{Results}\label{sec:results}

\subsection{From job pages to phase diagrams}\label{sec:pipeline}

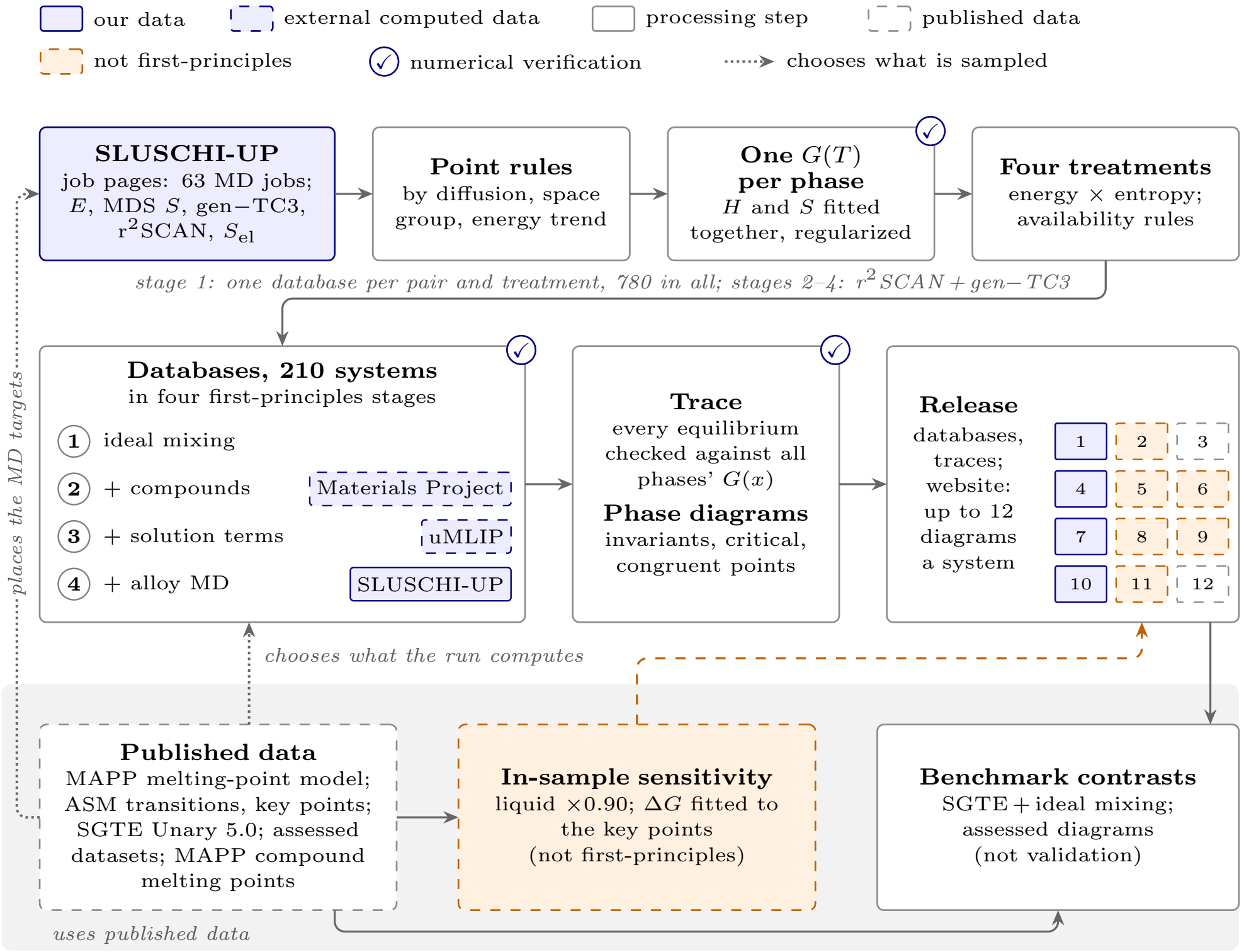
\begin{figure*}[t]
\centering
\begin{tikzpicture}[x=1mm, y=1mm,
  font=\fontsize{6.5}{7.6}\selectfont, >={Stealth[length=1.6mm,width=1.3mm]},
  base/.style={rounded corners=2pt, align=center, inner xsep=0.8mm, inner ysep=0.8mm, outer sep=0pt,
    line width=0.5pt, execute at begin node={\hyphenpenalty=10000\exhyphenpenalty=10000}},
  proc/.style={base, draw=black!45, fill=white},
  data/.style={base, draw=blue!50!black, fill=blue!7},
  ext/.style={base, draw=blue!50!black, fill=blue!7, dashed},
  pub/.style={base, draw=black!45, fill=white, dashed},
  nfp/.style={base, draw=orange!75!black, fill=orange!12, dashed},
  boxA/.style={text width=26.4mm, minimum width=28mm, minimum height=15mm},
  boxC/.style={text width=35.9mm, minimum width=37.5mm, minimum height=19.5mm},
  arr/.style={->, black!60, line width=0.6pt},
  sel/.style={->, black!60, line width=0.75pt, densely dotted},
  adj/.style={->, orange!75!black, line width=0.6pt, dashed},
  badge/.style={circle, draw=blue!50!black, fill=white, line width=0.5pt, inner sep=0pt, minimum size=3mm,
    font=\fontsize{6}{6}\selectfont\bfseries, text=blue!50!black},
  note/.style={font=\fontsize{6}{7}\selectfont\itshape, text=black!65, inner sep=0.6pt},
  chip/.style={rounded corners=1pt, line width=0.45pt, inner xsep=0.7mm, inner ysep=0pt, minimum height=3.5mm,
    font=\fontsize{6}{6.5}\selectfont, anchor=east, draw=blue!50!black, fill=blue!7},
  stg/.style={circle, draw=black!50, line width=0.45pt, inner sep=0pt, minimum size=3.3mm,
    font=\fontsize{6}{6}\selectfont\bfseries},
  row/.style={anchor=west, inner sep=0pt},
  cell/.style={minimum width=5.4mm, minimum height=3.8mm, inner sep=0pt, line width=0.45pt, rounded corners=0.6pt,
    font=\fontsize{5.5}{5.5}\selectfont},
  fpc/.style={cell, draw=blue!50!black, fill=blue!7},
  adc/.style={cell, draw=orange!75!black, fill=orange!12, dashed},
  rfc/.style={cell, draw=black!45, fill=white, dashed},
  sw/.style={minimum width=4.4mm, minimum height=2.6mm, inner sep=0pt, rounded corners=1pt, line width=0.5pt,
    anchor=west},
  key/.style={anchor=west, inner sep=0pt},
]
\newcommand{\ttl}[1]{{\fontsize{7}{8.2}\selectfont\bfseries #1}}
\node[sw, draw=blue!50!black, fill=blue!7] at (4,18.4) {};               \node[key] at (9.6,18.4) {our data};
\node[sw, draw=blue!50!black, fill=blue!7, dashed] at (24,18.4) {};      \node[key] at (29.6,18.4) {external computed data};
\node[sw, draw=black!45, fill=white] at (62,18.4) {};                    \node[key] at (67.6,18.4) {processing step};
\node[sw, draw=black!45, fill=white, dashed] at (91,18.4) {};            \node[key] at (96.6,18.4) {published data};
\node[sw, draw=orange!75!black, fill=orange!12, dashed] at (4,13.9) {};\node[key] at (9.6,13.9) {not first-principles};
\node[badge] at (40.2,13.9) {\checkmark};                              \node[key] at (42.8,13.9) {numerical verification};
\draw[sel] (76,13.9) -- (81.2,13.9);                                   \node[key] at (82.4,13.9) {chooses what is sampled};
\node[data, text width=29.4mm, minimum width=31mm, minimum height=14mm] (rep) at (19.5,0)
  {\ttl{SLUSCHI-UP}\\ job pages: \nMDJobs{} MD jobs;\\ $E$, MDS $S$, \TC,\\ \rSCAN, $S_\mathrm{el}$};
\node[proc, text width=25.4mm, minimum width=27mm, minimum height=14mm] (rules) at (52.5,0)
  {\ttl{Point rules}\\ by diffusion, space\\ group, energy trend};
\node[proc, boxA, minimum height=14mm] (gibbs) at (84,0) {\ttl{One $G(T)$ per phase}\\ $H$ and $S$ fitted\\ together, regularized};
\node[proc, boxA, minimum height=14mm] (treat) at (116,0) {\ttl{Four treatments}\\ energy $\times$ entropy;\\ availability rules};
\draw[black!45, line width=0.5pt, rounded corners=2pt, fill=white] (4,-16) rectangle (55,-45);
\node[align=center, inner sep=0pt] at (29.5,-20) {\ttl{Databases, \nPairs{} systems}\\ in four first-principles stages};
\foreach \k/\y/\t in {1/-26/{ideal mixing}, 2/-31/{+ compounds}, 3/-36/{+ solution terms},
                      4/-41/{+ alloy MD}} {
  \node[stg] at (7.6,\y) {\k};
  \node[row] at (10.6,\y) {\t};
}
\node[chip, dashed] at (53.6,-31) {Materials Project};
\node[chip, dashed] at (53.6,-36) {uMLIP};
\node[chip]         at (53.6,-41) {SLUSCHI-UP};
\node[proc, text width=26.4mm, minimum width=28mm, minimum height=29mm] (trace) at (74,-30.5)
  {\ttl{Trace}\\ every equilibrium\\ checked against all\\ phases' $G(x)$\\[3pt] \ttl{Phase diagrams}\\ invariants, critical,\\ congruent points};
\draw[black!45, line width=0.5pt, rounded corners=2pt, fill=white] (93,-16) rectangle (130,-45);
\node[align=center, inner sep=0pt] at (101.6,-30.5) {\ttl{Release}\\[1pt] databases,\\ traces;\\ website:\\ up to 12\\ diagrams\\ a system};
\foreach \r/\y in {0/-26, 1/-31, 2/-36, 3/-41} {
  \pgfmathtruncatemacro{\a}{3*\r+1}\pgfmathtruncatemacro{\b}{3*\r+2}\pgfmathtruncatemacro{\c}{3*\r+3}
  \node[fpc] at (113.4,\y) {\a};
  \node[adc] at (119.8,\y) {\b};
  \ifnum\r=1 \node[adc] at (126.2,\y) {\c};\else\ifnum\r=2 \node[adc] at (126.2,\y) {\c};\else
    \node[rfc] at (126.2,\y) {\c};\fi\fi
}
\begin{scope}[on background layer]
  \fill[black!5, rounded corners=3pt] (0,-51.5) rectangle (130,-79.5);
\end{scope}
\node[pub, boxC] (pub) at (22.75,-65.5) {\ttl{Published data}\\ MAPP melting-point model;\\ ASM transitions, key points;\\ SGTE Unary 5.0; assessed\\ datasets; MAPP compound\\ melting points};
\node[nfp, boxC] (ft)  at (66.75,-65.5) {\ttl{In-sample sensitivity}\\ liquid $\times\lcScale$; $\Delta G$ fitted to\\ the key points\\ (not first-principles)};
\node[proc, boxC, text width=36.4mm, minimum width=38mm] (cmp) at (111,-65.5) {\ttl{Benchmark contrasts}\\ SGTE\,+\,ideal mixing;\\ assessed diagrams\\ (not validation)};
\node[note, anchor=south west] at (5,-79.1) {uses published data};
\node[badge] at (54.6,-16.4) {\checkmark};
\node[badge] at ($(gibbs.north east)+(-0.4,-0.4)$) {\checkmark};
\node[badge] at ($(trace.north east)+(-0.4,-0.4)$) {\checkmark};
\draw[arr] (rep) -- (rules); \draw[arr] (rules) -- (gibbs); \draw[arr] (gibbs) -- (treat);
\draw[arr, rounded corners=3pt] (treat.south) -- (116,-11) -- (29.5,-11) -- (29.5,-16);
\node[note, anchor=east] at (112.5,-9.1) {stage 1: one database per pair and treatment, \nTDB{} in all; stages 2--4: \trRTC};
\draw[arr] (55,-30.5) -- (trace.west); \draw[arr] (trace.east) -- (93,-30.5);
\draw[arr] (127,-45) -- (127,-55.75);
\draw[arr] (pub) -- (ft);
\draw[arr, rounded corners=3pt] (35,-75.25) -- (35,-77.5) -- (111,-77.5) -- (111,-75.25);
\draw[adj, rounded corners=3pt] (ft.north) -- (66.75,-48.8) -- (119.8,-48.8) -- (119.8,-45);
\draw[sel] (26,-55.75) -- (26,-45);
\node[note, anchor=west] at (27.2,-48.6) {chooses what the run computes};
\draw[sel, rounded corners=3pt] (pub.west) -- (1.6,-65.5) -- (1.6,0) -- (rep.west);
\node[note, fill=white, rotate=90] at (1.6,-30.5) {places the MD targets};
\end{tikzpicture}
\caption{\textbf{The automated pipeline.} SLUSCHI-UP job pages are read target by target, the points are assigned
to phases by explicit rules, and the enthalpies and entropies of each phase are fitted together as one Gibbs
function. The binary databases are built in four first-principles stages, each adding one ingredient: ideal
solutions; the compounds of the Materials Project hull with a hull-fitted liquid; excess terms for the solid
solutions and for the homogeneity ranges of the compounds, from uMLIP energies relative to our own phases; and, for
\mdTenPairsWord{} systems, compounds, liquids and solid solutions from MD. Each database is traced into a phase
diagram with verified
equilibria. The website shows up to twelve diagrams per system, one row per stage (Section~\ref{sec:panels}); the
first column holds the first-principles diagram, and the others are labelled. Ticks mark the numerical verifications
of Table~\ref{tab:evidence}. Published data (grey) enter no first-principles Gibbs energy. They decide what is
sampled (dotted lines): the melting point predicted by MAPP places the MD targets, and the assessments decide which
phases the automatic run computes. They also serve as the reference of the benchmark comparisons and as the targets
of the in-sample adjustments (orange), a liquid factor and a fit of $\Delta G$ to key points, which are labelled as not
first-principles.}
\label{fig:workflow}
\end{figure*}

Fig.~\ref{fig:workflow} shows the pipeline. Its inputs are \nMDJobs{} SLUSCHI-UP entropy jobs, three per element,
started from the bcc, fcc and hcp structures (Table~\ref{tab:elements}). Each job runs MD at up to 13 solid-started
target temperatures, from 298\,K up to a melting temperature predicted by the MAPP machine-learning model~\cite{Xue2024MAPP}, and at four
liquid-started targets above it. The published version of MAPP, a graph neural network, was trained on 9{,}375
melting temperatures, most of them measured and some from SLUSCHI ab initio MD~\cite{Hong2022PNAS}. The prediction is
used only to place the targets and enters no Gibbs energy (Methods). For each target, the job page reports the energy,
the vibrational entropy and, for a solid, an anharmonic (\TC) increment to it, or, for the liquid, the
configurational entropy. It also reports the diffusion coefficient, the averaged space group and, from one DFT
snapshot of each trajectory, the \rSCAN{} energy offset and the electronic entropy (Methods). Two scaling factors
are applied at this point, and neither uses experimental data. The job pages report the liquid's configurational
entropy as \sconfScale{} times the MDS value, which is an upper limit, and the pipeline uses \genScale{} times each
\TC{} increment, which places the classical entropy of a solid midway between two estimates that err in opposite
directions (Methods).

The first step is to decide which points belong to which phase. A run started as hcp can transform to bcc, and a
solid can melt or begin to diffuse during its run. The pipeline assigns the points by explicit rules (Methods). A
run's points are cut off where it becomes diffusive, a point is moved to another phase only if both its averaged
space group and its energy indicate that phase, and points far from the energy trend of their phase are left out.
Of the \nSolidPts{} solid points, \nSolidUsed{} are used; \nLeftOutDiffusive{} are excluded as diffusive,
\nLeftOutTransformed{} as transformed and \nLeftOutEnergy{} as lying off their energy trend. The liquid data are
pooled over the liquid-started runs of the three jobs, \nLiquidPts{} targets in all.

The second step turns the points into Gibbs energies. At fixed pressure, the enthalpy and entropy of a phase are
linked by $\mathrm{d}H/\mathrm{d}T=T\,\mathrm{d}S/\mathrm{d}T$. If the two are fitted separately, this link is lost,
and the entropy implied by the Gibbs function $G=H-TS$, $-\mathrm{d}G/\mathrm{d}T$, differs from the fitted one. We
therefore fit a single function $G=g_0+g_1T+g_2T\ln T+g_3T^2+g_4T^3$ per solid phase to the enthalpies,
$H=G-T\,\mathrm{d}G/\mathrm{d}T$, and the entropies, $S=-\mathrm{d}G/\mathrm{d}T$, at the same time. The liquid
takes the two-state form~\cite{Becker2014}, an amorphous state with the heat capacity of a crystal plus liquid-like
excitations, $G=c_0+c_1T-CT\ln T-RT\ln[1+\exp(-(A+BT)/RT)]$. The entropy of the excitations is positive and
vanishes on cooling, so below its data the heat capacity of the liquid falls to that of the crystal. Outside the
sampled temperature range of a phase, a penalty on the temperature derivative of the heat capacity makes $C_p$ tend
to a constant. Its weight is chosen by the discrepancy principle~\cite{Morozov1966}, so that the extrapolation is as
smooth as the data allow. Above the lowest temperature at which the liquid is sampled, no solid may have more entropy
than the liquid, and the solids that would are refitted under this constraint (Methods). The \rSCAN{} offset is
fitted in the same way and added as a first-order free-energy perturbation, and the electronic free energy of the DFT
snapshots is added as well (Methods). Each $G$ is written to the databases without approximation.

Two choices remain, and together they define four treatments. The energy is either that of the potential (native)
or includes the \rSCAN{} offset, and the entropy of a solid is either the MDS value alone or includes the \TC{}
increment. The four combinations are \trMDS, \trNTC, \trR{} and \trRTC, and the main treatment is \trRTC. An element
enters a diagram under a given treatment if it has a liquid and a solid, is solid at 298.15\,K and melts below
5000\,K. All \nElements{} elements qualify under every treatment, but Y is used under \trRTC{} only. Under the other
three treatments it would melt at \YmeltOtherText, far below its published melting point of \YmeltPub\,K. This gives
four treatments for \nTDBfour{} pairs and one for the \nYPairs{} pairs that contain Y, \nTDB{} databases in all.

Each database is traced into a phase diagram, one temperature row at a time, with the minicalphad equilibrium
engine~\cite{minicalphad}. Each equilibrium is refined until the chemical potentials are equal and is then checked
against the Gibbs-energy curves of all phases; if the check fails, the equilibrium is recomputed from a sampled lower
convex hull (Methods). Of the \nEquilibria{} equilibria, \pctHullCorrected\% were corrected in this way, and
\nUnverified{} remain unverified. Because the databases describe ideal solutions, each traced boundary can also be
compared with its closed-form value, and all \nTieLines{} tie-lines agree with it to within $\maxDxIdeal$ in mole
fraction. The databases also reproduce the fitted functions. Read back with pycalphad~\cite{Otis2017}, the Gibbs
energies of all phases in the \pycNtdb{} ideal-solution databases agree with the fits to within
$\pycGdev$\,J\,mol$^{-1}$, and the compound and liquid terms of all \pycNlc{} line-compound databases
(Sec.~\ref{sec:lc}) to within $\pycLCdev$\,J\,mol$^{-1}$ (those of the \pycNlcNfp{} liquid-scaled and fine-tuned
databases of Sec.~\ref{sec:finetune} to within $\pycLCdevNfp$\,J\,mol$^{-1}$). The melting points recomputed from the
stored coefficients agree with those of the fits to within \maxCrossingDev\,K. Run on the \pycEqPairs{} assessed
databases, the tracer also agrees with pycalphad's own equilibrium solver, which finds the traced phases at
\pycEqSame{} of \pycEqPoints{} test points (Methods). Together, these checks form the
numerical verification of the pipeline (Table~\ref{tab:evidence}, upper part): within the ideal-solution model, each
diagram follows exactly from the fitted Gibbs functions. How the diagrams compare with experiment and with
assessments is a separate question, which we address below.

The pipeline is organised as separate stages, each built and run in its own Claude Code session: the element data,
the line compounds, the solution terms, the alloy MD, the fine-tuning, the website and this paper. The stages
communicate only through files. Every database, trace and manifest records the checksums of the inputs it was made
from, so that a stage is rerun only when its own inputs change, and a downstream product made from older inputs is
detected and withheld. The author sets the physical rules, for example which points a fit may use, which reference
state an excess energy refers to and which factors count as first-principles, and reviews the output of each stage
before it is released. The agent writes and runs the code and checks its results against independent
recomputations (Table~\ref{tab:evidence}). The numbers in this paper are not typed by hand: a script,
\texttt{make\_assets}, regenerates every figure, table and quoted value from a frozen snapshot of the data.

\begin{table*}[t]
\caption{\textbf{Checks and comparisons.} Numerical checks test the computation: that the databases and diagrams
carry the fitted Gibbs energies exactly. Comparisons set the first-principles results, with nothing fitted, against
measurements and assessed diagrams; they are benchmarks, not validation. Fits to published data are scored on the
data they were fitted to.}
\label{tab:evidence}
\footnotesize
\setlength{\tabcolsep}{3pt}
\begin{tabular*}{\textwidth}{@{\extracolsep\fill}p{25mm} p{52mm} p{43mm}}
\toprule
 \raggedright\arraybackslash & \raggedright\arraybackslash Check & \raggedright\arraybackslash Result \\
\midrule
\multicolumn{3}{l}{\emph{Numerical checks}} \\
\raggedright\arraybackslash Gibbs functions & \raggedright\arraybackslash $H$ and $S$ of each phase fitted together as one $G(T)$ & \raggedright\arraybackslash consistent by construction \\
\raggedright\arraybackslash Database files & \raggedright\arraybackslash \pycNtdb{} databases read back by pycalphad; \nCrossings{} melting points recomputed from the stored
  coefficients & \raggedright\arraybackslash largest $|\Delta G|$ $\pycGdev$\,J\,mol$^{-1}$; largest $|\Delta T|$ \maxCrossingDev\,K \\
\raggedright\arraybackslash Equilibria & \raggedright\arraybackslash all \nEquilibria{} against every phase's $G(x)$; ideal-solution boundaries against their closed form
  & \raggedright\arraybackslash \nUnverified{} unverified; largest $|\Delta x|$ $\maxDxIdeal$ \\
\raggedright\arraybackslash Compound diagrams & \raggedright\arraybackslash \lcTraces{} diagrams traced with a convex-hull tracer, then read back by pycalphad
  & \raggedright\arraybackslash \lcUnver{} unverified points; largest $|\Delta G|$ $\pycLCdev$\,J\,mol$^{-1}$ \\
\midrule
\multicolumn{3}{l}{\emph{Comparisons, first-principles (\trRTC)}} \\
\raggedright\arraybackslash Pure elements & \raggedright\arraybackslash \eptN{} published transitions (ASM; \elSgteShort: SGTE) & \raggedright\arraybackslash melting points \maeMainAll\,K off on
  average; $\Delta G$ at the published temperature \eptMain\,kJ\,mol$^{-1}$ \\
\raggedright\arraybackslash Line compounds & \raggedright\arraybackslash upper end of stability of the \lcMatched{} compounds the assessments also have & \raggedright\arraybackslash median
  \lcMedian\,K; \lcWithin{} within 100\,K \\
\raggedright\arraybackslash Binary diagrams & \raggedright\arraybackslash \pnCommon{} pairs with an assessment, ideal mixing $\to$ solution terms & \raggedright\arraybackslash phase-fraction distance
  \pnCDOne{} $\to$ \pnCDSeven; edge solubility \pnCSolOne{} $\to$ \pnCSolSeven\,at.\% \\
\raggedright\arraybackslash Alloy MD & \raggedright\arraybackslash Nb--Ni, the \mdRunPairsWord{} pairs of the automatic run and \mdSsOnlyWord{} with MD solid solutions
  alone & \raggedright\arraybackslash distance \mdRunDSevenMed{} $\to$
  \mdRunDTenMed{} (median); Nb--Ni invariants \mdInvLo{} to \mdInvHi\,K from the assessed \\
\midrule
\multicolumn{3}{l}{\emph{Fits to published data (not first-principles)}} \\
\raggedright\arraybackslash Key points & \raggedright\arraybackslash regularized $\Delta G$ fitted to \ftN{} key-point values & \raggedright\arraybackslash $\lVert\Delta G\rVert=\ftNorm$\,kJ\,mol$^{-1}$ \\
\raggedright\arraybackslash Liquid factor & \raggedright\arraybackslash the compounds' liquid excess $\times\lcScale$; \lcCongN{} congruent melters & \raggedright\arraybackslash melting error: median
  \lcCongOneMed{} $\to$ \lcCongScMed\,K, mean absolute \lcCongOneMAE{} $\to$ \lcCongScMAE\,K \\
\raggedright\arraybackslash Compound melting & \raggedright\arraybackslash $bT$ per compound fitted to \cmNSix{} MAPP melting points & \raggedright\arraybackslash median \lcCongScFtMed\,K, mean
  absolute \lcCongScFtMAE\,K \\
\botrule
\end{tabular*}
\end{table*}

\begin{table*}[t]
\caption{\textbf{Element data used}. Atoms in the bcc/fcc/hcp cells; $T_\mathrm{grid}$, the predicted melting
temperature that sets the sampling grid (K); per phase, the number of points used and the temperature range they
span (K); and the treatments under which the element enters a diagram: (1) \trMDS, (2) \trNTC, (3) \trR, (4)
\trRTC. The liquid pools the liquid-started runs of the three jobs. $^\mathrm{a}$Phase judged by energy alone (no
space-group analysis on the job page). $^\mathrm{b}$Fitted, under one entropy model, to fewer than four enthalpy or entropy
values, so the regularization sets much of its shape. $^\mathrm{c}$No \TC{} increment: the MDS entropy is used under \TC.}
\label{tab:elements}
\footnotesize
\setlength{\tabcolsep}{2.6pt}
\begin{tabular*}{\textwidth}{@{\extracolsep\fill}l c c c c c c cccc}
\toprule
 & Atoms & $T_\mathrm{grid}$ & bcc & fcc & hcp & Liquid & 1 & 2 & 3 & 4 \\
\midrule
Zn & 186/208/176 & 647 & 4: 298--448$^{\mathrm{c}}$ & 11: 298--630 & 5: 298--497 & 4: 647--1035 & \checkmark & \checkmark & \checkmark & \checkmark \\
Al & 156/192/180 & 991 & 5: 298--694 & 13: 298--991 & 13: 298--991 & 4: 991--1586 & \checkmark & \checkmark & \checkmark & \checkmark \\
Ag & 156/192/160 & 1208 & 7: 298--1078 & 13: 298--1208 & 12: 298--1187 & 4: 1208--1933 & \checkmark & \checkmark & \checkmark & \checkmark \\
Au & 156/192/160 & 1277 & 5: 298--857 & 6: 298--997 & 6: 298--997 & 4: 1277--2043 & \checkmark & \checkmark & \checkmark & \checkmark \\
Cu & 250/256/252 & 1340 & 13: 298--1340 & 13: 298--1340 & 13: 298--1340 & 4: 1340--2144 & \checkmark & \checkmark & \checkmark & \checkmark \\
Ni & 250/256/252 & 1752 & 13: 298--1752$^{\mathrm{a}}$ & 13: 298--1752 & 13: 298--1752$^{\mathrm{a}}$ & 4: 1752--2804 & \checkmark & \checkmark & \checkmark & \checkmark \\
Y & 96/96/84 & 1774 & 5: 509--1352$^{\mathrm{b}}$ & 9: 720--1704 & 5: 720--1563 & 4: 1774--2838 & -- & -- & -- & \checkmark \\
Pd & 200/208/180 & 1810 & 7: 298--1594 & 13: 298--1810 & 13: 298--1810 & 4: 1810--2896 & \checkmark & \checkmark & \checkmark & \checkmark \\
Ti & 144/132/152 & 1957 & 13: 298--1957 & 11: 298--1878 & 9: 298--1799 & 4: 1957--3132 & \checkmark & \checkmark & \checkmark & \checkmark \\
Pt & 186/208/180 & 2090 & 5: 298--1322 & 8: 298--1877 & 6: 298--1578 & 4: 2090--3344 & \checkmark & \checkmark & \checkmark & \checkmark \\
Zr & 128/108/120 & 2142 & 13: 298--2142 & 13: 298--2142 & 13: 298--2142 & 4: 2142--3427 & \checkmark & \checkmark & \checkmark & \checkmark \\
V & 190/208/204 & 2075 & 13: 298--2075 & 5: 298--1313$^{\mathrm{c}}$ & 4: 298--1313$^{\mathrm{b}}$ & 4: 2075--3320$^{\mathrm{b}}$ & \checkmark & \checkmark & \checkmark & \checkmark \\
Hf & 128/108/138 & 2426 & 13: 298--2426 & 13: 298--2426 & 13: 298--2426 & 4: 2426--3882 & \checkmark & \checkmark & \checkmark & \checkmark \\
Ru & 250/208/228 & 2618 & 6: 298--1955 & 13: 298--2618 & 13: 298--2618 & 4: 2618--4189$^{\mathrm{b}}$ & \checkmark & \checkmark & \checkmark & \checkmark \\
Ir & 190/208/180 & 2812 & 5: 298--1735 & 13: 298--2812 & 13: 298--2812 & 4: 2812--4499 & \checkmark & \checkmark & \checkmark & \checkmark \\
Nb & 144/132/160 & 2762 & 13: 298--2762 & 6: 298--2058$^{\mathrm{c}}$ & 4: 298--1706$^{\mathrm{c}}$ & 4: 2762--4419 & \checkmark & \checkmark & \checkmark & \checkmark \\
Mo & 186/208/180 & 2782 & 13: 298--2782 & 10: 298--2605 & 2: 298--653$^{\mathrm{b}}$ & 4: 2782--4452 & \checkmark & \checkmark & \checkmark & \checkmark \\
Ta & 144/132/160 & 3309 & 13: 298--3309 & 11: 298--3166 & 5: 1588--2951 & 4: 3309--5295 & \checkmark & \checkmark & \checkmark & \checkmark \\
Os & 190/208/204 & 3335 & 6: 298--2467$^{\mathrm{c}}$ & 13: 298--3335 & 13: 298--3335 & 4: 3335--5336 & \checkmark & \checkmark & \checkmark & \checkmark \\
Re & 200/208/180 & 3421 & 6: 298--2529 & 13: 298--3421 & 13: 298--3421 & 4: 3421--5474 & \checkmark & \checkmark & \checkmark & \checkmark \\
W & 168/208/180 & 3526 & 13: 298--3526 & 12: 298--3449$^{\mathrm{a}}$ & 6: 298--3449$^{\mathrm{b}}$ & 4: 3526--5642 & \checkmark & \checkmark & \checkmark & \checkmark \\
\botrule
\end{tabular*}
\end{table*}

\subsection{Pure elements}\label{sec:unary}

\begin{figure}[t]
\centering
\includegraphics[width=\columnwidth]{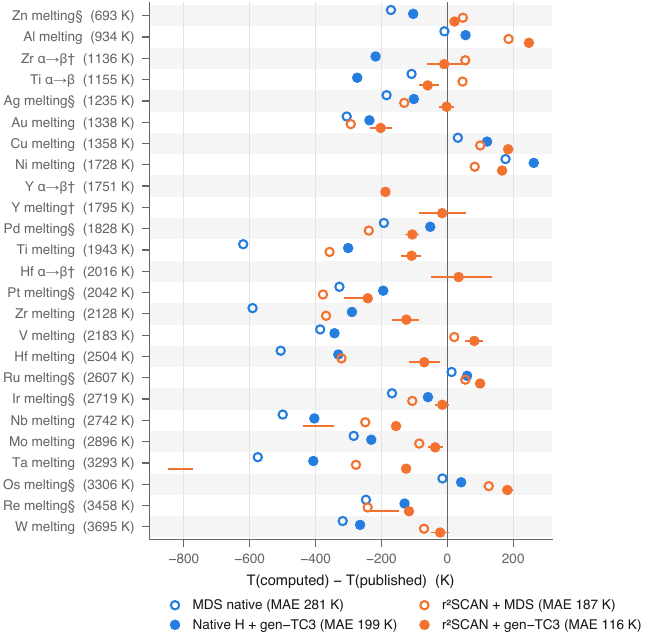}
\caption{\textbf{Pure-element transition temperatures under the four treatments}. Difference
from the published value (in brackets, from the ASM compilation~\cite{Massalski1990,Smith1989}; for \elSgteText{} from SGTE~\cite{Dinsdale1991}). Colour: native
(blue) or \rSCAN{} (orange) energy; fill: MDS (open) or \TC{} (filled) entropy. Bars: 95\% bootstrap intervals of the main
treatment, conditional on the points, the \rSCAN{} offsets and the electronic terms (Methods). The mean absolute errors (MAE) in the legend are over the melting points of the
\nMaeElements{} elements available under all four treatments. $\dagger$: not available under every treatment (Y only
under \trRTC).}
\label{fig:unary}
\end{figure}

Fig.~\ref{fig:unary} compares the computed transition temperatures with experiment. Both corrections raise most
melting points. For the \nMaeElements{} elements available under all four treatments, the \TC{} increment raises
them by up to \tcRaiseMax\,K, except \tcLowerWord{} of \tcLowerList{} under the \rSCAN{} energy, which falls by
\tcLowerMax\,K. The \rSCAN{} energy raises all of them except those of \rLowerList.
Together, the two corrections reduce the mean absolute error from \maeNative\,K (\trMDS) to \maeMain\,K (\trRTC). The
energy error at the \eptN{} published transitions, that is, the Gibbs-energy difference between the two phases at
the published temperature, falls from \eptNative{} to \eptMain\,kJ\,mol$^{-1}$, or \eptMainMeV\,meV per atom. Under
\trRTC, \meltLowWordLc{} elements melt too low, with deviations from \meltLowRange, and \meltHighWord{} melt too high:
\meltHighText. The mean absolute error over all \nElements{} elements is \maeMainAll\,K, and the mean signed deviation is
\meltBias\,K. Most of the deviation of Al comes from the \rSCAN{} offset, which raises its melting point by
\corrAlRtwo\,K, while the native energy and MDS entropy alone put it \corrAlNative\,K from experiment
(Supplementary Table~\siref{tab:S-corr}). The
hcp$\to$bcc transitions of Ti, Zr and Hf, whose bcc phases are mechanically unstable at 0\,K~\cite{vandeWalle2015,ChenH2025}, lie \dTabTi, \dTabZr{} and \dTabHf\,K from experiment. The bootstrap
intervals of the fits (Fig.~\ref{fig:unary}) resample the MD values within their standard errors but keep the point
assignments, the \rSCAN{} offsets and the electronic terms fixed. Their median width for the melting points,
\ciMedMelt\,K, is smaller than most of the deviations, because the intervals measure the scatter of the MD data
rather than the error of the method. Agreement of a transition temperature also does not show that the enthalpy and
entropy behind it are individually right, so these results are a comparison with experiment and not a validation.
The entropy of fusion tests the two more directly (Supplementary Table~\siref{tab:S-fusion}). Compared with SGTE
Unary~5.0~\cite{Dinsdale1991}, it lies within 10\% in \fusWithinTen{} of the \fusN{} elements, more than 20\% too low
in \fusLowList{} (by up to \fusLowMin\%) and more than 10\% too high in \fusHighList. For Ag, whose melting point
agrees within \TmAgWithin\,K, it is \fusAgOurs{} against \fusAgSgte\,J\,mol$^{-1}$\,K$^{-1}$, so that agreement comes from
errors that cancel. The enthalpy of each solid from 298\,K to just below melting differs
from SGTE's by \fusHeatLo{} to \fusHeatHi\% (median \fusHeatMed\%).

Under \trRTC, every element has its published sequence of stable phases, including Ni and Ag, whose fcc phases are
stable up to their melting points. For Ag this holds since its \rSCAN{} data were recomputed on a $k$-point mesh; with
the single $k$-point of its first data, the \rSCAN{} offsets had placed hcp below fcc (Methods). The hcp$\to$bcc
transition of Y, at \TabY\,K (\dTabY\,K from experiment), is not well determined. Its enthalpy and entropy of
transition are close to zero (\YabDH\,kJ\,mol$^{-1}$ and \YabDS\,J\,mol$^{-1}$\,K$^{-1}$), and the bootstrap gives
no interval for it. Five points of Y were left out after the author's review (Methods). Two come from its hcp run, at
298 and 509\,K, and two from its fcc run at the same temperatures, below a jump in the energy and entropy of that run.
The fifth is the 298\,K point of its bcc run, whose averaged space group is $P6/mmm$, that of the $\omega$ structure,
and which the point rules alone would have kept. The bcc runs of Zn become diffusive from \znBccDiff\,K, so its bcc is
fitted to points up to \znBccTop\,K only, and the entropy order of the fits keeps its extrapolated Gibbs energy above
that of the liquid (Methods). Apart from the point rules and the exclusions listed in Methods, no first-principles
value is removed, substituted or adjusted.

\subsection{Binary phase diagrams}\label{sec:binaries}

\begin{figure*}[p]
\centering
\includegraphics[width=\textwidth,height=0.86\textheight,keepaspectratio]{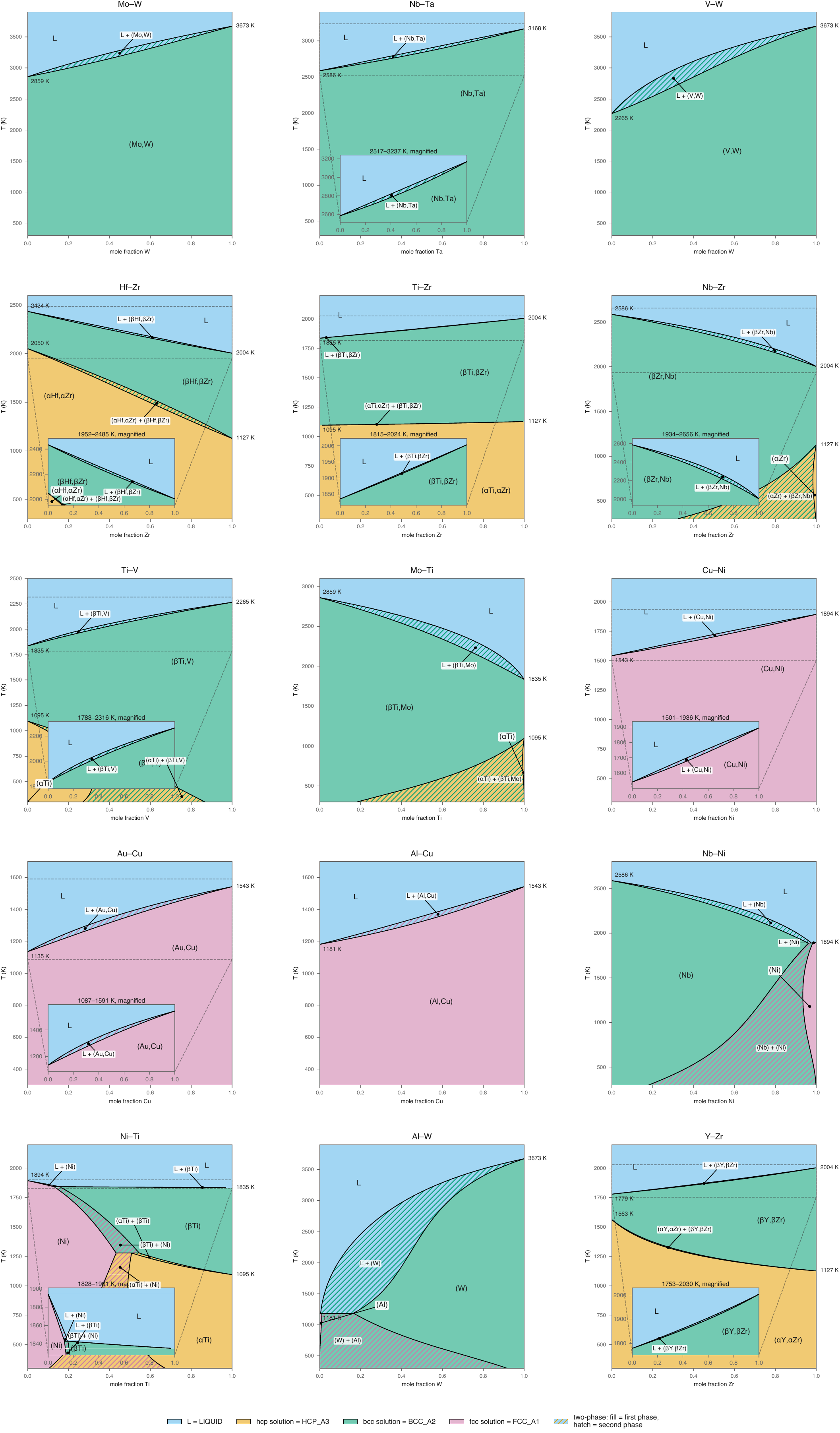}
\caption{\textbf{Fifteen of the \nPairs{} binary systems, \trRTC.} All solution phases mix ideally. The systems
were chosen to show each kind of diagram that ideal mixing produces here: bcc with bcc, hcp/bcc with hcp/bcc or bcc,
fcc with fcc, and pairs whose solids differ. Pure-element transition temperatures are printed at the axes, and
lenses narrower than 0.08 in mole fraction are magnified in an inset. All boundaries are traced from verified
equilibria (Methods).}
\label{fig:binaries}
\end{figure*}

With ideal mixing, the diagram of a pair follows from the Gibbs energies of the pure elements alone.
Fig.~\ref{fig:binaries} shows 15 of the \nPairs{} systems under \trRTC. Pairs of elements with the same solid phases
are isomorphous. The bcc metals Mo, Nb, Ta, V and W form continuous bcc solutions below a two-phase lens, and so do
Hf, Ti, Y and Zr above their hcp$\to$bcc transitions, with a continuous hcp solution below them. The fcc metals Ag,
Al, Au, Cu, Ir, Ni, Pd and Pt form continuous fcc solutions, and the hcp metals Os, Re and Ru a continuous hcp
solution. Zn, also hcp, forms one with Ru, while its diagrams with Os and Re have an fcc field at high temperature.
Where the
solid phases differ, the diagram can have invariant reactions, and \nMainWithInv{} of the \nPairs{} main diagrams
have at least one. In every pair with a bcc metal, Hf, Ti, Y and Zr add an $(\alpha)+(\beta)$ field below their
hcp$\to$bcc transitions. Supplementary Fig.~\siref{fig:S-treat} overlays the four treatments for every pair.

\subsection{Benchmark contrasts with assessed diagrams}\label{sec:compare}

To put the diagrams in context, we compare each with a reference diagram computed from a published CALPHAD
assessment. The assessments are taken from the SGTE collection of binary datasets~\cite{Hallstedt2025}, which
contains a dataset for \nRefDatasets{} of the \nPairs{} pairs (Supplementary Table~\siref{tab:refs}); \nRefPairs{}
of them are traced (Methods). A third diagram is computed from the SGTE pure-element functions~\cite{Dinsdale1991}
with ideal mixing. For the liquidus at a given composition, the difference between our diagram and the reference
can then be split into two parts:
\begin{equation}
\underbrace{T^\mathrm{ours}-T^\mathrm{ref}}_\text{total} =
\underbrace{T^\mathrm{ours}-T^\mathrm{SGTE+id}}_\text{unary-baseline contrast} +
\underbrace{T^\mathrm{SGTE+id}-T^\mathrm{ref}}_\text{assessment contrast}
\label{eq:split}
\end{equation}
Eq.~\eqref{eq:split} is an identity. It splits the difference along one chosen path, and its terms are named
after what they mostly change. Like the SGTE datasets, our databases contain every element in every solution phase,
so the first term compares only the unary functions; in the Ni pairs, the SGTE side also includes the magnetic term
of Ni. The second term contains the excess terms of the assessment and every phase that ideal mixing lacks, such as
sublattice and ordered phases and intermediate compounds. Red marks show key points from published
evaluations~\cite{Massalski1990,Murray1987,Okamoto1987,Smith1989}.

\begin{figure*}[p]
\centering
\includegraphics[width=\textwidth,height=0.280\textheight,keepaspectratio]{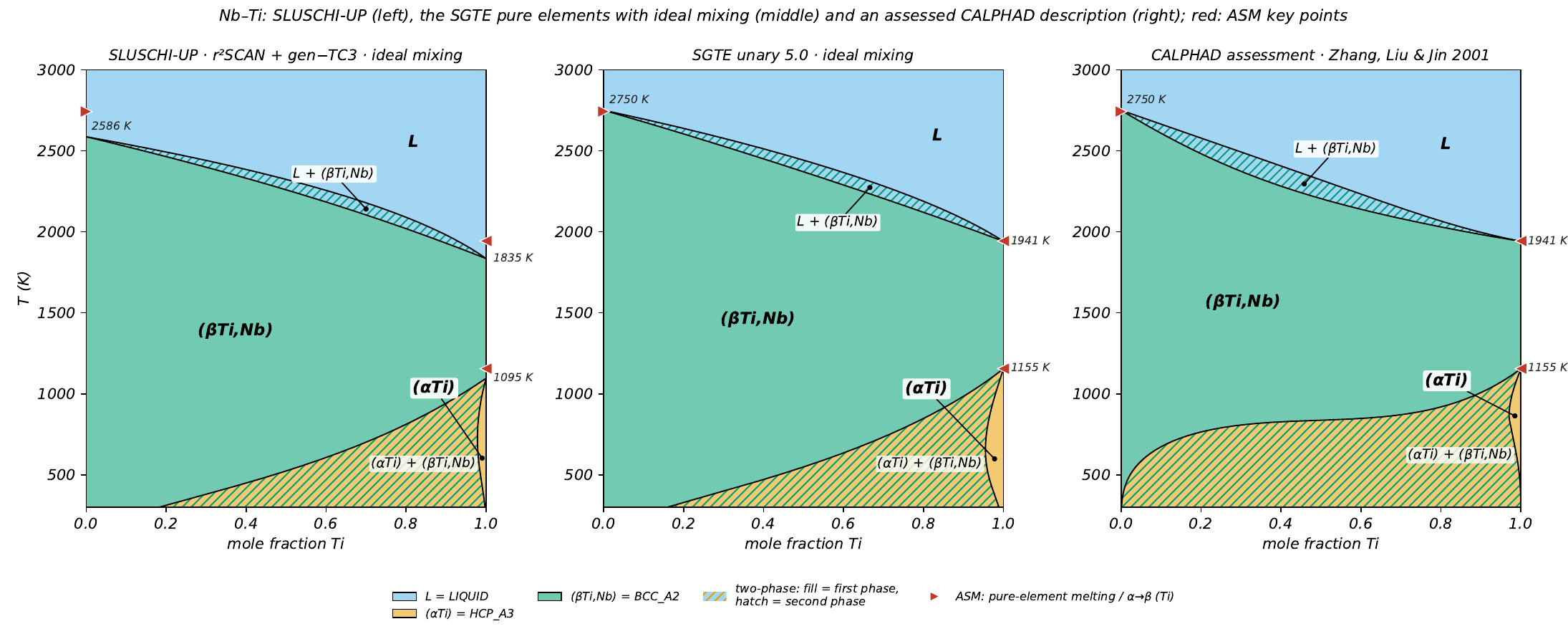}\\[1mm]
\includegraphics[width=\textwidth,height=0.280\textheight,keepaspectratio]{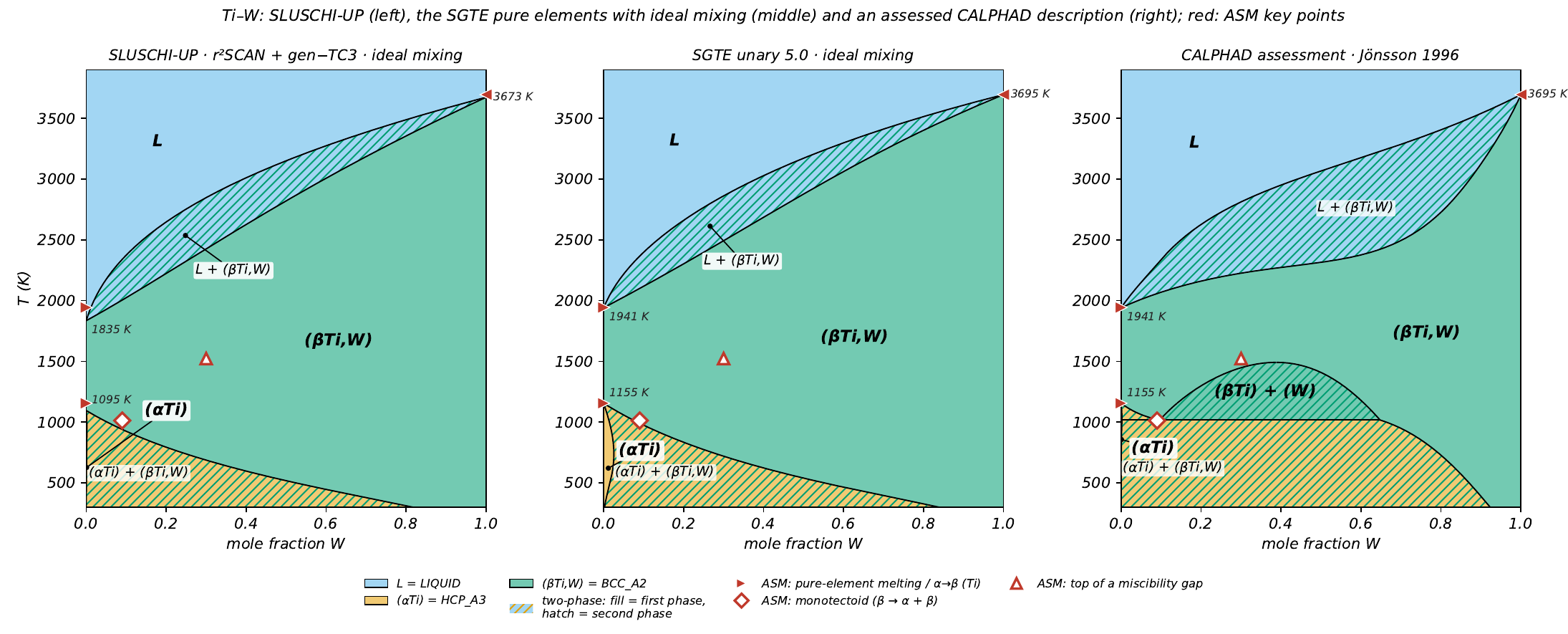}\\[1mm]
\includegraphics[width=\textwidth,height=0.280\textheight,keepaspectratio]{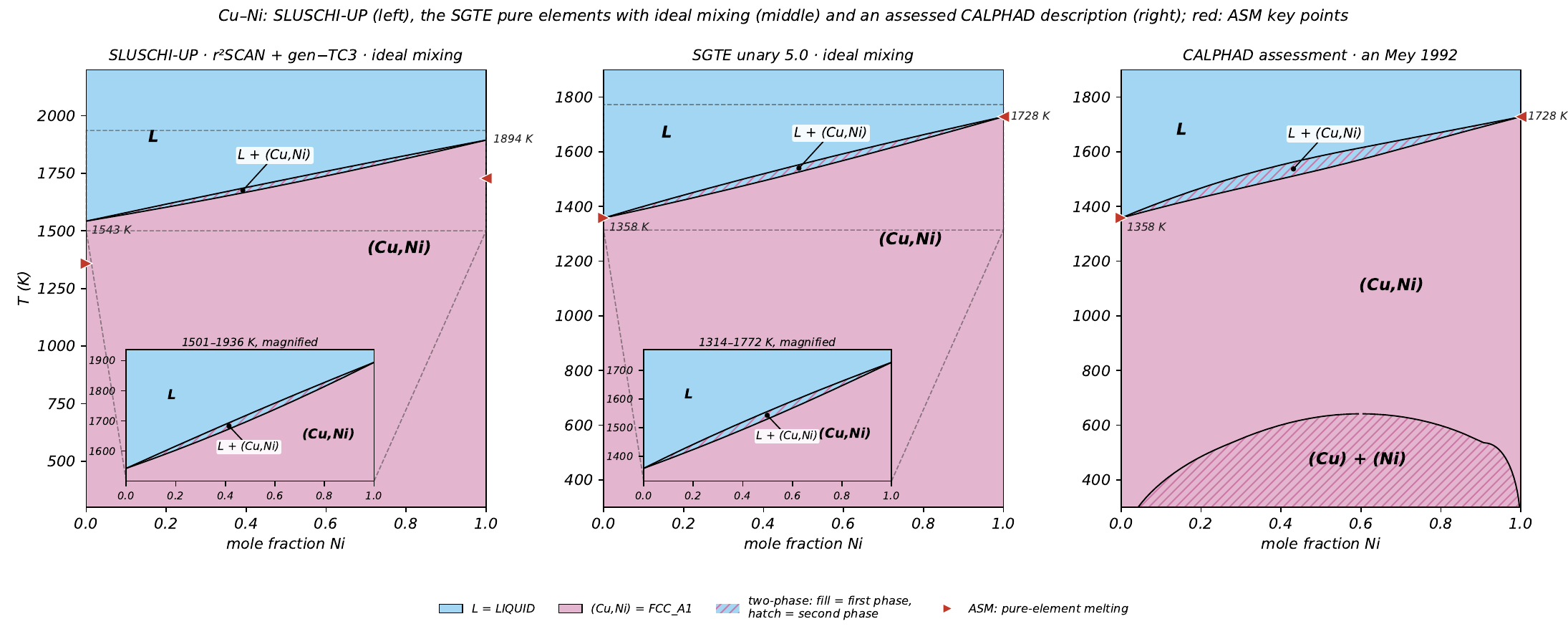}
\caption{\textbf{This work, SGTE pure elements with ideal mixing, and an assessed CALPHAD description.} Nb--Ti
(top), Ti--W (middle) and Cu--Ni (bottom). Left: this work, \trRTC, ideal mixing. Middle: SGTE Unary 5.0 pure
elements~\cite{Dinsdale1991} with ideal mixing. Right: the assessment named in the panel title, from the SGTE
collection~\cite{Hallstedt2025,Zhang2001NbTi,Jonsson1996TiW,anMey1992CuNi}. Red marks: key points of the
published evaluations~\cite{Murray1987,Massalski1990}. The middle and right panels are not first-principles. All
\nPairs{} comparisons are in Supplementary Fig.~\siref{fig:S-sbs}.}
\label{fig:sbs}
\end{figure*}

Fig.~\ref{fig:sbs} shows three examples. Nb--Ti has no invariant reaction, miscibility gap or congruent point in any
of the three diagrams, in agreement with the published diagram. At $x=0.5$, our liquidus lies \ctNbTiTot\,K from the
reference, the sum of \ctNbTiU\,K and \ctNbTiM\,K. In Ti--W, the reference has a bcc miscibility gap and a
monotectoid reaction. The middle diagram has neither, so both come from the excess terms, which ideal mixing cannot
produce. Cu--Ni is nearly ideal, and both contrasts are small at $x=0.5$ (\ctCuNiU{} and \ctCuNiM\,K). The diagrams
differ at low temperature, where ours lacks the fcc miscibility gap of the assessment; the gap requires an excess
term, which Section~\ref{sec:solution} adds.

\begin{figure}[t]
\centering
\includegraphics[width=\columnwidth]{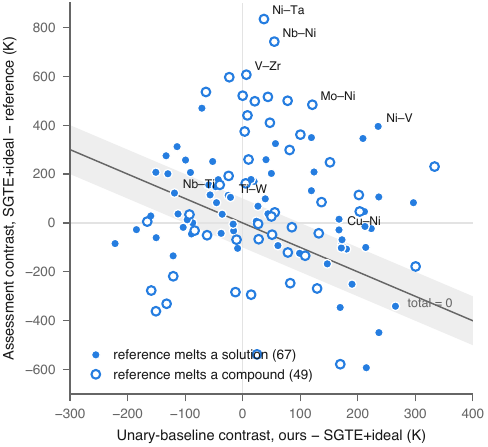}
\caption{\textbf{The two benchmark contrasts of the liquidus at equiatomic composition}, one point per pair
(\trRTC). Horizontal axis: this work minus SGTE pure elements with ideal mixing; vertical axis: SGTE pure elements
with ideal mixing minus the assessed reference. On the line of slope $-1$ the two contrasts cancel and our liquidus
equals the reference; the grey band marks agreement within 100\,K. Open symbols: the reference melts an intermediate
compound at $x=0.5$, which ideal mixing cannot form. Supplementary Table~\siref{tab:melt50} gives the solidus and
liquidus of every reference pair.}
\label{fig:contrasts}
\end{figure}

Fig.~\ref{fig:contrasts} applies Eq.~\eqref{eq:split} to the liquidus at $x=0.5$ for all \nContrast{} reference pairs
in which all three diagrams have a liquidus there. In the \nSolSol{} pairs whose reference melts a solid solution at
this composition, the unary-baseline contrast ranges from \unaryMin{} to \unaryMax\,K and the assessment contrast from
\mixMin{} to \mixMax\,K, and the two have opposite signs in \nOpposite{} of them. The totals range from \totMin{} to
\totMax\,K, with a mean absolute value of \totMAE\,K, compared with \unaryMAE{} and \mixMAE\,K for the two contrasts,
which partly cancel. The totals therefore do not measure accuracy: a final liquidus can agree with the reference even
when its inputs differ considerably from those of the benchmark descriptions. In the \nContrastCompound{} pairs whose
reference melts an intermediate compound at $x=0.5$, the assessment contrast includes the compound, which ideal
mixing cannot form; compounds are added in the next section. Table~\ref{tab:panels} compares the whole liquidus, at
every composition where both diagrams have one (Section~\ref{sec:panels}).

\subsection{Line compounds from the 0\,K convex hull}\label{sec:lc}

Ideal mixing cannot produce intermediate phases. The second stage of the route adds them, and as a first step we
use compounds that have already been computed: every compound on the Materials Project convex hull~\cite{Jain2013}
(database 2026.09.28) enters the databases of its pair as a line compound. Its Gibbs energy is the
composition-weighted sum of the Gibbs energies of our elements in their stable phases at 298.15\,K plus the Materials
Project formation energy. This is the Neumann--Kopp rule~\cite{Lukas2007}, with no entropy and no heat capacity of
formation. An ideal liquid would melt such compounds far too high, because the compounds have formation energies of
up to several tens of kJ\,mol$^{-1}$ and the liquid has none. We therefore give the liquid an excess Gibbs energy
fitted to the same hull, with two Redlich--Kister terms~\cite{Redlich1948} that do not depend on temperature and are
constrained to keep the excess energy convex in composition, so that the liquid cannot split into two. The solid
solutions remain ideal (Methods).

Of the \nPairs{} pairs, \lcPairs{} have compounds on the hull, \lcN{} compounds in all. Of the \lcAssessedTot{}
intermediate phases in the assessed diagrams, \lcAssessedNear{} have a counterpart among them at the same composition,
and \lcAssessedHit{} of these have the same structure or, where the assessment does not name one, are line compounds
there; these compounds take the assessed names (Methods). In the mixed hull of the Materials
Project~\cite{Kingsbury2022}, \lcRscan{} of the \lcN{} formation energies come from \rSCAN{} calculations and
\lcGGA{} from GGA. The fitted liquids deviate from the hull by a median root-mean-square of \lcRmsMed\,kJ\,mol$^{-1}$
(at most \lcRmsMax), and the convexity constraint is active in \lcConvex{} pairs. Under \trRTC, \lcStable{} of the
compounds appear in the diagrams, \lcStableFromLowText{} from 300\,K, and \lcNever{} never do. The compound databases
are traced and checked in the same way as the ideal ones, and \lcUnver{} points of their \lcTraces{} diagrams over
all treatments remain unverified.

\begin{figure*}[p]
\centering
\includegraphics[width=\textwidth,height=0.280\textheight,keepaspectratio]{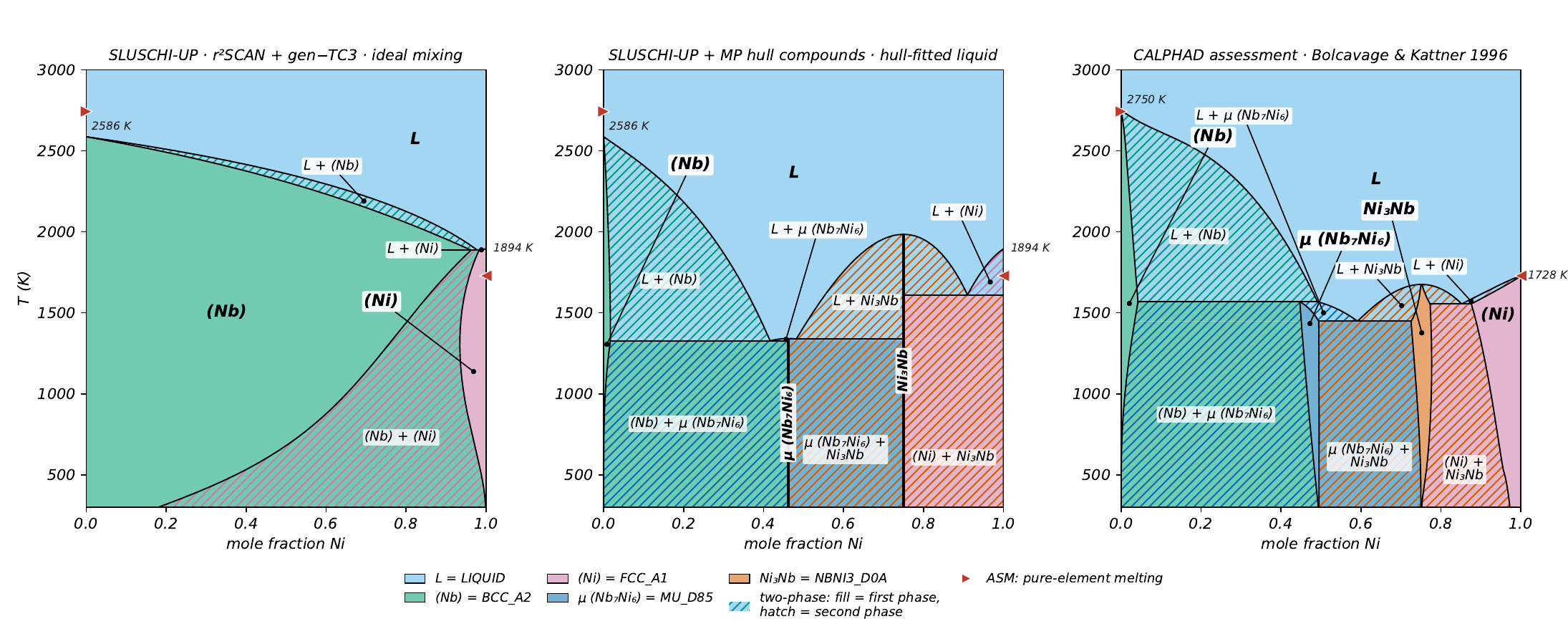}\\[1mm]
\includegraphics[width=\textwidth,height=0.280\textheight,keepaspectratio]{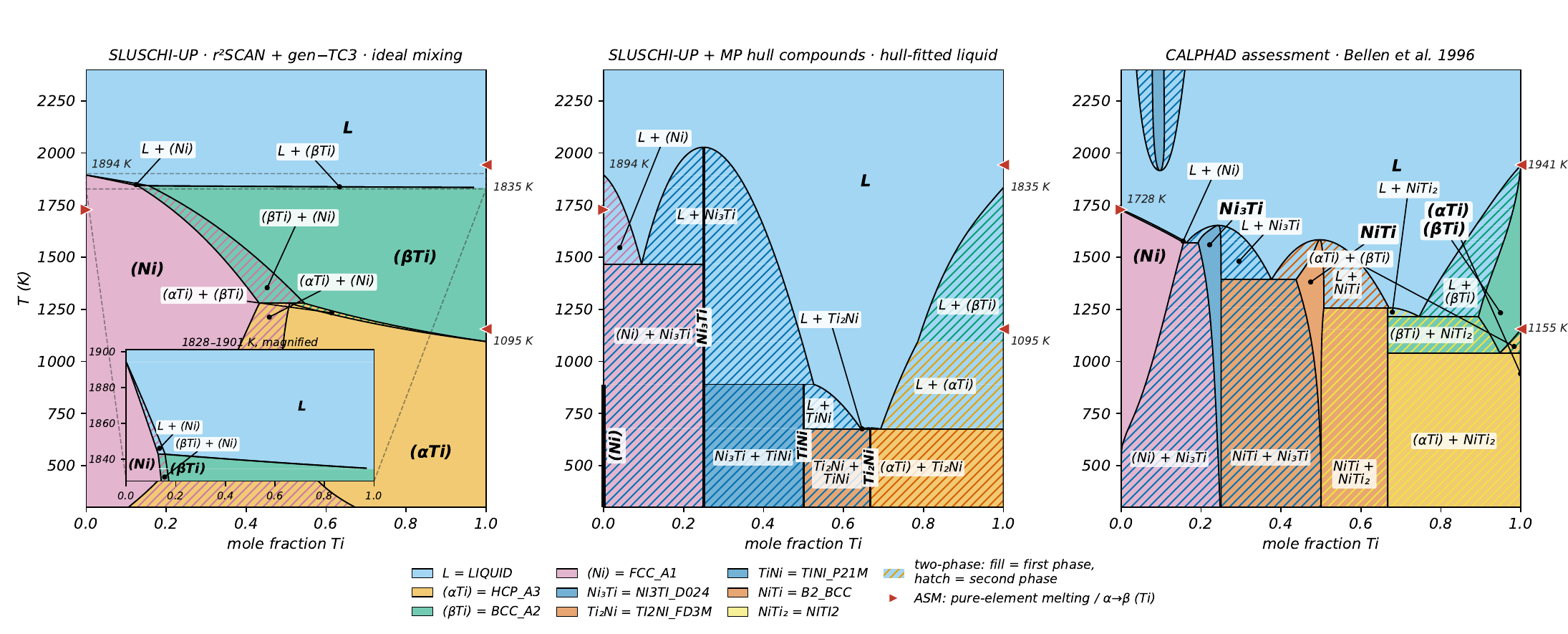}\\[1mm]
\includegraphics[width=\textwidth,height=0.280\textheight,keepaspectratio]{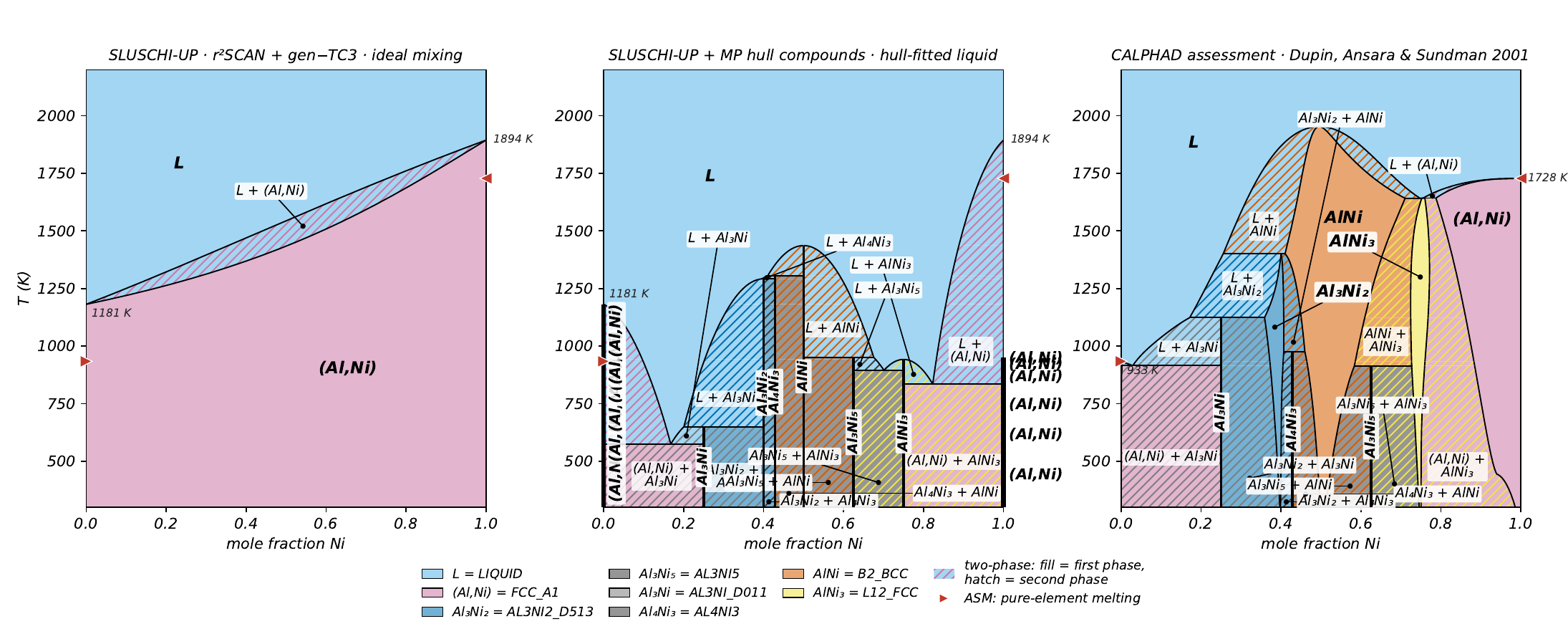}
\caption{\textbf{Line compounds from the Materials Project hull.} Nb--Ni, Ni--Ti and Al--Ni (top to
bottom). Left: this work, \trRTC, ideal mixing. Middle: the same with every compound on the Materials Project
convex hull as a line compound (Neumann--Kopp Gibbs energy on our elements plus the computed formation energy) and
the liquid's excess energy fitted to the same hull. Right: the assessment named in the panel
title~\cite{Hallstedt2025,Bolcavage1996NbNi,Bellen1996NiTi,Dupin2001AlNi}. Compounds that the assessment
contains take its phase names. Red marks: published pure-element transitions~\cite{Massalski1990}. The right panels
are not first-principles. All \lcPairs{} systems with compounds are in Supplementary Fig.~\siref{fig:S-lc}.}
\label{fig:lc}
\end{figure*}

Fig.~\ref{fig:lc} shows three systems. In Nb--Ni, the excess Gibbs energy of the hull-fitted liquid at $x=0.5$ is
close to the assessed value (\lcLiqNbNi{} against \lcLiqNbNiRef\,kJ\,mol$^{-1}$), and both compounds of the
assessment appear. Ni$_3$Nb melts congruently between two eutectics, as published, although \lcNbNiThreeTop\,K too
high, and the $\mu$ phase, which forms peritectically in the assessment, melts congruently \lcNbNiMuTop\,K below that
peritectic. In Ni--Ti all three compounds appear, but the convex two-term liquid cannot follow the skewed hull. It
lies \lcNiTiOffThree\,kJ\,mol$^{-1}$ above the formation energy of Ni$_3$Ti, which therefore melts \lcNiTiTop\,K too
high, and \lcNiTiOffOne{} and \lcNiTiOffTwo\,kJ\,mol$^{-1}$ below those of TiNi and Ti$_2$Ni, which are stable only up
to \lcTiNiTopOurs{} and \lcTiTwoNiTopOurs\,K (assessed: \lcTiNiTopRef{} and \lcTiTwoNiTopRef\,K). On the Ti side,
liquid remains down to \lcLLNiTi\,K (\lcLLNiTiRef\,K in the assessment). Al--Ni has the deepest liquid of the three
(\lcLiqAlNi{} against \lcLiqAlNiRef\,kJ\,mol$^{-1}$), and AlNi, the compound with the highest melting point in the
assessment, is stable only up to \lcAlNiTopOurs\,K, \lcAlNiTop\,K below its assessed melting point. In Mo--Ti
(Supplementary Fig.~\siref{fig:S-lc}), the hull contains TiMo$_3$, which is absent from the
assessment~\cite{COST507}. Next to an ideal bcc solution it survives up to \lcMoTiTop\,K, while the hull-fitted liquid
(\lcLiqMoTi{} against \lcLiqMoTiRef\,kJ\,mol$^{-1}$) lowers the lowest temperature with liquid to \lcLLMoTi\,K
(\lcLLMoTiRef\,K in the assessment).

\begin{figure*}[t]
\centering
\includegraphics[width=\textwidth]{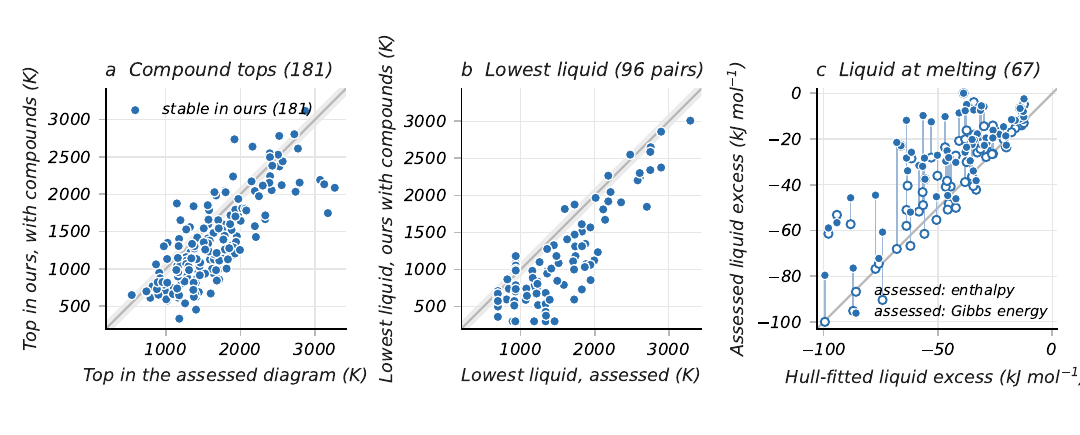}
\caption{\textbf{Line compounds against the assessed diagrams} (\trRTC). \textbf{a}, Upper end of the first
temperature range in which each compound is stable, this work against the assessment, for the \lcMatched{} compounds
that both contain; triangles at the bottom mark compounds that never appear in our diagrams. \textbf{b}, Lowest
temperature at which any liquid is stable, this work against the assessment. Grey band: within 100\,K. \textbf{c},
The liquid at the composition and assessed melting temperature of each of the \lcRatioN{} compounds that melt
congruently in the assessments: excess enthalpy (open) and excess Gibbs energy (filled) of the assessed liquid,
joined by a line, against the hull-fitted excess, which does not depend on temperature. Supplementary
Table~\siref{tab:lc} lists every compound.}
\label{fig:lctops}
\end{figure*}

Fig.~\ref{fig:lctops} collects the \lcMatched{} compounds that the assessed diagrams also contain. \lcNamedMissingText{}
Of the matched compounds, \lcWithin{} reach within 100\,K of their assessed upper temperature,
\lcEarly{} become unstable more than 100\,K too low (\lcEarlyThree{} of them by more than 300\,K) and \lcHigh{} remain
stable more than 100\,K too high. The median deviation is \lcMedian\,K, and \lcMatchedNeverText. Over \lcLLn{} pairs, the lowest temperature at which liquid is stable lies a median \lcLLmedAbs\,K \lcLLdir{}
the assessed one, and in \lcLiqThreeN{} pairs liquid survives down to 300\,K. Both observations point to the liquid.
At $x=0.5$, the excess Gibbs energy of the hull-fitted liquid is more negative than that of the assessed liquid in
\lcLiqDeeper{} of \lcLiqN{} pairs, by a median of \lcLiqDiffMed\,kJ\,mol$^{-1}$ (medians \lcLiqOursMed{} and
\lcLiqRefMed\,kJ\,mol$^{-1}$). The Materials Project formation energies, in contrast, lie a median
\lcEfDiffMed\,kJ\,mol$^{-1}$ below the assessed formation enthalpies of the \lcEfN{} compounds named after an assessed
phase, an error that would keep the compounds stable longer, not shorter (Methods). Fig.~\ref{fig:lctops}c separates
enthalpy from entropy for the \lcRatioN{} compounds that melt congruently in the assessments. At the composition and
assessed melting temperature of each compound, the excess enthalpy of the assessed liquid is a median \lcRatioH{} of
that of the hull fit (quartiles \lcRatioHlo--\lcRatioHhi), but its excess Gibbs energy is only \lcRatioG{}
(\lcRatioGlo--\lcRatioGhi) of it, because its excess entropy is negative in \lcSxsNeg{} of the \lcRatioN{} cases, by a
median of \lcSxsMed\,J\,mol$^{-1}$\,K$^{-1}$. The hull describes the energies of ordered compounds. A liquid fitted to
it acquires roughly their ordering energy but keeps the entropy of a random mixture, so it is too stable and the
compounds melt too early. The opposite error appears in the refractory systems. There, \lcRefractoryN{} compounds that
are absent from the assessments, such as \lcRefNames, remain stable up to temperatures between \lcRefLow{} and
\lcRefHigh\,K, because the bcc solution they compete with has no excess energy of its own.

\subsection{Solid solutions from the uMLIP}\label{sec:solution}

The third stage gives the solid solutions their excess terms. The energies it needs at 0\,K can be computed for
every pair with the same uMLIP as our MD. They are the energy of one solute atom in a 216- or 288-atom host on each
of the fcc, bcc and hcp lattices, and the energies of special quasirandom structures~\cite{Zunger1990} at 25, 50 and
75\,at.\%, all relaxed without constraints. A cell is used only if it stays on its lattice. Where a lattice is
unstable for an element in the uMLIP, as for bcc Ni or fcc Nb, the dilute limit on that lattice is taken from the
element's ground-state lattice with a larger uncertainty, and the quasirandom cells on that side of the composition
range are left out. Each excess energy is taken relative to the 0\,K end members of our own model on the same
lattice, never on another lattice, and is put on the energy scale of the uMLIP through the ground state of each
element. At most two temperature-independent Redlich--Kister terms are fitted to the points of a phase. A phase with
three or more points keeps one to check the fit, and a phase with only two takes two terms through both. The ideal
entropy of mixing is kept. The same energies give the compounds their
homogeneity ranges: a sublattice is allowed to mix where an antisite costs between 0 and 0.8\,eV relative to the
uMLIP's own tie line, with the far end members taken from our own phases. In pairs without hull compounds, the liquid
takes the excess term of the solid that melts (Methods). Nothing is fitted to an assessment. The diagrams of every
pair were reviewed, and the databases of all \pnAvailSeven{} pairs are released, \fixLaterN{} of them with artefacts
that the review lists for later correction (Methods).

With these terms, the terminal solid solutions come close to the assessed ones (Fig.~\ref{fig:progression}; all
pairs are shown in Supplementary Fig.~\siref{fig:S-solution}). Over the \pnCommon{} pairs that have a reference and
every stage, the mean error of the largest solubility at each edge falls from \pnCSolOne\,at.\% with ideal mixing and
\pnCSolFour\,at.\% with the hull compounds to \pnCSolSeven\,at.\% with the solution terms (Table~\ref{tab:panels}).
Miscibility gaps, which ideal mixing cannot form, appear where the assessments have them. The fcc gap of Cu--Ni
reaches \pnCuNiGapSeven\,K (\pnCuNiGapRef\,K in the assessment), and the bcc gap of Ti--W reaches \pnTiWGapSeven\,K
(\pnTiWGapRef\,K). The liquidus improves less. Over the same pairs, its median error is \pnCLiqMedOne,
\pnCLiqMedFour{} and \pnCLiqMedSeven\,K at the three stages, because the hull-fitted liquid of the second stage is too
stable (Section~\ref{sec:lc}). The solution terms are also static. They contain no excess entropy, and they carry the
energies of the uMLIP rather than the \rSCAN{}-corrected energies of the element data.

\begin{figure*}[p]
\centering
\includegraphics[width=\textwidth,height=0.280\textheight,keepaspectratio]{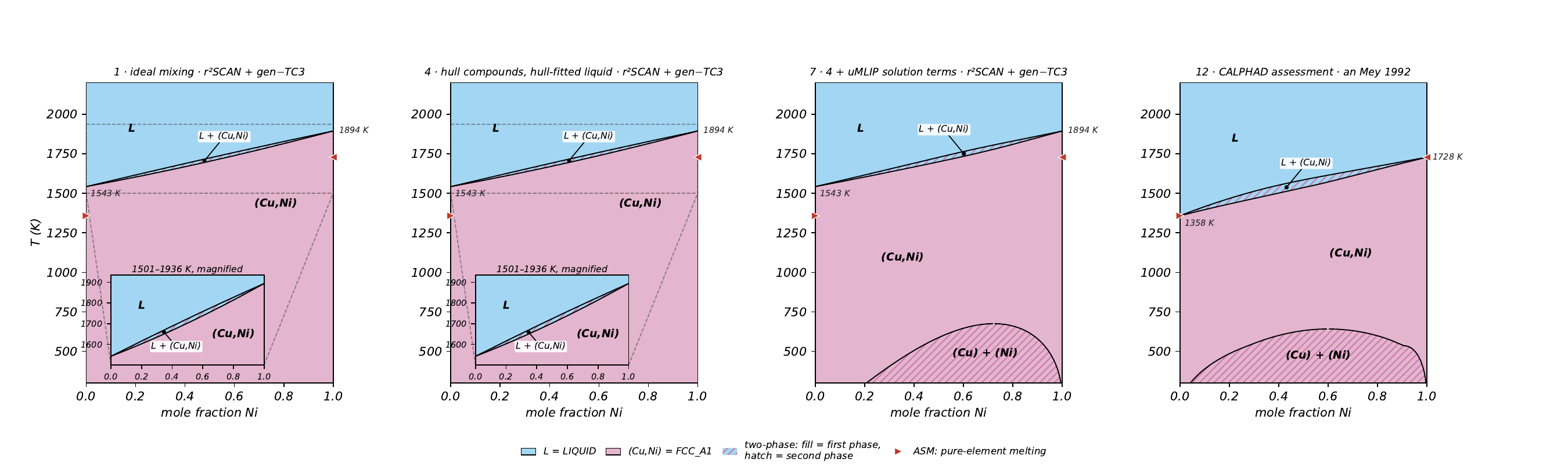}\\[1mm]
\includegraphics[width=\textwidth,height=0.280\textheight,keepaspectratio]{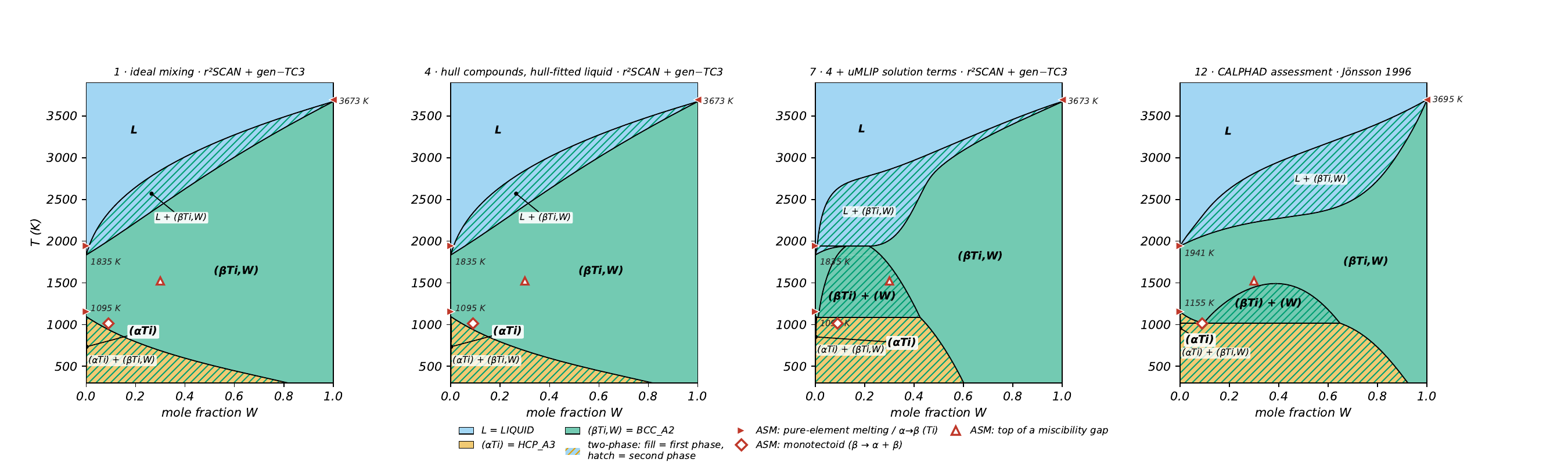}\\[1mm]
\includegraphics[width=\textwidth,height=0.280\textheight,keepaspectratio]{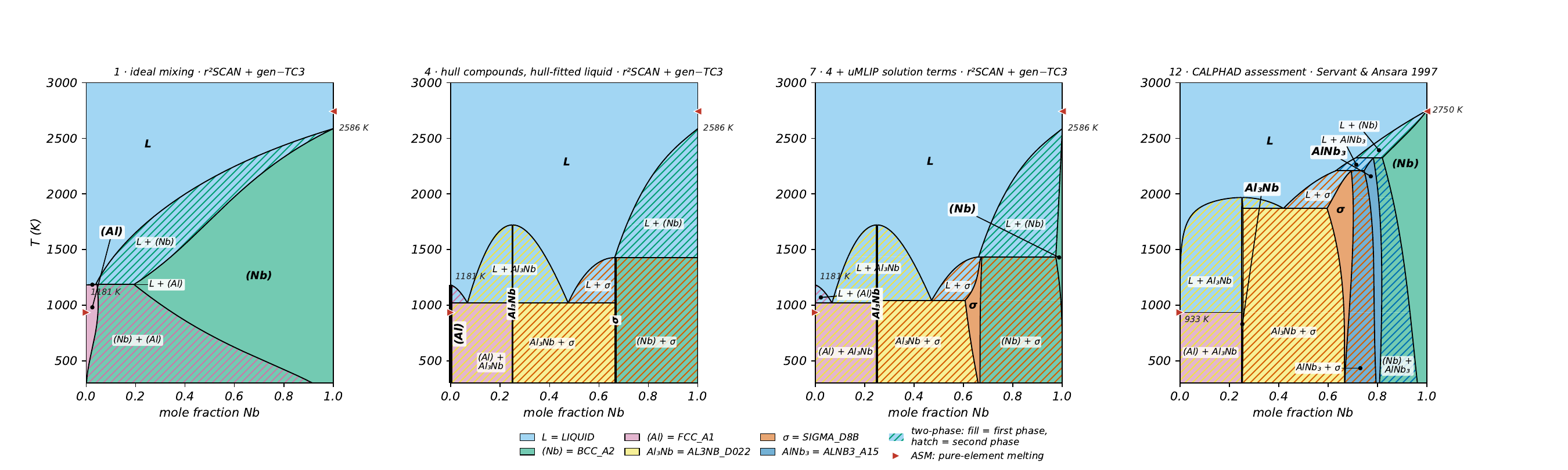}
\caption{\textbf{Three stages of first-principles diagrams against the assessment.} \progA, \progB{} and \progC{} (top
to bottom), \trRTC. Panel numbers as on the website. 1: ideal mixing. 4: with the Materials Project hull compounds
and the hull-fitted liquid (identical to 1 in a pair without hull compounds). 7: with excess terms for the solid
solutions and the compounds from the uMLIP, relative to our own phases. 12: the assessment named in the panel
title~\cite{Hallstedt2025}, not first-principles. Red marks: published pure-element transitions~\cite{Massalski1990}.}
\label{fig:progression}
\end{figure*}

\subsection{Alloy molecular dynamics}\label{sec:md}

\begin{figure*}[t]
\centering
\includegraphics[width=\textwidth]{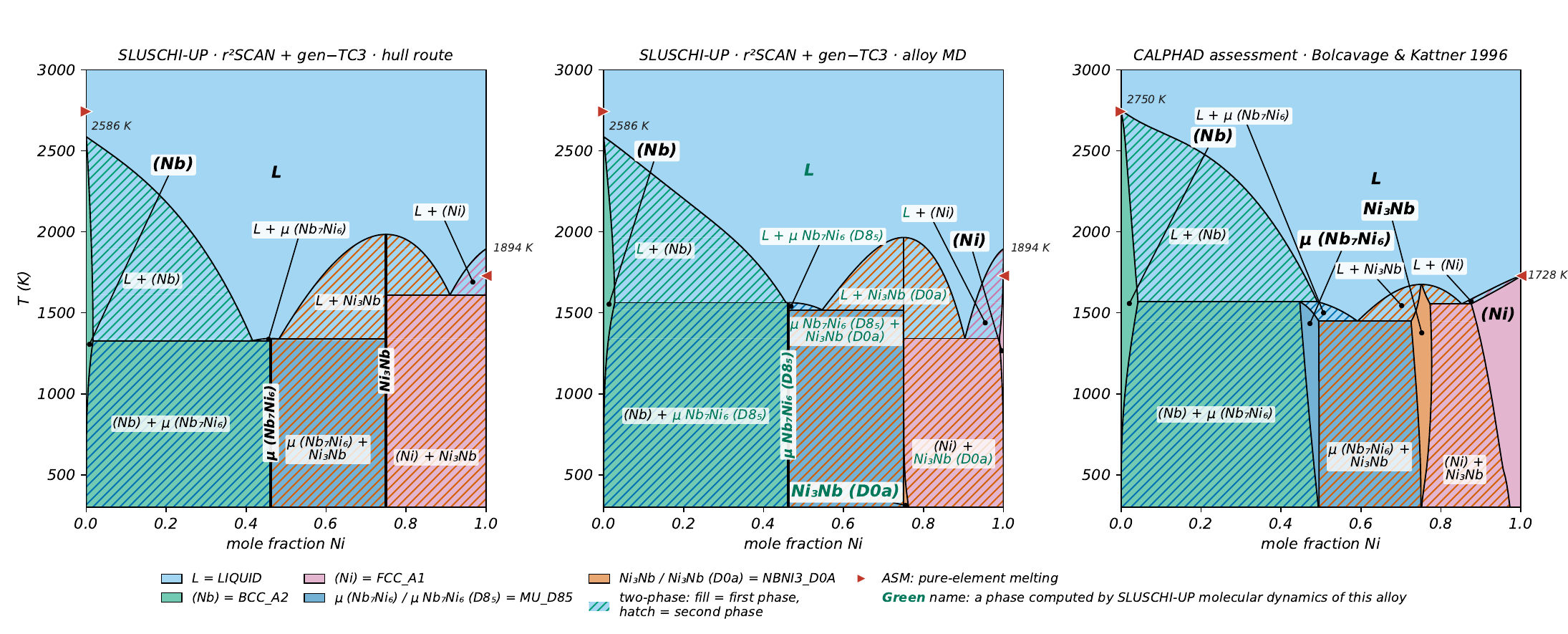}
\caption{\textbf{Nb--Ni from alloy molecular dynamics} (\trRTC). Left: the hull route of Section~\ref{sec:lc},
with the Materials Project compounds and the hull-fitted liquid. Middle: the liquid, Ni$_3$Nb and $\mu$ from
\mdJobs{} SLUSCHI-UP jobs (their names in green, as on the website), with the uMLIP terms of
Section~\ref{sec:solution} for the solid solutions and for
Ni$_3$Nb; first-principles throughout. Right: the assessment~\cite{Bolcavage1996NbNi}, not first-principles. Red
marks: published pure-element transitions~\cite{Massalski1990}.}
\label{fig:md}
\end{figure*}

The last stage computes the alloy liquid and the compounds on the same platform as the elements.
Fig.~\ref{fig:md} shows the result for Nb--Ni. For this pair, \mdJobs{} SLUSCHI-UP jobs, run with the same potential
and entropy method as the elements, sample the liquid at 25, 50 and 75\,at.\% Nb and the compounds Ni$_3$Nb and $\mu$
(Nb$_7$Ni$_6$) in their Materials Project structures. The excess Gibbs energy of the liquid and the formation Gibbs
energies of the compounds are obtained from the MD energies and MDS entropies relative to the pure elements and are
fitted with Redlich--Kister terms linear in temperature (Methods). Because the MDS entropy of the liquid already
includes the entropy of mixing, no ideal term is added to it, and its configurational part is taken in full, without
the factor \sconfScale{} of the element liquids (Methods). The solid solutions and the homogeneity range of
Ni$_3$Nb take the uMLIP terms of Section~\ref{sec:solution}, and nothing is taken from the hull or the assessment. The
terms are computed in the frame of the runs, against our element functions under \trMDS, and carried over, relative to
the elements, into the main treatment, \trRTC. Each run contributes its own \rSCAN{} correction from DFT reruns of the
jobs, and each compound its own \TC{} increment where its job page gives one (Methods).

At 298\,K, the formation Gibbs energies of the compounds, \mdThreeGf{} (Ni$_3$Nb) and \mdMuGf\,kJ\,mol$^{-1}$ ($\mu$),
lie below the GGA values of the Materials Project, \mdThreeMP{} and \mdMuMP\,kJ\,mol$^{-1}$. Their own \rSCAN{}
corrections, \mdThreeRtwo{} and \mdMuRtwo\,kJ\,mol$^{-1}$ on average, lower them from \mdThreeGfNoRtwo{} and
\mdMuGfNoRtwo\,kJ\,mol$^{-1}$. Their formation entropies, \mdThreeSf{} and \mdMuSf\,J\,mol$^{-1}$\,K$^{-1}$, are small,
so for these two compounds the Neumann--Kopp rule of the hull route holds. The two routes differ in the liquid. At
1{,}700\,K and 25, 50 and 75\,at.\% Ni, the Gibbs energy of mixing of the computed liquid lies
\mdGdevMin--\mdGdevMax\,kJ\,mol$^{-1}$ below the assessed one, further than that of the hull-fitted liquid, which
deviates by up to \mdGhullMax\,kJ\,mol$^{-1}$. With these terms, Ni$_3$Nb melts congruently between two eutectics,
and (Ni) dissolves up to \mdNbInNi\,at.\% Nb (hull route \mdHullNbInNi, assessment \mdRefNbInNi). The $\mu$ phase
melts congruently at \mdMuMelt\,K, only \mdMuGap\,K above the (Nb)\,+\,L\,+\,$\mu$ eutectic, so the diagram just
misses the assessed peritectic formation of $\mu$ from (Nb) and liquid. The hull route melts $\mu$ congruently as
well, at \mdHullMuMelt\,K. The diagram is traced and checked like the others, with \mdUnverText.

The temperatures of the invariant reactions differ from the assessed ones mainly on the Ni side. On the Nb side,
L\,+\,$\mu$\,+\,Ni$_3$Nb and (Nb)\,+\,L\,+\,$\mu$ lie \mdDLMuThree{} and \mdDNbLMu\,K from them, the
(Ni)\,+\,L\,+\,Ni$_3$Nb eutectic lies \mdDNiLThree\,K from it, and Ni$_3$Nb melts at \mdThreeMelt\,K, against
\mdRefThreeMelt\,K in the assessment. The elements also deviate: under \trRTC, Nb melts at \mdTmNb\,K and Ni at
\mdTmNi\,K, \mdDTmNb{} and \mdDTmNi\,K from experiment. Section~\ref{sec:finetune} separates the contributions of the
elements and of Ni$_3$Nb from that of the alloy terms.

The same stage also adds compounds and liquids one at a time. An automatic run ranks the compound phases that the
assessments have and a pair's diagram lacks, together with the liquids of the pairs, and computes them with MDS jobs
as computing slots become free (Methods). The assessments thus decide what is computed and at which temperatures, but
not the result. Because of this choice, the changes in distance over these pairs are not an unbiased measure of how
well the stage predicts. The run also recomputes hull compounds that the assessments lack, to test whether they remain
stable. Each result enters panel~10 as it arrives, with its own \rSCAN{} correction, next to the pair's hull
compounds from panel~7 and its solid-solution terms (below). A computed compound replaces the hull compound of the
same Materials Project entry. Until the pair's own liquid has been computed, panel~7's liquid serves as a labelled
stand-in.
In \mdAllHullList, the run has recomputed every hull compound, so no compound in these pairs keeps the zero entropy of
formation of the hull route. The run has added \mdRunPairsWord{} pairs, with \mdRunCmpWord{} compounds in
\mdRunCmpPairsWord{} of them and the liquids of \mdRunLiqWord{} (Supplementary Table~\siref{tab:mdspairs}). Runs at
two or more temperatures exist for \mdRunTwoTCmpWord{} of the compounds and \mdRunTwoTLiqWord{} of the liquids, and
runs at three compositions for \mdRunThreeXWord{} liquids. Of the compounds, \mdRunStableWord{} become stable. A15
Mo$_3$Ir forms at \mdMoIrLo\,K and is stable up to \mdMoIrHi\,K, compared with \mdMoIrRefLo--\mdMoIrRefHi\,K in the
assessment. With its own liquid, C15 HfV$_2$ is stable up to \mdHfVTop\,K, about \mdHfVGap\,K below its assessed
congruent melting point of \mdHfVRefMelt\,K, and the phase-fraction distance of Hf--V to its assessment changes from
\mdHfVDSeven{} (panel~7) to \mdHfVDTen. The other \mdRunNeverWord{} compounds never become stable, and all but
\mdNeverNoRefWord{} of them are phases of the assessments. These two are Ag$_3$Au and AgAu$_3$ in Ag--Au, which the
hull has and the assessment lacks. Once computed, they become unstable, and the distance of Ag--Au falls from
\mdAgAuDSeven{} to \mdAgAuDTen. With its own liquid, the distance of V--Zr changes from \mdZrVDSeven{} to
\mdZrVDTen, while C15 ZrV$_2$ lies \mdZrVGf\,kJ\,mol$^{-1}$ above its elements at \mdZrVT\,K. The \mdNoCmpWord{}
pairs without compounds, \mdNoCmpList, receive only their own liquids. \mdNoCmpGapText{}
\mdHotText

The stage also samples solid solutions. A fcc, bcc or hcp phase with a large single-phase field on our own diagrams
is run in the solid with SLUSCHI-UP jobs of random cells at two compositions, or three where a check of the fit asks
for one, below our solidus (Methods). Its
Redlich--Kister terms, each linear in temperature, then pass through the kept runs, while the phases without kept
runs keep panel~7's uMLIP terms at 0\,K. Here our own diagrams, not the assessments, decide what is run. So far
\mdSsPhaseWord{} phases in \mdSsPairWord{} pairs take such terms, and \mdSsOnlyWord{} of these pairs enter panel~10
with them alone, beside panel~7's liquid and hull compounds (Supplementary Table~\siref{tab:mdspairs}).

Over the \mdTenRefWord{} pairs of panel~10 with an assessment, all but \mdTenNoRefList, the median distance falls
from \mdRunDSevenMed{} (panel~7) to
\mdRunDTenMed, a paired median change of \mdRunDiff{} (95\% bootstrap interval \mdRunDiffCI). The fall comes from
the solid state. Where the assessment has no liquid, the median distance falls from \dSplitMdSevenSol{} to
\dSplitMdTenSol, and where it has liquid it \dSplitMdLiqText. In \mdNameGainList, the computed compound carries the
assessed name, while the hull compound of the same entry in panel~7 keeps its own name under the naming rule
(Methods). If panel~7 is scored with that compound under the computed name, its median is \mdRunDSevenNamedMed, and
\mdNameOnlyText. \mdFallSameRiseText{} Most phases have runs at only one or two temperatures, and
\mdTenStandInWord{} of the \mdTenPairsWord{} pairs still use panel~7's liquid, so these diagrams are intermediate
steps of the run
rather than final results.

\subsection{In-sample sensitivity: adjustments to published data (not first-principles)}\label{sec:finetune}

How large a change in the Gibbs energies would make the diagrams agree with published key points? We treat this as
a sensitivity test. The adjustment is fitted to the same key points on which it is scored, so its residuals measure
the flexibility of the adjusted model rather than its predictive power, and no key point is held out. This section
is the only one in which we fit experimental or assessed data. Starting from the \trRTC{} databases, we change the
Gibbs energy of each phase of each element by $\Delta G(T)=a+bT+cT^2$, with one change used in every diagram that
contains the element. In the \ftExcessPairs{} pairs that have a published binary key point, we also add
Redlich--Kister excess terms~\cite{Redlich1948} to the solution phases that take part in a key point and to a few
neighbouring phases (Methods). The changes minimise
\begin{equation}
\mathcal{L}=\sum_k\left(\frac{y_k-y_k^*}{\sigma_k}\right)^2+\lambda\left(\frac{\lVert\Delta G\rVert}{1\,\mathrm{kJ\,mol^{-1}}}\right)^2,
\label{eq:loss}
\end{equation}
where $y_k$ are the computed key-point observables (transition temperatures and compositions), $y_k^*$ the
published values with uncertainties $\sigma_k$, and $\lVert\Delta G\rVert^2$ the mean-square change of each Gibbs
energy over its temperature (and composition) range, summed over all \ftTerms{} of them. The weight $\lambda$ is
chosen by the discrepancy principle~\cite{Morozov1966}, so that the misfit equals the number of key-point values. The
fit is global over all \nPairs{} pairs. Each element keeps its published sequence of stable phases, no other phase
may fall below the common tangent at a key point, and miscibility gaps that no key point requires are forbidden
(Methods); phase fields away from the key points are not otherwise constrained. The resulting databases and diagrams
are labelled as not first-principles wherever they appear.

\begin{figure*}[t]
\centering
\includegraphics[width=\textwidth]{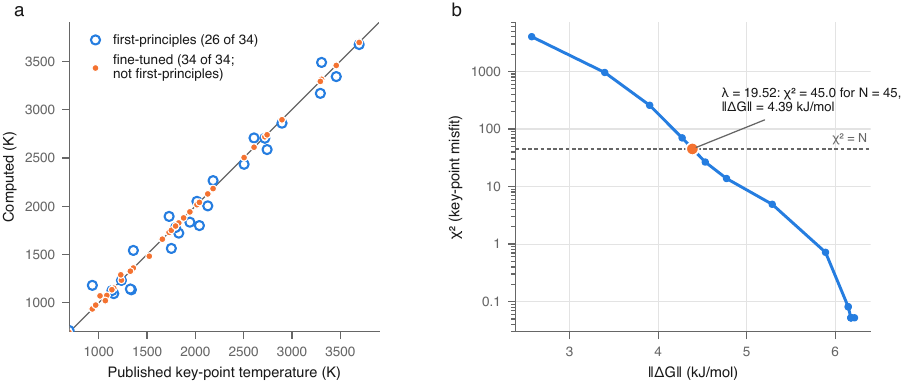}\\[2mm]
\includegraphics[width=\textwidth]{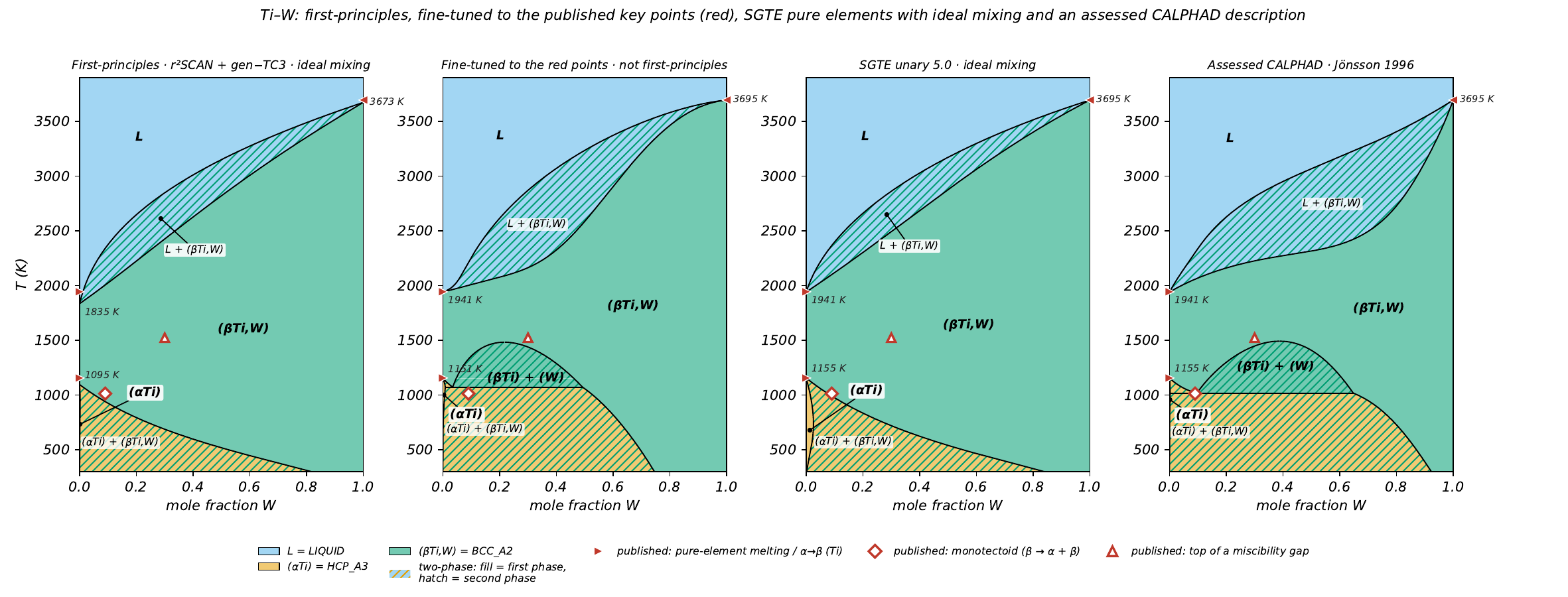}
\caption{\textbf{In-sample adjustment to published key points (not first-principles)}.
\textbf{a}, Key-point temperatures: first-principles with ideal mixing (open; key points without a
first-principles counterpart, such as a gap that ideal mixing cannot form, are left out) and fine-tuned (filled),
against the published values.
\textbf{b}, Trade-off between key-point misfit $\chi^2$ and the size of the change $\lVert\Delta G\rVert$ over
$\lambda$; the chosen $\lambda$ satisfies $\chi^2=N$. \textbf{c}, Ti--W: first-principles (\trRTC, ideal mixing),
fine-tuned, SGTE pure elements with ideal mixing, and the assessment of Ref.~\cite{Jonsson1996TiW}, with the
published key points in red.}
\label{fig:finetune}
\end{figure*}

Fig.~\ref{fig:finetune} and Supplementary Table~\siref{tab:keypoints} show the result. At $\lambda=\ftLambda$,
$\chi^2=\ftChi$ for $N=\ftN$ values, and the largest residual is \ftMaxRes$\sigma$; $\chi^2=N$ holds by the choice of
$\lambda$. The change required is $\lVert\Delta G\rVert=\ftNorm$\,kJ\,mol$^{-1}$ over \ftTerms{} Gibbs energies,
equivalent to a uniform change of \ftPerTerm\,kJ\,mol$^{-1}$ in each, for this choice of basis, norm and constraints.
In Ti--W (Fig.~\ref{fig:finetune}c), the fitted miscibility gap and monotectoid resemble the assessed diagram, as they
must, since the monotectoid is one of the fitted key points. The size of the change also ranks the treatments.
Starting from the other three, the fit needs $\lVert\Delta G\rVert$ of up to \qNormNative\,kJ\,mol$^{-1}$ (\trMDS),
compared with \qNormMain{} from \trRTC.

The fit also shows the limits of matching key points alone. A feature that no key point constrains is free to go
wrong, and phases that no key point involves can widen. After the fit, the fcc solution of Au dissolves up to
\ftArtAuFT\at{} of Ti, Zr or Hf, compared with \ftArtAuFP\at{} before, and the hcp solutions of Hf, Ti, Y and Zr
dissolve up to \ftArtAlFT\at{} Al, compared with \ftArtAlFP\at, itself an artefact of ideal mixing. The hcp$\to$bcc
transition of Y moves by \ftYshift\,K to meet its published temperature, a change constrained only by the two key
points of Y itself. A fine-tuned database therefore indicates the size of the correction that is needed; it is not a
substitute for an assessment.

Two smaller in-sample exercises follow the same logic. The liquid of the line compounds lacks the negative excess
entropy of the assessed liquids (Section~\ref{sec:lc}), so we scale the hull-fitted liquid terms of every pair by a
single factor, \lcScale. This value lies near the median of the factors $f^*$ at which the \lcFstarN{} compounds
that melt congruently in the assessments would melt at their assessed temperatures (quartiles \lcFstarQlo{} and
\lcFstarQhi; Methods). Scaling changes the median deviation of these melting points from the assessed values from
\lcCongOneMed{} to \lcCongScMed\,K and their mean absolute deviation from \lcCongOneMAE{} to \lcCongScMAE\,K;
\lcCongScWithin{} of them, compared with \lcCongOneWithin{} before, lie within 100\,K. Because the factor was chosen on
these values, this is not a test. Over all \lcscMatched{} matched compounds, the median deviation of the upper
temperature changes from \lcMedian{} to \lcscMedian\,K (\lcscWithin{} within 100\,K, \lcscEarly{} more than 100\,K too
low and \lcscHigh{} more than 100\,K too high), and that of the lowest temperature with liquid, over the \lcLLn{}
pairs, from \lcLLmed{} to \lcscLLmed\,K. A single factor centres the errors but leaves much of their spread: $f^*$ is
below 0.7 for \lcFstarBelow{} compounds and above 1 for \lcFstarAbove, so the entropy missing from the hull fit varies
from system to system.

The scaled databases are then fine-tuned in two stages (panel 6 on the website). The first stage adjusts the elements
to their key points, as above ($\lambda=\lcscftLambda$, $\chi^2=\lcscftChi$ for $N=\lcscftN$,
$\lVert\Delta G\rVert=\lcscftNorm$\,kJ\,mol$^{-1}$). By itself, it shifts the melting points of the \cmElemN{}
compounds with a measured melting point by a median of \cmElemShiftAbsMed\,K (quartiles \cmElemShiftQlo{} and
\cmElemShiftQhi\,K). The largest increases, of up to \cmElemShiftMax\,K, occur in compounds of Au, whose own melting
point the fit raises by \lcFtTmAu\,K. After this stage, the compounds still melt a median of \cmStartMed\,K from their
measured melting points, so over the set the errors of the elements account for only a small part of those of the
compounds. The second stage therefore fits the compounds themselves. For the \cmNSix{} compounds in \cmPairsSix{} pairs
whose congruent melting point is given by the MAPP melting-temperature database~\cite{Hong2021MAPP,Hong2022PNAS} and
confirmed by the pair's assessment, the Gibbs energy of each compound receives one term $bT$, an entropy of formation
that leaves the Materials Project formation energy unchanged. These terms are fitted with the same loss
($\lambda=\cmLambdaSix$, $\chi^2=\cmChiSix$ for $N=\cmNSix$), and the other compounds of these pairs follow their
neighbours (Methods). This stage changes the Gibbs energies more than the first, with
$\lVert\Delta G\rVert=\cmNormSix$\,kJ\,mol$^{-1}$. After both stages, the databases melt the \lcCongScFtN{} compounds
that melt congruently in the assessments a median of \lcCongScFtMed\,K from the assessed temperatures (mean absolute
deviation \lcCongScFtMAE\,K), as they are fitted to do. The same two stages, with the same key points, are applied to
the databases with the solution terms, and the result is the starting point of panel 9 (Section~\ref{sec:panels}).

The databases from alloy MD go through the same two stages, which give the starting point of panel 11. They take the
element changes of panel 6 unchanged and then the compound stage, which in Nb--Ni fits Ni$_3$Nb towards its measured
congruent melting point of \mdFtThreeTarget\,K with one term $bT$, $b=\mdFtThreeB$\,J\,mol$^{-1}$\,K$^{-1}$. After the
stage for the elements, Ni$_3$Nb melted at \mdFtThreeStart\,K, and the regularized fit stops \mdFtThreeOff\,K above the
key point. This separates the contributions of the elements and of Ni$_3$Nb to the invariants of Nb--Ni from alloy MD
(Section~\ref{sec:md}). With Nb and Ni melting at \mdFtTmNb{} and \mdFtTmNi\,K and Ni$_3$Nb at \mdFtThreeMelt\,K, the
three invariants fall by \mdFtDropMin--\mdFtDropMax\,K, to \mdFtLowMin--\mdFtLowMax\,K below the assessed ones. In the
first-principles diagram, the melting points of Ni and Ni$_3$Nb, which are too high, thus raise the invariants by
about that amount, and the remaining error lies in the alloy terms.

\subsection{Twelve diagrams per system}\label{sec:panels}

\begin{figure*}[p]
\centering
\includegraphics[width=0.95\textwidth,height=0.840\textheight,keepaspectratio]{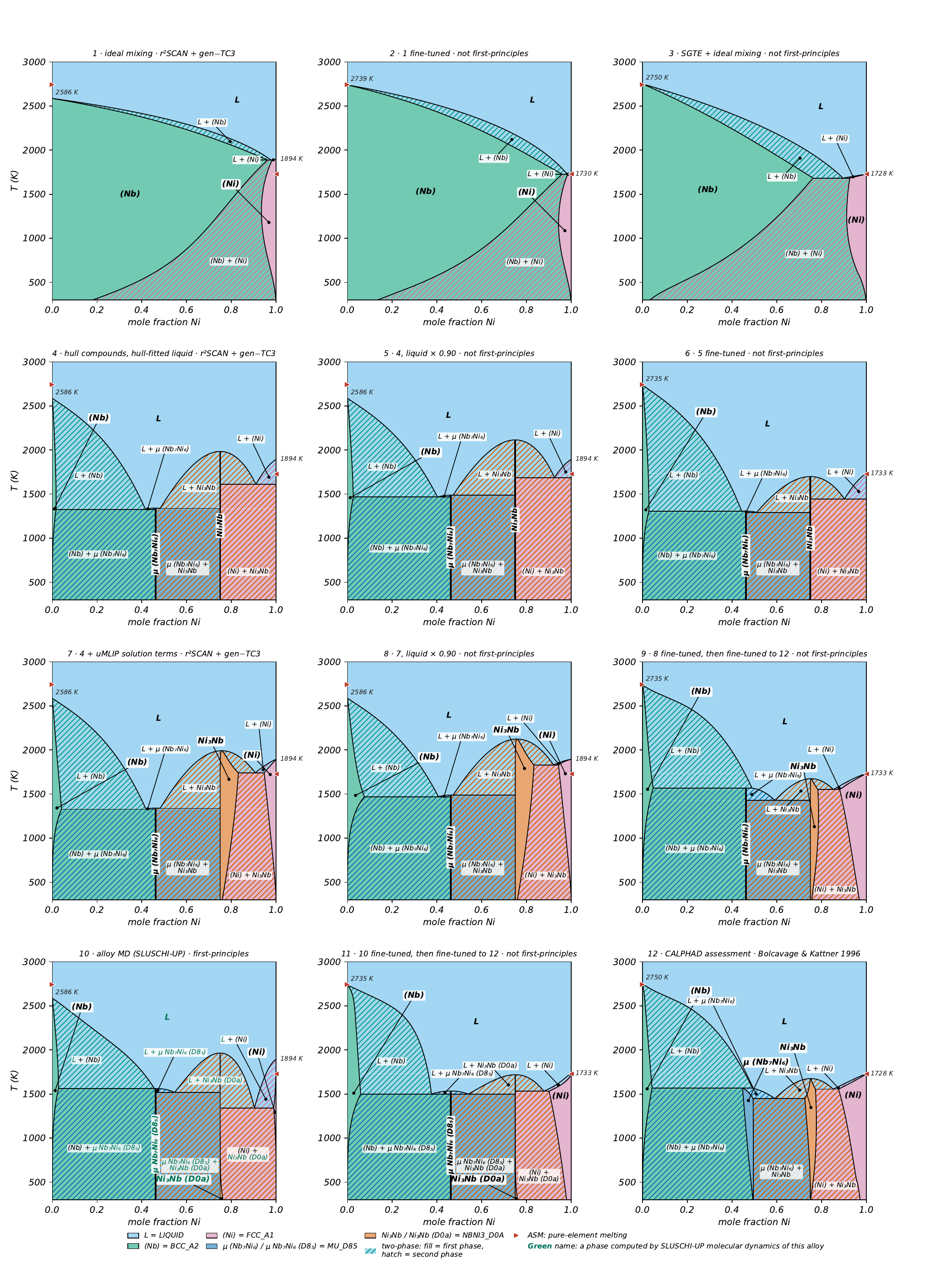}
\caption{\textbf{The twelve diagrams of Nb--Ni}, as on the website. Rows, top to bottom: ideal mixing; the Materials
Project hull compounds with the hull-fitted liquid; with the uMLIP solution terms; alloy MD, beside the
assessment. First column (1, 4, 7, 10): first-principles. In panel~10, green names mark the phases computed by SLUSCHI-UP
molecular dynamics of the alloy. Not first-principles: 2 and 6, fine-tuned to published
key points; 9 and 11, fine-tuned to them and then to the assessment (Methods); 5 and 8, the liquid excess
$\times\lcScale$; 3, SGTE pure elements with ideal mixing; 12, the
assessment~\cite{Bolcavage1996NbNi}. Panels 1, 2 and 4--11 use \trRTC. Red
marks: published pure-element transitions~\cite{Massalski1990}.}
\label{fig:panels}
\end{figure*}

The website shows each pair as a grid of up to twelve diagrams (Fig.~\ref{fig:panels} for Nb--Ni). The rows follow
the stages: ideal mixing (panels 1--3), the hull compounds with the hull-fitted liquid (4--6), the uMLIP solution
terms (7--9) and alloy MD (10 and 11), next to the assessment (12). The first column holds the first-principles
diagram of each stage. All other panels are labelled as not first-principles. They are the same database with its
liquid excess scaled by \lcScale{} (5 and 8); a database fine-tuned to the key points (2, 6, 9 and 11;
Section~\ref{sec:finetune}), which in panels 9 and 11 is then fine-tuned to the assessment itself (Methods); and the
two comparisons, SGTE pure elements with ideal mixing (3) and the CALPHAD assessment (12). A panel is shown only after
its database has passed its checks. Every pair has panels 1--5 and 7--9, the \pnAvailSix{} pairs with hull compounds
have panel 6, the \pnAvailTwelve{} pairs with an assessment have panel 12, and the \mdTenPairsWord{} pairs of
Section~\ref{sec:md} have panels 10 and 11.

Table~\ref{tab:panels} scores every panel against the assessment for each of the \pnRef{} pairs that have one, using
three measures taken from the traced diagrams. The liquidus error is the mean absolute difference in liquidus
temperature over the compositions at which both diagrams have a liquidus. The solubility error is the difference in
the largest single-phase solubility at each edge, averaged over the two edges. A solid solution across the whole composition range counts as 100\,at.\% at both
edges. The phase-fraction distance of van de
Walle and Hong~\cite{vandeWalle2019JPED} is the difference between the fractions of every phase in the two diagrams,
summed over the phases and averaged over all compositions and over the temperatures from 300\,K to the top of the
pair's diagrams (Methods). It is 0 for identical diagrams and 2 for two diagrams with no phase in common, and half of it is the
fraction of material that the two diagrams assign to different phases. For scale, an assessed diagram moved by 50, 100 or 200\,K in temperature lies at a
median distance of \dShiftFifty, \dShiftHundred{} and \dShiftTwoHundred{} from itself. Unlike the other two measures,
it scores the
whole diagram, including the solid state. All three measures are coarse, and the assessments are themselves models
fitted to experiment rather than a first-principles truth (Section~\ref{sec:compare}), so the measures give a
distance to the assessment rather than an error in the strict sense.

Every pair with an assessment has every stage, so the \pnCommon{} pairs allow a direct comparison of the stages. The
first-principles column moves towards the assessments from stage to stage. The median distance falls from \pnCDOne{}
with ideal mixing to \pnCDFour{} with the hull compounds and \pnCDSeven{} with the solution terms, and the mean
solubility error from \pnCSolOne{} to \pnCSolFour{} and \pnCSolSeven\at. Resampling the pairs gives 95\% intervals of
\pnCDOneCI, \pnCDFourCI{} and \pnCDSevenCI{} for the three median distances, and of \pnCDOneSevenDiffCI{} for the
paired change from ideal mixing to the solution terms (median \pnCDOneSevenDiff). The two stages act on different
parts of the diagrams. Where the assessment has liquid, the median distance falls from \dSplitOneLiq{} to
\dSplitFourLiq{} with the hull compounds and is \dSplitSevenLiq{} with the solution terms. Where it is solid, the
distance falls from \dSplitOneSol{} to \dSplitFourSol{} and then to \dSplitSevenSol. SGTE pure elements with ideal
mixing, whose
elements are fitted to experiment, give \pnCDThree{} and \pnCSolThree\at, so by both measures the solution stage is
closer to the assessments. The liquidus is the exception. Its median error is \pnCLiqMedOne\,K with ideal mixing,
\pnCLiqMedFour\,K with the hull-fitted liquid, which is too stable (Section~\ref{sec:lc}), and \pnCLiqMedSeven\,K with
the solution terms, which lower it only slightly. SGTE pure elements with ideal mixing give
\pnCLiqMedThree\,K, and the liquidus of the solution stage is closer to the assessment than theirs in \pnBeatSeven{}
of \pnBeatNSeven{} pairs. At all three stages, the entropy of mixing of the liquid is ideal.

The panels that are not first-principles come closer still, as each is designed to. Scaling the liquid lowers the
median liquidus error from \pnCLiqMedFour{} to \pnCLiqMedFive\,K and from \pnCLiqMedSeven{} to \pnCLiqMedEight\,K,
since the factor was chosen on the melting points of the compounds (Section~\ref{sec:finetune}). Fine-tuning lowers it
from \pnCLiqMedOne{} to \pnCLiqMedTwo\,K and from \pnCLiqMedEight{} to \pnCLiqMedNine\,K, the latter with the measured
melting points of the compounds among its key points, and it brings the median distance of row 3, before the fit to
the assessment, down to \pnCDNine. Pair by pair, the fit to the elements alone has a less clear effect: it brings the
liquidus closer in \pnPwTwoOneBetter{} of \pnPwTwoOneN{} pairs and moves it further away in \pnPwTwoOneWorse. Matching
the transitions of the elements thus does not by itself bring a binary liquidus closer to the assessed one. The
two-stage fit of row 3, which includes the melting points of the compounds, does: the liquidus comes closer in
\pnPwNineEightBetter{} of \pnPwNineEightN{} pairs and moves further away in \pnPwNineEightWorse. These gains are
in-sample, because the key points are measurements that the assessments also follow.

\begin{figure*}[t]
\centering
\includegraphics[width=130mm]{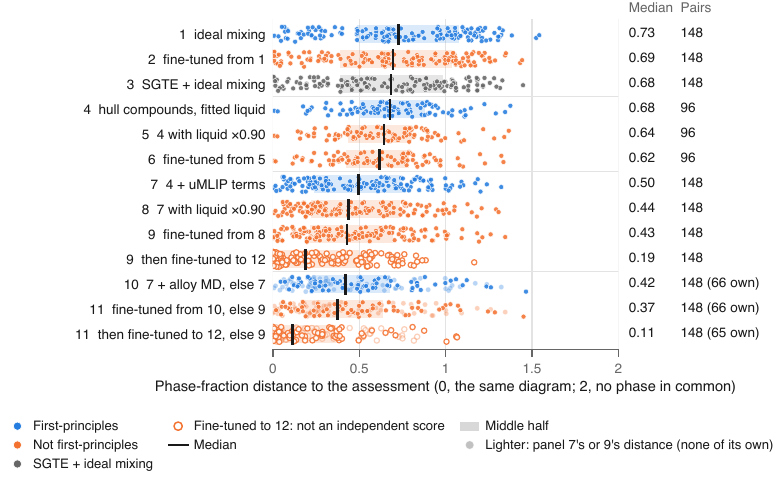}
\caption{\textbf{Distance of every panel from the assessed diagram, pair by pair}, as on the website's comparison
page. Phase-fraction distance~\cite{vandeWalle2019JPED} between a panel and the assessment of the same pair (panel
12): 0 for the same diagram, 2 for two with no phase in common. One dot per pair with an assessment; bar, the median;
band, the middle half of the pairs; right, the median and the number of pairs. Panel numbers as in
Fig.~\ref{fig:panels}, in the website's order, its four rows of panels separated by lines. Blue, first-principles
(\trRTC); orange, not first-principles: the liquid excess $\times\lcScale$ (5, 8) or a database fine-tuned to
published key points (2, 6, 9, 11); grey, SGTE pure elements with ideal mixing (3), not first-principles; open
circles, panels 9 and 11 fine-tuned further to the assessment (Methods), whose distances are in-sample. Rows 4--6:
the \pnNSix{} pairs with hull compounds. Rows 10 and 11: every pair; one without its own panel 10 or 11, or in the
last row without its own fit, takes panel 7's distance in row 10 and panel 9's in the others (lighter dots); own,
the pairs with their own.}
\label{fig:distance}
\end{figure*}

Fig.~\ref{fig:distance} shows these distances pair by pair, in the same form as the comparison page of the website.
Its rows 4--6 include only the \pnNSix{} pairs with hull compounds and an assessment, because for the other
\dfNoHull{} pairs panels 4 and 5 are identical to panel 1; Table~\ref{tab:panels} includes them. Rows 10 and 11
include every pair. A pair without alloy MD takes the distance of panel 7 in row 10 and that of panel 9 in row 11, so
that row 10 shows the most complete first-principles diagram of each pair; its median is \dfTenAll, compared with
\pnCDSeven{} for panel 7. The figure also shows panels 9 and 11 as the website does, after a final step in which
their alloy terms are fine-tuned to the assessment itself, with $\lVert\Delta G\rVert$ of at most
\dfCap\,kJ\,mol$^{-1}$ (Methods). This step brings \dfFitScopeText{} closer to their assessments, from a
median distance of \dfFitNineBefore{} to \dfFitNineAfter{} in panel 9 and from \dfFitElevenBefore{} to
\dfFitElevenAfter{} in panel 11. These distances are in-sample. They show what the alloy terms can
reach within that bound, not how close the computation comes, and Table~\ref{tab:panels} therefore scores panels 9
and 11 before this step.

\begin{table*}[t]
\caption{\textbf{Every panel against the assessed diagrams}, over the \pnRef{} pairs with an assessment that have
the panel. Panel numbers as on the website; FP, first-principles. Liquidus: median over the pairs of the mean
absolute difference of the liquidus temperature from the assessed one (K). Solubility: mean over the pairs of the
difference in the largest single-phase solubility at the two edges (at.\%). Distance: median phase-fraction
distance~\cite{vandeWalle2019JPED} (0, the same diagram; 2, no phase in common). Closer than 3: pairs whose liquidus error
is smaller than that of SGTE pure elements with ideal mixing (panel 3), out of those with both. Panels 6, 9 and 11
are fitted to the elements' key points and to measured compound melting points (Section~\ref{sec:finetune}); panels
9 and 11 are scored before their further fit to the assessment (Methods), whose distances are in-sample. Panel 12,
the assessment, is the reference.}
\label{tab:panels}
\footnotesize
\setlength{\tabcolsep}{3pt}
\begin{tabular*}{\textwidth}{@{\extracolsep\fill}r l c r r r r r}
\toprule
Panel & Database & FP & Pairs & Liquidus & Solubility & Distance & Closer than 3 \\
\midrule
1 & ideal mixing & yes & 148 & 183 & 42.4 & 0.73 & 60/146 \\
2 & 1 fine-tuned & no & 148 & 172 & 42.3 & 0.69 & 64/146 \\
3 & SGTE + ideal mixing & no & 148 & 165 & 38.2 & 0.68 & -- \\
4 & hull compounds, fitted liquid & yes & 148 & 280 & 25.6 & 0.64 & 52/146 \\
5 & 4, liquid $\times0.90$ & no & 148 & 240 & 25.6 & 0.61 & 57/146 \\
6 & 5 fine-tuned & no & 96 & 220 & 18.8 & 0.62 & 35/95 \\
7 & 4 + uMLIP terms & yes & 148 & 278 & 10.9 & 0.50 & 40/139 \\
8 & 7, liquid $\times0.90$ & no & 148 & 235 & 10.5 & 0.44 & 46/139 \\
9 & 8 fine-tuned, before the fit to 12 & no & 148 & 200 & 10.7 & 0.43 & 53/139 \\
10 & alloy MD & yes & 66 & 200 & 9.6 & 0.51 & 31/66 \\
11 & 10 fine-tuned, before the fit to 12 & no & 66 & 148 & 9.9 & 0.45 & 38/66 \\
\botrule
\end{tabular*}
\end{table*}

\section{Discussion}\label{sec:discussion}

The pipeline converts SLUSCHI-UP job pages into CALPHAD databases and numerically verified phase diagrams without
manual steps. Every choice is a stated rule, and the few data left out are listed in Methods. Three features make this
useful in practice. The computation is exact where it can be: the Gibbs function of each phase is fitted once, to its
enthalpies and entropies together, and written into the databases unchanged, and every equilibrium is checked against
the Gibbs-energy curves of all phases, so the diagrams represent the data and nothing else. This is a statement about
the computation, and it is the only one the pipeline can guarantee. Decisions that would otherwise be made silently,
such as which points belong to which phase, how far a fit may extrapolate and which treatments an element supports,
are explicit rules, recorded in the database headers and applied in the same way to the next job. Finally, the
pipeline keeps up with its data. During this work, the job pages gained new tables and the elements were recomputed
with denser DFT meshes and new corrections, and each change reached the diagrams and the comparisons in a single run.

Under the main treatment, the melting points deviate from experiment by \maeMainAll\,K on average. Ag lies within
\TmAgWithin\,K, \meltLowWordLc{} elements melt too low, and \meltHighNames{} melt too high. The \rSCAN{} offsets and the increments of
the solid entropy change the transitions substantially, but their agreement with experiment does not show that either
correction is accurate on its own. Several approximations affect the result: softening of the
potential~\cite{Deng2024}, a single DFT snapshot per target for the energy correction, the anharmonic increment that
the liquid and a few metastable solids lack (Table~\ref{tab:elements}), classical MD energies combined with
vibrational entropies with quantum weights, and the extrapolation of the phases. The sampling grid itself comes from a
melting-point prediction trained on experiment, which deviates by \TgridMAE\,K on average from the published values
for these elements. No Gibbs energy uses the prediction, but it decides where each phase has data, and this is the
largest structural limitation of the data. The solids are sampled only below the predicted melting temperature and the
liquid only above it, so each melting point is an extrapolation of one phase or the other, by up to several hundred
kelvin, and the metastable branches are extrapolated further. The joint fit removes one source of error of separate
fits, the inconsistency between enthalpy and entropy, and its regularization makes each extrapolation as smooth as the
data allow, but it cannot make the extrapolation correct.

The benchmark contrasts often have opposite signs at equiatomic composition, so a final liquidus can agree with the
reference even when its inputs differ considerably from those of the benchmark descriptions. Because our databases
and the SGTE datasets contain the same phase constituents, the first contrast compares only the unary functions,
apart from the magnetic term of Ni. Ideal mixing restricts the topology of a diagram, because miscibility gaps,
liquidus minima and the temperature dependence of solubilities require excess terms. The uMLIP terms of
Section~\ref{sec:solution} supply the energies of mixing of the solid solutions, and with them the gaps in Cu--Ni and
Ti--W, but not their entropies of mixing beyond the ideal one, which only alloy-specific sampling can give.

The line compounds are a first approximation, and their errors are informative. The Materials Project hull contains
compounds at the compositions of \lcAssessedNear{} of the \lcAssessedTot{} intermediate phases of the assessed
diagrams, with their energies at 0\,K. Added to our elements, these compounds appear in the right places, sometimes
with the assessed topology. The other phases lie above the hull or are absent from the database, as may be expected
for a phase stabilized by entropy at high temperature. Three approximations, however, separate the hull from a phase
diagram. The Neumann--Kopp rule gives the compounds no entropy of formation. The formation energies come from 0\,K DFT
and are added to elements whose Gibbs energies come from MD with a different potential and different corrections, so
compounds and elements do not share one energy reference. Finally, the excess energy of the liquid is fitted to the
hull, that is, to the energies of ordered compounds, which makes the liquid too stable and the compounds melt too
early. In addition, next to an ideal bcc solution, ordered compounds of refractory metals that the assessments do not
contain survive to high temperatures. The last stage removes these approximations at their source. The compounds and
the alloy liquids are computed on the same platform as the elements, with the same potential and corrections, so that
compounds, liquids and elements share one energy reference and the mixing behaviour of the liquid, including its
entropy, comes from its own MD. Nb--Ni (Section~\ref{sec:md}) shows the effect. The entropies of formation of the two
compounds are small, as the Neumann--Kopp rule assumes, while the liquid, with its configurational entropy in full,
comes out more stable than the assessed one. With the runs' own \rSCAN{} corrections, the compounds lie below the
formation energies of the Materials Project. The invariants involving $\mu$ lie within \mdNbSideMax\,K of the
assessed ones, but the eutectic on the Ni side lies \mdNiEutLow\,K below it, Ni$_3$Nb melts at \mdThreeMelt\,K,
compared with \mdRefThreeMelt\,K, and $\mu$ melts congruently just above a eutectic instead of forming
peritectically. With the elements and Ni$_3$Nb at their measured melting points, the invariants lie
\mdFtLowMin--\mdFtLowMax\,K too low (Section~\ref{sec:finetune}), so the alloy terms still account for much of the
error. Applied one phase at a time, the same stage adds what the diagram of a pair lacks: over the \mdTenRefWord{}
of its pairs with an assessment, it lowers the median distance to the assessments from \mdRunDSevenMed{} (panel~7) to
\mdRunDTenMed, although
\mdRunNeverWord{} of the \mdRunCmpWord{} computed compounds never become stable (Section~\ref{sec:md}). The third stage
is a cheaper route for the solid solutions, based on static uMLIP energies of dilute limits and special quasirandom
structures, each referred to our own end member on the same lattice. It needs no MD of the alloy and therefore covers
every pair at once, but it carries the energies of the uMLIP rather than those of the corrected elements, and no
excess entropy. The diagrams of every pair were reviewed, and the \fixLaterN{} pairs with artefacts listed by the
review are released with them, to be corrected later (Methods). The second half of the pipeline needs no change at any
stage: every database is traced by the same row-by-row construction and checked in the same way, and the joint Gibbs
fit applies to a compound as it does to an element.

The twelve diagrams of each system (Section~\ref{sec:panels}) are meant to be read together. Down the first column,
each first-principles stage adds one physical ingredient and nothing else, so the change from one panel to the next is
the effect of that ingredient. By the phase-fraction distance, each stage moves the diagrams towards the assessments
(Fig.~\ref{fig:distance}). With the solution terms, a diagram is closer to its assessment than the diagram from SGTE
pure elements with ideal mixing in \pnCDBeatSeven{} of \pnCDBeatNSeven{} pairs, compared with \pnCDBeatOne{} with ideal
mixing alone, although the liquidus has not yet followed. Across the rows, the adjusted panels show how far a diagram
is from the key points in terms of Gibbs energy, not whether its physics is right. A fine-tuned panel can match the key
points and still develop features that no key point constrains, as the widened fcc solutions of Au show
(Section~\ref{sec:finetune}), and a fit to the elements alone moves a binary liquidus closer in about as many pairs as
it moves it away (Section~\ref{sec:panels}). SGTE pure elements with ideal mixing and the assessment provide the frame
of the comparison. Neither is first-principles, and a disagreement with either is not in itself an error of the
computation (Section~\ref{sec:compare}).

The platform itself is a second result of this work. About \codeLines{} lines of code turn job pages into twelve
diagrams per system, check them and publish them. They were written between October and December 2026 by one
researcher directing AI coding agents. The agents wrote and ran the code, while the physical rules, such as which data
count, which corrections apply and what a diagram must satisfy before release, were the author's. The checks of
Table~\ref{tab:evidence} were written so that an error in the code appears as a failed check rather than as a
plausible-looking diagram. Every number in this paper is regenerated by a script from a frozen snapshot of the data,
so the paper can follow the platform as its data improve.

The regularized adjustment is fitted to the same key-point values that are used to assess its residuals, and its size
refers to the chosen basis, norm and constraints. It shows how sensitive the diagrams are to plausible changes in
energy, but features without targets can drift, and an independent validation would require held-out compositions,
temperatures or systems.

The comparisons also show which parts of the first-principles diagrams can be used. The solution terms improve the
solid state most. The edge solubilities differ from the assessed ones by \pnCSolSeven\,at.\% on average, and the
miscibility gaps of Cu--Ni and Ti--W appear. The melting points of the elements lie \maeMainAll\,K from experiment on
average, but the entropies of fusion of some elements are off by up to \fusLowMin\%. The liquidus is not yet closer
to the assessments than that of SGTE pure elements with ideal mixing (median errors \pnCLiqMedSeven{} and
\pnCLiqMedThree\,K), and the upper temperatures of the line compounds deviate by a median of \lcMedian\,K.
Quantitative use of the liquidus, of the stability ranges of compounds and of the temperatures of invariant
reactions therefore still needs an assessment.

An assessment could therefore start from a first-principles database instead of element data chosen to reproduce
experiment. Every phase of such a database, stable or not, rests on a computed model, and the fit to the assessment
(Methods) changes it by at most \dfCap\,kJ\,mol$^{-1}$ per pair, a bounded change that can be read as the error of
the DFT or of the method. The hypothesis is that such a start leads to a more physical assessment than one whose
metastable phases are set by convention. Tests on the data of 27 December 2026, before the liquids took their
two-state form, do not support it yet. With the element functions of this work fine-tuned to SGTE's
transition temperatures and the same alloy terms in both starts, the capped fit ends at a median distance of
\fpDA{} from this start and \fpDB{} from SGTE's over the \fpN{} pairs with an assessment, with changes of similar
size (a median $\lVert\Delta G\rVert$ of \fpGA{} and \fpGB\,kJ\,mol$^{-1}$). Where the fit changes both starts,
in \fpMoveN{} pairs, they end at median distances of \fpDAmove{} and \fpDBmove. The assessments are built on SGTE's element data, so a fit to them cannot favour other
element data. They also cannot separate the two sets of metastable lattice stabilities. Put on SGTE's stable phases, the
metastable lattice stabilities of this work end at the same distance as SGTE's, within 0.01, in \fpCBsame{} of the
\fpN{} pairs. For one solute in one
structure, the excess terms that the assessments fit vary from host to host by a median of
\fpHostSD\,kJ\,mol$^{-1}$, while the two sets of lattice stabilities differ by a median of
\fpLSdiff\,kJ\,mol$^{-1}$. Where a lattice stability decides a diagram directly, as for a bcc solute in hcp Ti, the
computed values give Mo and W hcp costs of \fpMoOurs{} and \fpWOurs\,kJ\,mol$^{-1}$ at 300\,K. These are close to
the \fpMoAss{} and \fpWAss\,kJ\,mol$^{-1}$ that the Ti--Mo and Ti--W assessments reach by adding fitted terms to
SGTE's \fpMoSgte{} and \fpWSgte, but the same values make Nb and Ta too strong relative to Mo. A fair test needs data
that no assessment has absorbed, such as measured solubilities and the compositions at which the bcc phase of Ti is
retained, and systems without an assessment.

Turning these baselines into predictions requires evidence that this study does not have: liquids sampled down to
their melting points, several DFT snapshots per target, an anharmonic correction for the liquid, compounds and alloy
liquids from MD in every system, excess entropies of the solid solutions, an \rSCAN{} correction for the uMLIP alloy
energies of the solution stage, and a validation set held out from any adjustment.

\section{Conclusions}\label{sec:conclusions}

This work converts MD job pages into CALPHAD databases for \nElements{} metals and their \nPairs{} binary systems,
with no experimental data in the Gibbs energies, and verifies every equilibrium of every diagram it draws. The liquid,
long the bottleneck of computed phase diagrams, is obtained by the same entropy method as the solids. Every element
therefore has a Gibbs function for each phase, stable or metastable, and in \mdTenPairsWord{} systems the alloy
liquids, compounds or solid solutions are computed by MD on the same energy reference. Scored over the \pnRef{} pairs
with an assessment, the uMLIP solution terms reduce the terminal-solubility error of ideal mixing from \pnCSolOne{}
to \pnCSolSeven\,at.\% and the phase-fraction distance from \pnCDOne{} to \pnCDSeven, and alloy MD lowers the
distance further, from \mdRunDSevenMed{} to \mdRunDTenMed{} over its \mdTenRefWord{} pairs with an assessment. The
liquidus is where the computation still falls short, with a median error of \pnCLiqMedSeven\,K against
\pnCLiqMedThree\,K for SGTE pure elements with ideal mixing, and the Discussion lists what would close that gap.
Because every choice is a stated rule and every equilibrium is checked, the same code rebuilds all diagrams when the
data change, and the databases are public. Fitted further to the assessments with $\lVert\Delta G\rVert$ of at
most \dfCap\,kJ\,mol$^{-1}$ per pair, the fine-tuned databases come to a median distance of \dfFitNineAfter{}
(\dfFitNineBefore{} before), which states the remaining gap in the units of the computation.

\section{Methods}\label{sec:methods}

\subsection*{Molecular dynamics and DFT data}
The SLUSCHI-UP entropy workflow uses LAMMPS~\cite{Thompson2022} with a uMLIP, MatterSim-v1.0.0-5M~\cite{MatterSim2024}, at a
target pressure of 1\,bar, with cells of radius 14\,\AA{} (\atomsMin--\atomsMax{} atoms; Table~\ref{tab:elements}) started from
bcc, fcc or hcp. At each target, 100{,}000 production steps of 0.5\,fs (50\,ps) are analysed in five successive
10\,ps blocks of one trajectory. Equilibration (2.5\,ps) and production use an isotropic Nos\'e--Hoover NPT ensemble
with thermostat and barostat damping of 0.1 and 3.0\,ps. We use MatterSim here and for the solution terms. The method does not depend on this
choice, although its results do. The solid grid places eight evenly spaced targets from
298\,K to the MAPP composition-based melting prediction $T_\mathrm{grid}$~\cite{Hong2022PNAS,Xue2024MAPP} and adds five
subdivisions of the last interval (Nb fcc: ten targets in all); the liquid-started targets are $T_\mathrm{grid}$
times 1.0, 1.2, 1.4 and 1.6. Liquid-started runs are first premelted for 1\,ps in NVT at $4T_\mathrm{grid}$
(thermostat damping 0.1\,ps), and their velocities are then reset to the target temperature. These settings were
read from the LAMMPS inputs and logs of all \auditMdTraj{} trajectories in the \nMDJobs{} jobs and are the same in
every job.
The predictor sets only the sampling temperatures. It is not imposed as an equilibrium condition, and the Gibbs
energies come from the runs alone. The energy is the mean of the potential plus kinetic energy per atom; the $pV$
term, about 1\,J\,mol$^{-1}$ at 1\,bar, is omitted. The diffusion coefficient is fitted over the last quarter of
the production run, and the space group is that of the MD-averaged structure, the highest found over several
averaging windows and tolerances. For Au we use the jobs with 14\,\AA{} cells; three later jobs with 12\,\AA{} cells
were not used.

The last snapshot of each trajectory is recomputed at fixed ions with VASP 6.4.2~\cite{Kresse1996,KresseJoubert1999},
with PBE and \rSCAN{} and the same PAW-PBE potential for both: \elPotcarText{}. The calculations use these
potentials' default plane-wave cutoffs (\potCutLo--\potCutHi\,eV) with \texttt{PREC = Accurate}, no spin polarization, Fermi--Dirac occupations at the MD target
temperature and an electronic tolerance of $10^{-4}$\,eV. The reciprocal-space sampling is
one point at $(1/4,1/4,1/4)$, except for Au (a $3\times3\times3$ $\Gamma$-centred mesh) and Al and Ag
($2\times2\times2$), and meshes are never mixed within an element. For Ag, the mesh, run on all \agMeshN{} of its
snapshots, replaced the single point of its first data. With the single point, the data of Ag showed the same
signature as those of Au, where the mesh had lowered the fcc \rSCAN{} energy by 13.6\,meV per atom and moved hcp and
bcc by 2\,meV per atom or less. The offsets of Ag placed fcc about \agOldFccHcpMeV\,meV per atom above hcp relative to
the uMLIP (mean over the \agLimN{} temperatures at which both runs keep their point), and both \rSCAN{} treatments made
hcp the stable solid of Ag, whereas experiment has fcc. With the mesh, the offset of fcc lies about
\agFccHcpMeV\,meV per atom below that of hcp at the same temperatures, and fcc is the stable solid of Ag in both
treatments. The \rSCAN{} energy offset of a snapshot is VASP's free energy
\texttt{TOTEN} minus the uMLIP potential energy of the same configuration. \texttt{TOTEN} equals the internal
energy $U$ minus $T_\mathrm{e}S_\mathrm{e}$, with the electronic entropy $S_\mathrm{e}$ at the electronic temperature
$T_\mathrm{e}=T$. The job pages give $U$ and $S_\mathrm{e}$ for every snapshot, and every row was checked against
its \texttt{TOTEN}. Ni is treated as non-magnetic, although it is ferromagnetic below about 627\,K. The offsets are
single-configuration estimates. About their fitted temperature dependence they scatter by a median of
\rTwoRmsMed\,meV per atom (root mean square over the snapshots of each of the \rTwoRmsN{} phases with \rSCAN{} data,
at most \rTwoRmsMax{} for \rTwoRmsMaxWhat), which estimates the error of a single snapshot together with any misfit of
the trend. The error from using the uMLIP ensemble is not estimated. Au's mesh was run at 17 of its 39 solid targets, those up to 857\,K (bcc) or 997\,K (fcc,
hcp), so its solid offsets are extrapolated above them, and three \rSCAN{} snapshots of the Au liquid are left out,
as in an earlier review on SLUSCHI-UP. Cu bcc has \rSCAN{} energies at 11 of its 13 targets (the other two were
not yet available when the data were read) and Ni hcp at 12 (none for its trajectory at 921\,K).

\subsection*{Entropies}
Native MDS estimates vibrational entropy using the velocity-autocorrelation spectrum and quantum harmonic
weights~\cite{HongLiu2025}. The liquid configurational contribution uses local structural probabilities with
neighbour shells determined from radial distribution functions~\cite{HongLiu2025}; it is averaged over the runs
with at least two valid blocks. Its derivation assumes that the numbers of nearest neighbours $n_i$ of
the atoms are independent~\cite{HongLiu2025}; correlations between them can only lower the entropy, so the
independent form is an upper limit. We tested the factor on a Lennard-Jones liquid whose entropy we computed
exactly by thermodynamic integration, at \ljN{} fluid states with reduced densities \ljRhoLo--\ljRhoHi{} and
temperatures \ljTLo--\ljTHi{} (Supplementary Table~\siref{tab:S-sconflj}). The potential is truncated and shifted at
$2.5\sigma$. The exact entropy is the ideal-gas term plus the excess entropy from Monte Carlo runs of 256 atoms: the
excess free energy is integrated along the $T^*=2$ isotherm from the dilute gas, anchored by the second virial
coefficient, and then along each isochore through the excess energy. The method runs on NVE MD of the same liquid
(256 atoms, $24\tau$ of production): the classical harmonic entropy over the velocity-autocorrelation spectrum plus
$f\,H(P_n)$, where $H(P_n)=-\sum_n P_n\ln P_n$ and $P_n$ is the distribution of the number of neighbours within the
first minimum of the radial distribution function. The factor that reproduces the exact entropy is
$f^*=(S-S_\mathrm{vib})/H(P_n)$; Planck's constant cancels in it. Each state has \ljRuns{} MD runs with independent
random seeds, each compared with the exact entropy at its own temperature. With classical weights on both sides and \sconfScale{} times MDS's configurational term, the method, averaged over
each state's runs, came within 1\,J\,mol$^{-1}$\,K$^{-1}$ of the exact entropy in the \ljDenseN{} states
with the most structured liquid (the highest first peaks of the radial distribution function) and overestimated it
by up to \ljMaxScaled{} in the less structured fluids. Its mean absolute error was
\ljMaeScaled\,J\,mol$^{-1}$\,K$^{-1}$, against \ljMaeFull{} with the unscaled term, which was closer only in the
\ljFullBetterN{} states nearest freezing, where both came within 1\,J\,mol$^{-1}$\,K$^{-1}$. The
test checks the total entropy, so it cannot tell the correlations apart from the method's other approximations, and
it has one species, so it does not test the unlike-pair terms of alloys. The job pages give the liquid's
configurational entropy multiplied by \sconfScale, for the elements and the alloys alike. The element liquids keep
the factor, and the alloy liquids of panel~10 take the pages' value divided by it (Alloy molecular dynamics), a choice
that this one-species test cannot check. The solid fits set $S_\mathrm{conf}=0$.

The displacement-based solid correction is evaluated on the same trajectory blocks. After assigning persistent
lattice sites, re-centred every 1\,ps, and removing center-of-mass motion, the estimator uses $3N-3$ internal
displacement coordinates, where $N$ is the number of atoms. It chooses a crystal Fourier basis when applicable or a
general supercell basis otherwise. In each coordinate group the generalized eigenvalues $\mu_j$ of the position and
velocity covariance pair $C_q \mathbf{v}_j=\mu_j C_{\dot q}\mathbf{v}_j$ define effective frequencies
$\nu_j=(2\pi\sqrt{\mu_j})^{-1}$. The velocities for this estimator are centered finite differences of the
displacements. The Gaussian reference entropy, $S_\mathrm{gen}=(R/N)\sum_j[1+\ln(k_\mathrm{B}T/h\nu_j)]$, counts the
real modes with their multiplicities. The leading mixed third-cumulant term is estimated after whitening the
displacement samples: for whitened coordinates $z_i$, the estimator contracts cross-block tensors
$\Gamma_{ijk}^{(b)}=\langle z_i z_j z_k\rangle_b$ over mixed triples, with coefficient $R/(12N)$ and the appropriate
permutation weights~\cite{HyvarinenOja2000}, using pairs of blocks at least two block indices apart.
Same-coordinate third moments, higher cumulants and within-mode non-Gaussianity are outside this correction. The
increment added to the native entropy is
\begin{equation}
\Delta S_\mathrm{TC3}=S_\mathrm{gen}-S_\mathrm{TC3}-S_\mathrm{VACF,classical},
\end{equation}
where $S_\mathrm{VACF,classical}$ is native MDS's entropy with classical in place of quantum harmonic weights on the
same spectrum, normalised to the $3N-3$ internal coordinates. Every increment, and its standard error, enters the
fits multiplied by \genScale:
\begin{equation}
S_\mathrm{vib}=S_\mathrm{MDS}+\genScale\,\Delta S_\mathrm{TC3}.
\label{eq:genhalf}
\end{equation}
Since $S_\mathrm{VACF,classical}$ is the classical counterpart of $S_\mathrm{MDS}$, Eq.~(\ref{eq:genhalf}) keeps
MDS's quantum weighting and places the classical entropy at the midpoint of two estimates that err in opposite
directions where the motion is anharmonic: the spectral one and the Gaussian one, $S_\mathrm{gen}-S_\mathrm{TC3}$.
Of all distributions with the displacements' covariance the Gaussian has the largest entropy, so $S_\mathrm{gen}$
bounds the classical entropy from above; in a flat or double well it spreads probability over the barrier. The
spectral estimate gives each frequency of the velocity spectrum a harmonic oscillator's entropy; in such a well the
spectrum is dominated by the fast motion within a basin, and the estimate misses the breadth of the distribution. We
tested the midpoint on one classical coordinate at \gwT\,K with a \gwNu\,THz harmonic reference, its potential varied
over \gwN{} shapes from harmonic through purely quartic to double wells with barriers up to
\gwBarrier\,$k_\mathrm{B}T$, against the exact canonical integral (Supplementary Fig.~\siref{fig:S-genweight}). The
potential is $V/k_\mathrm{B}T=\tfrac{1}{2}(1-5\lambda)x^2+\tfrac{1}{4}\lambda x^4$ up to a constant, with $\lambda$
from 0 (harmonic) through 0.2 (purely quartic) to 1 (double well). The exact entropy is the classical canonical
integral, evaluated by quadrature; the Gaussian estimate is the entropy of a Gaussian with the coordinate's variance;
the spectral estimate is the classical harmonic entropy over the equilibrium velocity spectrum of thermally weighted
classical orbits, overtones included. The
Gaussian estimate lies above the exact entropy and the spectral one below it for every shape. Their root-mean-square
errors over the scan are \gwRmsGen{} and \gwRmsVacf\,J\,mol$^{-1}$\,K$^{-1}$ per mole of modes, the midpoint's
\gwRmsMid{} (at most \gwMaxMid); for the purely quartic potential the three offsets, \gwQGen, \gwQVacf{} and
\gwQMid, do not change between \gwQTlo{} and \gwQThi\,K. The weight that would make the midpoint exact changes with
the shape of the well, so \genScale{} is an approximation; the single weight with the smallest error over the scan is
\gwBestW. The factor rests on this model alone, with no experimental or assessed data, and holds for every element
and solid phase. The model motivates the weight but does not show that the gaps in the crystals come from double
wells. Under \TC{} a phase is fitted to the entropies of its points that
have an increment if there are at least two, and to its MDS entropies otherwise. We apply no liquid \TC{} correction.

Neither factor uses experimental or assessed data. Each is a single number for all elements and phases, not fitted
to measured or assessed values, so the data remain first-principles. Both enter every treatment that contains the term they scale.

\subsection*{Assigning points to phases}
A run's points stop at its first target with a diffusion coefficient of at least $10^{-5}$\,cm$^2$\,s$^{-1}$. The
reference run of a phase is its run with the most points that kept their own space group, and its quadratic energy
fit $h(T)$ defines the energy of each point relative to it. A point is assigned to another candidate phase (bcc, fcc or hcp)
only if its averaged space group is that of the phase and its relative energy is closer to the run of that phase
than to its own run; a space group alone never moves a point. Starting from the points that kept their space group, points
are then added nearest first while they lie within 50\,meV per atom of the straight line through the points kept so
far (flat for a span under 400\,K, slope at most 0.05\,meV per atom and kelvin), and a point within 50\,meV per atom
of the straight line through its own run's kept energies is let back in. The bcc and hcp phases of Ni have no
space-group analysis on their job pages and are judged by energy alone. In addition, five points of Y are left out
after the author's review. Two are those of its hcp run at 298 and 508.84\,K, which lie \YhcpLowA{} and
\YhcpLowB\,meV per atom below the straight line fitted to the run's kept energies, from 720 to 1563\,K (the run at
508.84\,K changes state about 34\,ps into the run, its potential energy rising by 76\,meV per atom and its volume
by 2.1\,\%). Two are those of its fcc run at the same temperatures. From 508.84 to 719.69\,K the energy of that run
rises by \YfccStepE\,meV per atom and its vibrational entropy by \YfccStepS\,J\,mol$^{-1}$\,K$^{-1}$, against
\YfccNextE\,meV per atom and \YfccNextS\,J\,mol$^{-1}$\,K$^{-1}$ over the next step. The fifth is that of its bcc run
at 298\,K, whose averaged space group is $P6/mmm$, that of the $\omega$ structure. The rules alone would keep that
point, since a space group alone never moves a point and its energy lies within the window (Section~\ref{sec:unary}).
For each liquid target, the energy, vibrational entropy and
\rSCAN{} offset are averaged over the three runs.

\subsection*{Gibbs functions}
Each solid phase gets one function $G=g_0+g_1T+g_2T\ln T+g_3T^2+g_4T^3$ per entropy model, fitted by weighted least
squares to the points' enthalpies (the MD energy) and entropies ($S_\mathrm{vib}$, $+\Delta S_\mathrm{TC3}$ under
\TC) with $H=G-TG'$ and $S=-G'$. The liquid gets the two-state function~\cite{Becker2014}
$G=c_0+c_1T-CT\ln T-RT\ln[1+\exp(-(A+BT)/RT)]$, fitted in the same way with $S_\mathrm{conf}$ added to its
entropies. Its first three terms describe an amorphous state, whose heat capacity $C$ is the mean heat capacity, over
its own data, of the solid with the lowest $G$ at the lowest liquid temperature sampled, under the \rSCAN{} treatment
of the same entropy model. The last term adds liquid-like excitations, half of the atoms being liquid-like at
$T^*=-A/B$. With $A>0$, as in every fit, their entropy is positive and vanishes on cooling. The liquid points, all
above the melting point, do not fix $T^*$, so it is limited to at most \xCap{} times the lowest liquid temperature
sampled. This is the smallest single limit at which every liquid fits its points within their noise, and
\xCapAtN{} of the \nElements{} liquids reach it. Each block of rows is weighted by the larger
of its own residual scatter and a floor, the median scatter over all phases of all elements (solids and liquids
taken separately). Where a phase has no data within 300--3700\,K, a penalty
$\lambda\sum_k w_k[\Delta T\,\mathrm{d}C_p/\mathrm{d}T(T_k)]^2$ ($\Delta T=3400$\,K, about 24 grid temperatures)
makes the heat capacity tend to a constant. The weight $\lambda$ is the largest value with $\chi^2<N$, the number of
rows, and at its upper limit it forces $g_3=g_4=0$ in the function of a solid. The upper end, 3700\,K, was chosen by
inspecting the results.
With 3900\,K, the transitions on an earlier version of the data were the same, but the bcc phase of Au returned below its
liquid at 3815\,K, within the range of the diagrams. Above the lowest liquid temperature sampled, no solid may have
more entropy than the liquid under any treatment. A solid that would is refitted with the same points, noise and
$\lambda$ under this constraint. This applies to \xRefitText{} under one or both entropy models, and their $G$ changes
by at most \xRefitMaxDG\,J\,mol$^{-1}$ within their data. Below that temperature the order is not imposed. Under
\trRTC{} the entropy of the liquid then falls below that of the stable solid only near room temperature, for
\xDefText, by at most \xDefMax\,J\,mol$^{-1}$\,K$^{-1}$ (\xDefEl, up to \xDefTo\,K). With 3700\,K and this order,
the functions of no two phases cross again between the highest liquid temperature sampled and 5000\,K. The \rSCAN{}
offset, less the electronic free energy
below, is fitted as $a+bu+cu^2$ eV per atom with $u=(T-2500\,\mathrm{K})/1000\,\mathrm{K}$, weighted by its scatter
with a penalty on its curvature and $\lambda$ by discrepancy, and added to $G$ as a first-order free-energy
perturbation. The electronic entropy of each phase and functional is fitted as $a_0+a_1T+a_2T^2$
($a_0=0$ for the liquid) with a penalty on the slope of $S_\mathrm{e}/T$ outside the data, so that $S_\mathrm{e}$
tends to $\gamma T$. Under the \rSCAN{} treatments, $S_\mathrm{el}=S_\mathrm{e}$ and $G_\mathrm{el}=-\int
S_\mathrm{e}\,\mathrm{d}T$, anchored by the Sommerfeld form at the lowest data temperature. Under the two native
treatments, whose energies contain no electronic excitation, $G_\mathrm{el}=-TS_\mathrm{e}/2$ with the PBE
entropies, the Sommerfeld free energy. Intervals come from 600 parametric bootstrap draws of the block values within
their standard errors, with $\lambda$ chosen anew each time and the \rSCAN{} offsets and electronic fits held fixed. The 95\% interval of a transition is reported when more
than 90\% of the draws find it. The $G$ of each solid is written into the database as
$A_0+A_1T+A_2T^2+A_3T^3+A_4T\ln T$ without refitting, and that of the liquid with its two-state term added in closed
form.

\subsection*{Treatments and databases}
The four treatments combine the native or \rSCAN{} energy with the MDS or \TC{} entropy model. An element is
available under a treatment if it keeps a liquid with $S_\mathrm{conf}$ and at least one solid (under \rSCAN, with
\rSCAN{} energies), its lowest-$G$ phase at 298.15\,K is a solid, and its liquid becomes the lowest phase below
5000\,K. Y meets these conditions under every treatment but is used under \trRTC{} only
(Section~\ref{sec:pipeline}). A pair receives the treatments both its elements support. Each pair and
treatment gives one TDB file with
the phases LIQUID, BCC\_A2, FCC\_A1 and HCP\_A3, each a single-sublattice substitutional solution with ideal mixing,
$G_m^\phi=\sum_i x_iG_i^\phi+RT\sum_ix_i\ln x_i$; every element enters every phase. Each element's Gibbs energies are
shifted so that its stable phase at 298.15\,K has $G=0$ there. This is not the SER convention of the SGTE data, in
which the enthalpy is zero there; the difference is one constant per element, which leaves every equilibrium
unchanged but must be removed before absolute Gibbs energies or enthalpies are compared with SER-based data. The header records the jobs and points behind every
phase, its fitted range, the short blocks and the provisional phases. A file declares an upper temperature limit
where a solid returns below the liquid above the melting point. Of the \nTDB{} files, \nUpperLimit{} need one. These
are the \limPdN{} files with Pd under \trNTC, which stop at \limHi\,K because the extrapolated bcc phase of Pd
returns below its liquid at \limPdT\,K.

\subsection*{Phase-diagram tracing}
Each diagram is computed row by row in temperature (every 2\,K, plus rows 0.25\,K either side of each
pure-element transition). In each row minicalphad~\cite{minicalphad} computes equilibria at 11 compositions
and at the previous row's field midpoints, bisecting in $x$ wherever neighbouring results disagree. Each
tie-line is then refined until both elements' chemical potentials are equal in both phases. Because the
engine accepts an equilibrium once no phase lies more than 0.1\,J\,mol$^{-1}$ below the tangent, which is not
enough within a few kelvin of a melting point, every single-phase result is checked against all phases' $G(x)$
to $10^{-6}$\,J\,mol$^{-1}$, and a result that fails is replaced by the lower convex hull of all phases sampled at
about 3300 compositions, with its edges refined in turn. A point whose tie-line cannot be refined, or that still
fails the check, is kept in the trace and drawn, and listed as unverified. Below a mole fraction of $10^{-20}$ a dilute element is
given Henry's law, exact for ideal solutions, because the engine floors site fractions at $10^{-30}$. Where the
sequence of fields changes between rows, rows are bisected in $T$ to 0.02\,K and the change is classified as a
critical point, a congruent point or an invariant. Databases with compounds, sublattice models or magnetic terms are
traced by the same row-by-row construction from Gibbs energies computed with pycalphad~0.10.3~\cite{Otis2017}: in
each row the lower convex hull of all phases, a stoichiometric compound as one point, with every tie-line refined
and checked against all phases. The diagrams of a pair are traced from 300\,K to 150\,K above the higher melting
point of its two elements, rounded up to 100\,K (2{,}100\,K for Al--Ni and 2{,}400\,K for Ni--Ti, whose diagrams reach
higher), and the distance between two diagrams is taken over the temperatures both cover. On the \pycEqPairs{}
assessed databases, the tracer was also checked against pycalphad's own equilibrium solver, with the phases and parameters the
tracer uses, at the midpoints of the fields at least 0.05 wide in rows every 300\,K away from invariants. The phases
agree at \pycEqSame{} of the \pycEqPoints{} points. \pycEqExceptText{} At the \pycEqTwo{} two-phase points the tie-line ends agree to $\pycEqDxOther$ in mole fraction.

\subsection*{Line compounds}
For each pair, every compound with both elements that the Materials Project~\cite{Jain2013} (database 2026.09.28)
puts on the convex hull enters as a stoichiometric phase with one sublattice per element. Its Gibbs energy per
mole of atoms is $\sum_i x_iG_i^\mathrm{ref}(T)+\Delta E_\mathrm{f}$, with $G_i^\mathrm{ref}$ our Gibbs energy of
element $i$ in its stable phase at 298.15\,K and $\Delta E_\mathrm{f}$ the Materials Project formation energy, from
its mixed GGA/GGA+U/\rSCAN{} hull~\cite{Kingsbury2022}. The liquid gets the excess Gibbs energy
$x_ax_b[L_0+L_1(x_a-x_b)]$ with $L_0$ and $L_1$ fitted by least squares to the hull line between the pure elements,
sampled uniformly in $x$, with no temperature dependence. Where the free fit has $|L_1|>|L_0|/3$, which lets the
excess energy curve downward near one end and the liquid split, the best fit on the limit $|L_1|=|L_0|/3$ is used
instead; the excess energy is then convex in $x$ at every temperature. The solid solutions keep ideal mixing.
A compound takes the name of a phase of the pair's assessment whose composition range holds it and whose structure
designation, where the phase's name or description gives one, has the compound's space group; a phase without a
designation must be a line compound at the compound's composition, and a compound with two such candidates keeps its
own name. Two compounds of Re--Zr that this rule misses are named by hand after the assessed phases whose structures
they have: Re$_{24}$Zr$_5$ ($I\bar{4}3m$, $\alpha$-Mn type) after $\chi$, whose designation, A12, is missing from the
rule's table of structures, and Re$_{25}$Zr$_{21}$ ($R\bar{3}c$) after the phase of that name, which the assessment
models over a composition range without a designation. By composition alone, a hull compound stands for an assessed phase if it lies within the phase's traced
single-phase range (to 0.003 in mole fraction). The diagrams are traced
from 300\,K with the convex-hull tracer above. For the comparison with the assessments, the upper temperature of a
compound is the top of its first continuous range of stability, the assessed liquid's excess Gibbs energy at
$x=0.5$ is taken at the assessed liquidus temperature there, and the assessed formation enthalpy of a compound is
that of its phase at the compound's composition at 298.15\,K, relative to the assessment's elements in their stable
states, both from pycalphad. A compound melts congruently in the assessment if the assessed trace has a congruent
point of the liquid with the phase the compound is named after; there the assessed liquid's excess enthalpy and
Gibbs energy are taken at the compound's composition and the assessed melting temperature, relative to the
assessment's pure liquids.

\subsection*{Solution phases}
The third stage adds excess terms to the fcc, bcc and hcp solutions and homogeneity ranges to the compounds, from
static uMLIP energies, with positions and cell relaxed without constraint. For each lattice
and element as host, one solute atom in a 216- or 288-atom cell gives the dilute limit; special quasirandom
structures~\cite{Zunger1990} at 25, 50 and 75\,at.\%, generated once per lattice and shared by all pairs, give the
concentrated points. A host or sample that leaves its lattice on relaxation is not used. Where the host leaves a
lattice, as Ni does bcc, the dilute limit on that lattice is borrowed from the host's ground-state lattice, as a
difference from that lattice's own end members, with \borrowSigma\,kJ\,mol$^{-1}$ added to its uncertainty: the
root-mean-square difference between the fcc and hcp dilute limits wherever the uMLIP gives both. The quasirandom
samples on that half of the composition range are then left out, so the fit's two ends come from different
lattices only through the borrowed point. Each energy is taken
relative to our own model's 0\,K end members on the same lattice, placed on the uMLIP's scale through the element's
ground state: our end member on a lattice is our 0\,K Gibbs energy on that lattice, minus ours of the ground state,
plus the uMLIP's energy of the ground state, so that our lattice stabilities are kept. Redlich--Kister $L_0$ and,
with enough points, $L_1$, both independent of temperature, are fitted to each phase's points with at least one
point left over. The exception is a phase with only two points, most often its two dilute limits, which takes
$L_0$ and $L_1$ through both (\msTwoPointN{} of the \msPhaseN{} solution phases). The ideal mixing entropy is kept. For the \msMpN{} hull compounds whose antisite energies this
stage computes, the uMLIP's formation energies differ from those of the Materials Project by a median of
\msMpMedAbs\,meV per atom (\msMpWithin{} within 30\,meV, at most \msMpMaxAbs\,meV), and the uMLIP binds them less
strongly, by a median of \msMpBias\,meV per atom.

In a compound, each kind of antisite goes to its cheapest site. A side of the compound mixes only if the antisite's
cost, measured on the uMLIP's own tie line through the compound and its neighbour on our hull, lies between 0 and
0.8\,eV, and if the resulting Gibbs energy stays above our hull at 0\,K over the whole sublattice; a negative cost
is flagged and leaves that side stoichiometric. The far end member is our own fcc, bcc or hcp phase where the swapped
cell relaxes onto it; another compound of the pair is not used as one, and any other far end member is placed at our
hull plus the uMLIP's height above its own lower hull. With one of our phases as the far end member, $L_0$ and $L_1$ of
that sublattice reproduce the uMLIP's dilute antisite energy on the compound's side and our own solid solution's
partial Gibbs energy on the far side. A side is also kept stoichiometric if, traced, its phase shows a second field
beyond a hull neighbour. In a pair without hull compounds the liquid takes the excess terms of the solid phase that
melts.

The diagrams of the 78 pairs of the first 13 elements were reviewed under all four treatments for phases that the
excess terms make stable and experiment does not show. After this review, the author released all of them and
deferred the fixes; \fixLaterN{} pairs are listed, in \fixLaterGroups{} groups: two Redlich--Kister terms that overshoot a borrowed end,
by 47--95\,kJ\,mol$^{-1}$ (Al--Ta, Al--V, Au--Ta, Hf--Ta); a borrowed value that makes its lattice too stable
(Ni--V, where hcp takes the dilute limit of bcc V) or one bcc term fitted to two borrowed ends (Ni--Ti, whose bcc
now takes two terms, one through each end); near-ties of 0.2--6\,kJ\,mol$^{-1}$ between lattices in the uMLIP's own points, which
put a solution on another lattice, such as bcc in Al--Cu or hcp in Ni--W (seven pairs, Mo--Ni, Ni--W, Ni--Ta, Al--Cu, Au--Cu, Al--Ti and Cu--Ti); compounds that the 0\,K hull
lacks, such as the C15 Laves phases of Hf--V and V--Zr, 64 and 83\,meV per atom above it (alloy MD now computes both,
Section~\ref{sec:md}); and Au--Ni, where
the uMLIP's fcc mixing energy is 1.6--2.0 times the published enthalpy and the terms carry no excess entropy, so
that fcc and liquid separate where experiment shows a continuous solution. The review and the list are recorded
per pair. The \nLatePairs{} pairs with \elLateOr, added later, were run under the same rules, which hold back
none of them. In those with Ag, Ir, Re or Ru, the artefacts found so far are bcc fields across most of Ag--Al and
Ag--Cu, which come from the extrapolation of Ag's bcc phase, and mid-composition hcp fields in Ir--Ta and Ir--V, where
hcp Ta and V relax away in the uMLIP and their ends are borrowed. The \nUnreviewedPairs{} pairs with Os, Pd, Pt or Zn
are not in the review record yet. The hcp fields that Ag's single-$k$-point data had given the Ag side of Ag--Al,
Ag--Au and Ag--Cu are gone with its mesh (Section~\ref{sec:unary}). In panel~10, the solid phases with kept MD runs
take their terms from those runs instead (Alloy molecular dynamics, below).

\subsection*{Alloy molecular dynamics}
The Nb--Ni alloy terms come from \mdJobs{} SLUSCHI-UP entropy jobs with the settings of the element jobs. They are the
liquid runs of four jobs started from special quasirandom structures, fcc Nb$_{25}$Ni$_{75}$ and Nb$_{50}$Ni$_{50}$
(256 atoms) and bcc Nb$_{50}$Ni$_{50}$ and Nb$_{75}$Ni$_{25}$ (128 atoms), and the runs of Ni$_3$Nb (D0$_a$) and
$\mu$ (Nb$_7$Ni$_6$) in their Materials Project structures. For each run, $G=H-TS$, with $H$ the MD energy and $S$ the MDS entropy, minus
the composition-weighted Gibbs energies of the pure elements (this paper's \trMDS{} functions without their
electronic part, which the alloy runs do not have) is the run's excess or formation Gibbs energy per mole of atoms.
The liquid's MDS entropy includes its configurational part, computed as for the elements from the probabilities of
each ordered pair of species, so the liquid's terms are fitted to the MD Gibbs energy of mixing less the ideal term
that the database format adds, and the mixing entropy is counted once. The job pages report the configurational part
with the factor \sconfScale{} (Entropies). The alloy liquids take the pages' value divided by that factor, while the
element liquids keep it. The liquid's \mdLiqRuns{} runs (25, 50 and 75\,at.\% Nb, \mdLiqTlo--\mdLiqThi\,K) give
$L_k=a_k+b_kT$, $k=0,1,2$, fitted by least squares like the liquids of the automatic run below (root-mean-square
deviation \mdLiqRms\,kJ\,mol$^{-1}$). With no liquid runs between 75\,at.\% Nb and pure Nb, the (Nb) liquidus
there rests on the extrapolation of this fit. Each compound's formation Gibbs energy, relative to bcc Nb and fcc Ni, is $a+bT$ fitted to its
crystalline runs (\mdThreeRuns{} for Ni$_3$Nb, 298--1685\,K; \mdMuRuns{} for $\mu$, 298--1711\,K); its formation
entropy is $-b$. The solid solutions take the uMLIP terms of the third stage by its rules (Solution phases,
above; \mdSolidPts{} points over fcc, bcc and hcp), and so does Ni$_3$Nb's homogeneity range: Ni mixes onto the Nb
sublattice, with our hcp Ni as the far end member, while the Nb-rich side stays stoichiometric, since its far end
member is not a minimum in the uMLIP. The crystalline runs of the quasirandom-structure jobs are not used. A compound's entropy also takes half its job page's 1\,ps \TC{} increment
where the page gives one (Ni$_3$Nb, not $\mu$), and its formation is then taken against the elements' functions with
theirs. These terms are differences in the frame of the runs; the database carries them over relative to the elements
into \trRTC. Each run also has its own \rSCAN{} offset, from DFT reruns of the jobs: the mean difference between
its snapshots' \rSCAN{} and potential energies, with the electronic part taken out, relative to that of the
elements, added to the run's excess or formation enthalpy before the fit; the electronic part stays linear in
composition. Under \trRTC{} Nb melts at \mdTmNb\,K and Ni at \mdTmNi\,K.

Further compounds and liquids come from an automatic run. It ranks the compound phases that an assessment has and the
pair's diagram on the website lacks (panel 11 where it exists, else panel 9), and the pairs' liquids, by the share of
the phase-fraction distance they account for, and submits SLUSCHI-UP MDS jobs for each phase the platform can run. A
compound's first job runs on its Materials Project cell, relaxed freely, at the lower of 500\,K below the \trMDS{}
melting point of its elements and, for a phase of the assessment, 100\,K below the top of its range there, rounded
down to 100\,K and not below 500\,K. The elements' melting point is the lower of the two for the run's first jobs and
their composition-weighted mean afterwards. If this temperature is not at least 100\,K above the bottom of the phase's
assessed range, the run moves up to 100\,K above the bottom, rounded down to 100\,K, unless that is within 300\,K of
the elements' melting point, in which case the phase is deferred. Two first jobs ran outside this rule. Ir--Ti's
L1$_0$ ran at 1{,}200\,K instead of 1{,}400\,K, to stay inside its single-phase field in the assessment, and
Al--Ru's Al$_3$Ru$_2$, which the rule defers, ran at 1{,}300\,K, inside its assessed range and about 300\,K below
the melting point of its elements. A compound's second job runs 100\,K below the top of its assessed range, rounded down
to 50\,K. \mdSubstText{}
The run also recomputes, in place, hull compounds that the assessment lacks, to test whether they stay stable; these
run by the melting-point part alone. Three of them are phases of the assessments by structure, which the naming rule
did not find ($\chi$ in Mo--Re and Re--Zr, A15 in Ni--V), and enter panel~10 under the assessed names. Two of them
thereby ran hotter than the rule allows for a phase of the assessment: Mo--Re's $\chi$ at \mdChiMoReT\,K, above the
top of its assessed range at \mdChiMoReTop\,K, and Ni--V's A15 at \mdAfifteenT\,K, less than 100\,K below the top of
its range at \mdAfifteenTop\,K. A liquid's first job runs at 50\,at.\%, 100\,K above the higher of the lowest
temperatures of its two elements' liquid runs, rounded up to 100\,K. Its second job at 50\,at.\% runs about 100\,K
above the assessed liquidus there (50 to 150\,K above it). Where the solids' convex hull at 0\,K is lopsided, with
half the difference of its energies at 25 and 75\,at.\% at least 4\,kJ\,mol$^{-1}$ on the Materials Project's hull or
on the hull with the computed compounds, jobs near 25 and 75\,at.\% run at the temperature of the first.
\mdRunExcText{} \mdLiqTestText{} The jobs recompute DFT snapshots, which give each compound and liquid its own \rSCAN{} correction in
place of its elements'. The first three compounds were run before this was switched on and again with it, and their
first runs take the mean correction of their other runs. Every run is used except those that failed and those that
lost their phase, such as a crystal that melted or changed its structure or a liquid that crystallised. A liquid run
whose job page gives no configurational entropy waits until it does. A compound's formation Gibbs energy is $a+bT$, fitted by least squares
to its runs, or the tangent at their temperature where they share one, with the entropy and frame of the Nb--Ni
compounds. The rules of the solution stage (Solution phases, above) then give it antisite terms from the uMLIP, a
sublattice model, or keep it a line compound. A liquid has as many Redlich--Kister terms $a+bT$ as it has
compositions computed, $L_0$ alone at 50\,at.\% and up to $L_2$ at three, fitted by least squares to every run's
mixing enthalpy and Gibbs energy against our element liquids. With more than one composition, its Gibbs energy is kept
convex in composition, with a curvature of at least 0.1\,kJ\,mol$^{-1}$ at 200--4000\,K. Its configurational entropy
is counted once, as for Nb--Ni, and in full. Each pair keeps panel 7's hull compounds beside its computed phases,
except that a computed compound replaces the hull compound of the same Materials Project entry (\mdReplacedN{} in \mdReplacedPairsWord{} pairs, marked in Supplementary
Table~\siref{tab:mdspairs}; the assessments lack \mdNoRefWord{} of them: \mdNoRefList), and, until its own liquid is computed, panel 7's liquid as a labelled stand-in.

Solid solutions are sampled with SLUSCHI-UP MDS jobs of random cells from the quasirandom set of the third stage,
started in the solid. A fcc, bcc or hcp phase is run if its single-phase field on our own diagrams (panel~10 where it
exists, else panel~8) reaches above the melting points of both elements or is wider than 10\,at.\%. A phase outside
these is run as well if its field grows, or reaches above both melting points, once the other phases of its pair take
MD terms (\mdSsGrowWord{} of the phases in panel~10). Each phase runs at two compositions, chosen by the lattice's role
in the pair. They are 25 and 50\,at.\% of the second element on the first element's lattice, 50 and 75\,at.\% on the
second's, 25 and 75\,at.\% where both elements share it, and 50\,at.\% and the side of the field on a lattice of
neither. A run's temperature is 300\,K below the composition-weighted melting point of the uMLIP and at least 150\,K
below our solidus at that composition, rescaled to the uMLIP's melting points. It is rounded down to a multiple of
100\,K and is at least 300\,K. A run is kept if every species diffuses more slowly than
$5\times10^{-7}$\,cm$^2$\,s$^{-1}$, the atoms' motion about their mean positions is steady (within 10\% between the
last half and the last quarter of the run), and the cell keeps at least 85\% of its lattice. A lost run is repeated
once at 0.8 times its temperature. Each kept run gives an excess enthalpy and entropy against our element functions on
the same lattice, in the frame of the Nb--Ni compounds. The page's \TC{} increment and the run's own \rSCAN{}
correction enter only where every kept run of the phase has them. \mdSsFrameText{} Per composition, the excess
Gibbs energy is the tangent at the run's temperature, or the line through the runs where there are several.
$L_0$ and $L_1$, each $a+bT$, pass through two compositions and are fitted to three by weighted least squares
(\mdSsThreeXWord{} phases so far). A phase with one kept composition takes $L_0$
through it and $L_1$ from the uMLIP at 0\,K (\mdSsOneXWord{} so far). The ideal mixing entropy is kept, since the
frozen random cell has none. A dilute-side run at 12.5\,at.\% is added where the fit's dilute end at 0\,K misses the
uMLIP's dilute value by more than 10\,kJ per mole of solute, unless the solute's reference on that lattice is
extrapolated beyond its data at the runs' temperatures. \mdSsDilText{} \mdSsFarText{} A compound side whose far end member is one of these solutions
takes that solution's dilute-limit slope in temperature. Phases without a kept run keep the uMLIP terms at 0\,K.

\subsection*{Reference diagrams}
The reference for each pair is the dataset of the SGTE collection of binary datasets~\cite{Hallstedt2025} marked as
included in Landolt--B\"ornstein, or, for the \nRefNotLB{} pairs that have none, its newest dataset (Supplementary
Table~\siref{tab:refs}). The five Au pairs with Mo, Nb, Ta, V and W have no open assessment in the collection, and
\nRefNoData{} other pairs have no dataset in it (listed with Supplementary Table~\siref{tab:refs}).
Of these datasets, \nRefMinicalphad{} were rewritten in plain TDB syntax without changing any
Gibbs energy and traced like ours; the \nRefPycalphad{} with models the engine does not handle (sublattice compounds,
ordering, the magnetic model of Ni~\cite{Hillert1978}) were traced with the convex-hull tracer above. The \refLasGText{}
dataset writes \refLasGWord{} end members of its ordered phases as L parameters with one species on each sublattice.
Because pycalphad's model leaves such parameters out, the tracer reads them as G, as Thermo-Calc does. The datasets of
\refPendingText{} are not traced yet. Their $\gamma$ phases (Ag--Zn and Pd--Zn) and $\sigma$ phase (Mo--Ru) mix both
elements on three or four sublattices, and the tracer minimises over one internal variable at most. The tracer has no
model for the gas phases of the \refNoGasText{} datasets, so their traced diagrams show liquid where the assessments
have gas. Of their
\nRefEq{} equilibria, \nRefUnverified{} are unverified. The middle diagrams use the SGTE Unary~5.0 pure
elements~\cite{Dinsdale1991} with ideal mixing; for the Ni pairs they keep SGTE's magnetic term for Ni. The
published pure-element transitions are those of the ASM compilation~\cite{Massalski1990}, with V's melting point
from Ref.~\cite{Smith1989}; those of Al, Cu, Hf, Y and Zr agree with SGTE's~\cite{Dinsdale1991} within 3\,K. For \elSgteText,
which have no transition below melting, the melting points are SGTE's~\cite{Dinsdale1991}.

\subsection*{Fine-tuning}
The fine-tuning varies, for each element and phase, $\Delta G=a+bT+cT^2$ (\ftUnaryTerms{} Gibbs energies), and
Redlich--Kister terms $L_k=c_k+d_kT$, $k=0,1$, for \ftExcessTerms{} solution phases in the \ftExcessPairs{} pairs with a
binary key point (\ftExcessList): those that take part in a key point and the liquid of Mo--Ti and Ti--W, which takes
part in none but gets terms because the bcc does, so that the liquidus can keep its published shape. All other
phases, and the other pairs, keep ideal mixing. The key points are \ftN{} values: \ftNpure{} pure-element
temperatures and, in the six pairs, \ftNbinT{} binary temperatures and \ftNbinX{} compositions. The uncertainty $\sigma$
of a key point is the published one where given, else 5\,K for a pure-element transition, 10\,K for an invariant and
0.01 for a composition, and 25\,K and 0.03 (or a third of the composition, if smaller) for values published as
approximate. No diagram is traced during the fit: each key point's temperature and phase compositions are variables,
at which its equilibrium conditions are imposed exactly. At fixed states the problem is a convex quadratic programme
in the parameters; the states are updated by sequential quadratic programming~\cite{Nocedal2006}. Inequality
constraints keep every other phase above the common tangent at each key point, keep each element's published
sequence of stable phases, prevent a second gap top, a congruent point or a liquid gap in Mo--Ti and Ti--W, and forbid
miscibility gaps that no key point requires. The weight $\lambda$ is swept over $10^{-4}$--$10^{3}$ and chosen
where $\chi^2=N$~\cite{Morozov1966,Tikhonov1977}. Every fine-tuned database is then traced with the same tracer and its key
points are read off the traced diagram: \ftTracedN{} of the \ftN{} are found there and agree with the fit to
\ftTracedK\,K and $\ftTracedX$ in mole fraction.

The liquid scale of the line compounds multiplies the hull-fitted $L_0$ and $L_1$ of every pair by one factor, \lcScale.
For a compound that melts congruently in its pair's assessment, $f^*=(G_\mathrm{c}-G_\mathrm{l}^\mathrm{id})/
G_\mathrm{l}^\mathrm{xs}$ is the factor at which it would melt at the assessed temperature, with $G_\mathrm{c}$ its
Gibbs energy, $G_\mathrm{l}^\mathrm{id}$ the ideal liquid's and $G_\mathrm{l}^\mathrm{xs}$ the hull-fitted excess, all
at the compound's composition and the assessed melting temperature, from the unscaled \trRTC{} database. The factor
was chosen as the best single factor for these melting points on earlier versions of the data: 0.82 at first, then
0.84, and \lcScale{} for the element data before their liquids took the two-state form. It has not been chosen again
for the data used here, on which the median of $f^*$ is \lcFstarMed. The scaled databases are then fine-tuned like the others, in one fit over their \lcscftPairs{}
pairs, but on the pure-element key points only: the fit models neither compounds nor a database's own excess
terms, so the binary key points, and with them the fitted excess terms, are left out. The scaled liquid terms are
kept, and the compounds, whose Gibbs energies refer to their elements' reference phases, move with those. The
databases from alloy MD (panel 11) take this fit's element changes unchanged, so that each element is the same in
panels 6, 9 and 11; their alloy terms are kept, and their compounds move with their elements.

The fine-tuning of the scaled databases, and of the databases with the solution terms and from alloy MD, has a
second stage, which follows the fit to the elements and leaves the elements as that fit leaves them. Its key points are the congruent melting points of
compounds in the MAPP melting-temperature database~\cite{Hong2021MAPP,Hong2022PNAS}, mostly measured: the database
value nearest the compound's composition, kept where the pair's assessment confirms that the compound melts
congruently, with $\sigma=10$\,K or half the spread of two database values, if larger. Each of the \cmNSix{} such
compounds gets one term $bT$, in J\,mol$^{-1}$ of atoms, on its stoichiometric end member: an entropy of formation
$-b$ that leaves its 0\,K formation energy unchanged. The condition is
$G_\mathrm{liquid}(x_\mathrm{c},T^*)=G_\mathrm{c}(T^*)$ at the compound's composition $x_\mathrm{c}$ and the key-point
temperature $T^*$; the loss is that of Eq.~(\ref{eq:loss}), with $\lVert\Delta G\rVert^2$ the mean of $(bT)^2$ from
300\,K to the top of the pair's diagram, summed over the compounds, and $\lambda$ again chosen where $\chi^2=N$. The
other \cmNeighSix{} compounds of these pairs follow their neighbours: $b$ is linear in composition between the
nearest key points and zero at the pure elements, so no parameter is added, and between two key points the term is
linear in composition and moves no tie line among the compounds there. The stage constrains melting only. Read
back with pycalphad, every compound of the fine-tuned line-compound databases carries its formation energy plus its
$bT$ to $\pycLCdevNfp$\,J\,mol$^{-1}$. In the databases from alloy MD, \mdFtKeyNWord{} compounds in
\mdFtKeyPairsWord{} pairs have such a key point, Ni$_3$Nb among them; their terms use the $\lambda$ of the solution
databases' stage.

Where a pair has an assessment, panels 9 and 11 are then fine-tuned to the assessment itself, as the website shows
them; the diagrams before this step keep their independent scores (Table~\ref{tab:panels}). The elements stay as the
fits above leave them. Each solution phase gets two excess terms and each compound a term $a+bT$ per atom, which
enters $\lVert\Delta G\rVert$, defined as in Eq.~(\ref{eq:loss}) over the pair's phases, only at the temperatures
where the compound exists, in the assessment or before this step. Where a compound has an end member that is a pure
element in its structure, with one element on every sublattice, the fit runs twice: once with the compound's term on
every end member, and once with those end members left as they were. Each run minimises a stand-in for the
phase-fraction distance, sampled from the assessed diagram, plus $\mu\lVert\Delta G\rVert^2$, at several values of
$\mu$. A fit with $\lVert\Delta G\rVert\le\dfCap$\,kJ\,mol$^{-1}$ must pass checks against the assessment and
the starting diagram. In the lowest 200\,K of the diagram it may not lose, over 30\,K or more, a compound that the
assessment shows there and that the starting diagram or the fit itself shows. A compound's single-phase field may not
take a pure end of the diagram where that of the starting diagram does not. Nor may a compound split in two, spread
more than 0.05 wider in mole fraction, or come within 0.05 of a pure end where neither diagram has it. No solution phase
may appear that neither diagram has, or split in two by opening a miscibility gap, such as L + L, that neither diagram
has. A compound with solution terms may not open its range past the
assessment's. Of the fits of both runs that pass and the unchanged diagram, the one with the smallest traced distance
is kept. The fit ran twice in \dfTwiceNine{} pairs of panel 9 and \dfTwiceEleven{} of panel 11, and the run that
leaves the pure-element end members as they were gave the kept diagram in \dfNopureNine{} and \dfNopureEleven{} of
them. Where the assessment has a compound that neither the starting diagram nor the fit at the cap shows, a fit is
also tried that first lowers it to 0.5\,kJ\,mol$^{-1}$ below the hull of the other phases and scales the other
changes to fill the cap; \dfCfirstText. \dfKeptText{} The distances of the results are in-sample. In all three fits, $\lVert\Delta G\rVert^2$ is the mean-square change of each Gibbs energy that the fit
changes, summed over those energies. The fits change different terms over different ranges, so the three sizes refer
to different sets of terms.

\subsection*{Use of AI tools}
Large language models assisted with this work between October and December 2026, under the direction of the
author, who reviewed their output. Codex (OpenAI; gpt-6-astra, gpt-6.1-sol, gpt-6.2-astra and gpt-6.2-sol) helped write
minicalphad and the entropy-estimator code of the SLUSCHI-UP workflow, and helped check implementation and text in
earlier versions. Claude (Anthropic; Claude Opus 5.5, with Claude Fable 5.2 in some sessions and Claude Haiku 5.5 for some
delegated tasks, in Claude Code) wrote, in parallel sessions that the author directed, the code that reads the job pages, assigns the points
and fits the Gibbs functions, the pipeline that turns them into databases, diagrams and comparisons, the
line-compound, solution-phase and alloy-MD stages, the convex-hull tracer, the fine-tuning, the website and the
scripts that regenerate this paper's numbers, figures and tables from a frozen snapshot; it ran the pipeline and the
uMLIP calculations,
and it assisted the author in writing the manuscript. Every physical rule, every exclusion of data and every release of a
database was the author's decision; no AI tool is an author. The author is responsible for the manuscript and its
underlying scientific claims.

\section*{Data availability}
The databases of first-principles Gibbs energies with ideal mixing, with line compounds, with the uMLIP solution
terms and, for the \mdTenPairsWord{} pairs of Section~\ref{sec:md}, with alloy terms from MD (TDB format), the fine-tuned and liquid-scaled databases, the diagram traces and figures, and the
element records they were built from are available on the SLUSCHI-MAPP ThermoData website
(\url{https://www.sluschi-mapp.org/thermodata/}) under the Creative Commons Attribution-NonCommercial 4.0
International licence (CC BY-NC 4.0). The fine-tuned and liquid-scaled databases are labelled there as not
first-principles. This paper uses the website build of 28 December 2026, 17:00 MST (\nElements{} elements,
\nPairs{} pairs), and every page of the website shows the stamp of its build. At the time of writing, the website
is updated several times a week as new data arrive, so later builds can show diagrams and databases that differ
from those used here. Files derived from the SGTE collection of
binary datasets~\cite{Hallstedt2025} remain under its CC BY 4.0 licence, and the compound formation energies are
from the Materials Project~\cite{Jain2013}, also under CC BY 4.0. SLUSCHI-UP publishes the underlying entropy job
pages at \url{https://jobs.sluschi-mapp.org/entropy-jobs}; this index can show results newer than those used here,
and values there can be revised in place.

\section*{Code availability}
The software that produced these results is proprietary to SLUSCHI-MAPP LLC and is not publicly released. It
comprises the SLUSCHI-UP entropy workflow, including the \TC{} estimator; the minicalphad equilibrium engine; and
the scripts that read the job pages, fit the Gibbs functions, write the databases, add the line compounds, trace
and compare the diagrams, and fit the fine-tuned databases. The Methods describe its algorithms. The third-party
codes, LAMMPS, MatterSim, VASP and pycalphad, are cited where they are used.

\section*{Acknowledgements}
We thank Qing Chen (Thermo-Calc Software and KTH Royal Institute of Technology) for frequent discussions. All of the
platform's code, about \codeLines{} lines, was written with Claude Code (Anthropic), directed by the author (Methods).
The archived MD and DFT production jobs were run on Sol at Arizona State University Research Computing.

\section*{Funding}
No funding was received for this work.

\section*{Author contributions}
Q.-J.H. conceived the study, developed the methods and software, performed the calculations, analysed the
results and wrote the manuscript with the assistance of Claude (Anthropic).

\section*{Competing interests}
Q.-J.H. owns SLUSCHI-MAPP LLC, which operates the SLUSCHI-UP web service that produced the job data and
the SLUSCHI-MAPP ThermoData website that presents the results.

\bibliographystyle{apsrev4-2}
\bibliography{refs}

\begin{thebibliography}{66}%
\makeatletter
\providecommand \@ifxundefined [1]{%
 \@ifx{#1\undefined}
}%
\providecommand \@ifnum [1]{%
 \ifnum #1\expandafter \@firstoftwo
 \else \expandafter \@secondoftwo
 \fi
}%
\providecommand \@ifx [1]{%
 \ifx #1\expandafter \@firstoftwo
 \else \expandafter \@secondoftwo
 \fi
}%
\providecommand \natexlab [1]{#1}%
\providecommand \enquote  [1]{``#1''}%
\providecommand \bibnamefont  [1]{#1}%
\providecommand \bibfnamefont [1]{#1}%
\providecommand \citenamefont [1]{#1}%
\providecommand \href@noop [0]{\@secondoftwo}%
\providecommand \href [0]{\begingroup \@sanitize@url \@href}%
\providecommand \@href[1]{\@@startlink{#1}\@@href}%
\providecommand \@@href[1]{\endgroup#1\@@endlink}%
\providecommand \@sanitize@url [0]{\catcode `\\12\catcode `\$12\catcode
  `\&12\catcode `\#12\catcode `\^12\catcode `\_12\catcode `\%12\relax}%
\providecommand \@@startlink[1]{}%
\providecommand \@@endlink[0]{}%
\providecommand \url  [0]{\begingroup\@sanitize@url \@url }%
\providecommand \@url [1]{\endgroup\@href {#1}{\urlprefix }}%
\providecommand \urlprefix  [0]{URL }%
\providecommand \Eprint [0]{\href }%
\providecommand \doibase [0]{https://doi.org/}%
\providecommand \selectlanguage [0]{\@gobble}%
\providecommand \bibinfo  [0]{\@secondoftwo}%
\providecommand \bibfield  [0]{\@secondoftwo}%
\providecommand \translation [1]{[#1]}%
\providecommand \BibitemOpen [0]{}%
\providecommand \bibitemStop [0]{}%
\providecommand \bibitemNoStop [0]{.\EOS\space}%
\providecommand \EOS [0]{\spacefactor3000\relax}%
\providecommand \BibitemShut  [1]{\csname bibitem#1\endcsname}%
\let\auto@bib@innerbib\@empty
\bibitem [{\citenamefont {Kaufman}\ and\ \citenamefont
  {Bernstein}(1970)}]{Kaufman1970}%
  \BibitemOpen
  \bibfield  {author} {\bibinfo {author} {\bibfnamefont {L.}~\bibnamefont
  {Kaufman}}\ and\ \bibinfo {author} {\bibfnamefont {H.}~\bibnamefont
  {Bernstein}},\ }\href@noop {} {\emph {\bibinfo {title} {Computer Calculation
  of Phase Diagrams with Special Reference to Refractory Metals}}}\ (\bibinfo
  {publisher} {Academic Press},\ \bibinfo {address} {New York},\ \bibinfo
  {year} {1970})\BibitemShut {NoStop}%
\bibitem [{\citenamefont {Saunders}\ and\ \citenamefont
  {Miodownik}(1998)}]{Saunders1998}%
  \BibitemOpen
  \bibfield  {author} {\bibinfo {author} {\bibfnamefont {N.}~\bibnamefont
  {Saunders}}\ and\ \bibinfo {author} {\bibfnamefont {A.~P.}\ \bibnamefont
  {Miodownik}},\ }\href@noop {} {\emph {\bibinfo {title} {{CALPHAD}
  (Calculation of Phase Diagrams): A Comprehensive Guide}}}\ (\bibinfo
  {publisher} {Pergamon},\ \bibinfo {address} {Oxford},\ \bibinfo {year}
  {1998})\BibitemShut {NoStop}%
\bibitem [{\citenamefont {Lukas}\ \emph {et~al.}(2007)\citenamefont {Lukas},
  \citenamefont {Fries},\ and\ \citenamefont {Sundman}}]{Lukas2007}%
  \BibitemOpen
  \bibfield  {author} {\bibinfo {author} {\bibfnamefont {H.~L.}\ \bibnamefont
  {Lukas}}, \bibinfo {author} {\bibfnamefont {S.~G.}\ \bibnamefont {Fries}},\
  and\ \bibinfo {author} {\bibfnamefont {B.}~\bibnamefont {Sundman}},\
  }\href@noop {} {\emph {\bibinfo {title} {Computational Thermodynamics: The
  {Calphad} Method}}}\ (\bibinfo  {publisher} {Cambridge University Press},\
  \bibinfo {address} {Cambridge},\ \bibinfo {year} {2007})\BibitemShut
  {NoStop}%
\bibitem [{\citenamefont {Zunger}\ \emph {et~al.}(1990)\citenamefont {Zunger},
  \citenamefont {Wei}, \citenamefont {Ferreira},\ and\ \citenamefont
  {Bernard}}]{Zunger1990}%
  \BibitemOpen
  \bibfield  {author} {\bibinfo {author} {\bibfnamefont {A.}~\bibnamefont
  {Zunger}}, \bibinfo {author} {\bibfnamefont {S.-H.}\ \bibnamefont {Wei}},
  \bibinfo {author} {\bibfnamefont {L.~G.}\ \bibnamefont {Ferreira}},\ and\
  \bibinfo {author} {\bibfnamefont {J.~E.}\ \bibnamefont {Bernard}},\
  }\href@noop {} {\bibfield  {journal} {\bibinfo  {journal} {Phys. Rev. Lett.}\
  }\textbf {\bibinfo {volume} {65}},\ \bibinfo {pages} {353} (\bibinfo {year}
  {1990})}\BibitemShut {NoStop}%
\bibitem [{\citenamefont {Sanchez}\ \emph {et~al.}(1984)\citenamefont
  {Sanchez}, \citenamefont {Ducastelle},\ and\ \citenamefont
  {Gratias}}]{Sanchez1984}%
  \BibitemOpen
  \bibfield  {author} {\bibinfo {author} {\bibfnamefont {J.~M.}\ \bibnamefont
  {Sanchez}}, \bibinfo {author} {\bibfnamefont {F.}~\bibnamefont
  {Ducastelle}},\ and\ \bibinfo {author} {\bibfnamefont {D.}~\bibnamefont
  {Gratias}},\ }\href@noop {} {\bibfield  {journal} {\bibinfo  {journal}
  {Physica A}\ }\textbf {\bibinfo {volume} {128}},\ \bibinfo {pages} {334}
  (\bibinfo {year} {1984})}\BibitemShut {NoStop}%
\bibitem [{\citenamefont {Liu}(2009)}]{Liu2009}%
  \BibitemOpen
  \bibfield  {author} {\bibinfo {author} {\bibfnamefont {Z.-K.}\ \bibnamefont
  {Liu}},\ }\href@noop {} {\bibfield  {journal} {\bibinfo  {journal} {J. Phase
  Equilib. Diffus.}\ }\textbf {\bibinfo {volume} {30}},\ \bibinfo {pages} {517}
  (\bibinfo {year} {2009})}\BibitemShut {NoStop}%
\bibitem [{\citenamefont {Turchi}\ \emph {et~al.}(2007)\citenamefont {Turchi}
  \emph {et~al.}}]{Turchi2007}%
  \BibitemOpen
  \bibfield  {author} {\bibinfo {author} {\bibfnamefont {P.~E.~A.}\
  \bibnamefont {Turchi}} \emph {et~al.},\ }\href@noop {} {\bibfield  {journal}
  {\bibinfo  {journal} {Calphad}\ }\textbf {\bibinfo {volume} {31}},\ \bibinfo
  {pages} {4} (\bibinfo {year} {2007})}\BibitemShut {NoStop}%
\bibitem [{\citenamefont {van~de Walle}\ and\ \citenamefont
  {Ceder}(2002)}]{vandeWalle2002JPE}%
  \BibitemOpen
  \bibfield  {author} {\bibinfo {author} {\bibfnamefont {A.}~\bibnamefont
  {van~de Walle}}\ and\ \bibinfo {author} {\bibfnamefont {G.}~\bibnamefont
  {Ceder}},\ }\href@noop {} {\bibfield  {journal} {\bibinfo  {journal} {J.
  Phase Equilib.}\ }\textbf {\bibinfo {volume} {23}},\ \bibinfo {pages} {348}
  (\bibinfo {year} {2002})}\BibitemShut {NoStop}%
\bibitem [{\citenamefont {van~de Walle}\ \emph {et~al.}(2002)\citenamefont
  {van~de Walle}, \citenamefont {Asta},\ and\ \citenamefont
  {Ceder}}]{vandeWalle2002ATAT}%
  \BibitemOpen
  \bibfield  {author} {\bibinfo {author} {\bibfnamefont {A.}~\bibnamefont
  {van~de Walle}}, \bibinfo {author} {\bibfnamefont {M.}~\bibnamefont {Asta}},\
  and\ \bibinfo {author} {\bibfnamefont {G.}~\bibnamefont {Ceder}},\
  }\href@noop {} {\bibfield  {journal} {\bibinfo  {journal} {Calphad}\ }\textbf
  {\bibinfo {volume} {26}},\ \bibinfo {pages} {539} (\bibinfo {year}
  {2002})}\BibitemShut {NoStop}%
\bibitem [{\citenamefont {van~de Walle}\ \emph {et~al.}(2017)\citenamefont
  {van~de Walle}, \citenamefont {Sun}, \citenamefont {Hong},\ and\
  \citenamefont {Kadkhodaei}}]{vandeWalle2017}%
  \BibitemOpen
  \bibfield  {author} {\bibinfo {author} {\bibfnamefont {A.}~\bibnamefont
  {van~de Walle}}, \bibinfo {author} {\bibfnamefont {R.}~\bibnamefont {Sun}},
  \bibinfo {author} {\bibfnamefont {Q.-J.}\ \bibnamefont {Hong}},\ and\
  \bibinfo {author} {\bibfnamefont {S.}~\bibnamefont {Kadkhodaei}},\ }\href
  {https://doi.org/10.1016/j.calphad.2017.05.005} {\bibfield  {journal}
  {\bibinfo  {journal} {Calphad}\ }\textbf {\bibinfo {volume} {58}},\ \bibinfo
  {pages} {70} (\bibinfo {year} {2017})}\BibitemShut {NoStop}%
\bibitem [{\citenamefont {{\AA}ngqvist}\ \emph {et~al.}(2019)\citenamefont
  {{\AA}ngqvist}, \citenamefont {Rahm}, \citenamefont {Gharaee},\ and\
  \citenamefont {Erhart}}]{Angqvist2019}%
  \BibitemOpen
  \bibfield  {author} {\bibinfo {author} {\bibfnamefont {M.}~\bibnamefont
  {{\AA}ngqvist}}, \bibinfo {author} {\bibfnamefont {J.~M.}\ \bibnamefont
  {Rahm}}, \bibinfo {author} {\bibfnamefont {L.}~\bibnamefont {Gharaee}},\ and\
  \bibinfo {author} {\bibfnamefont {P.}~\bibnamefont {Erhart}},\ }\href
  {https://doi.org/10.1103/PhysRevMaterials.3.073605} {\bibfield  {journal}
  {\bibinfo  {journal} {Phys. Rev. Mater.}\ }\textbf {\bibinfo {volume} {3}},\
  \bibinfo {pages} {073605} (\bibinfo {year} {2019})}\BibitemShut {NoStop}%
\bibitem [{\citenamefont {Alf{\`e}}\ \emph {et~al.}(1999)\citenamefont
  {Alf{\`e}}, \citenamefont {Gillan},\ and\ \citenamefont {Price}}]{Alfe1999}%
  \BibitemOpen
  \bibfield  {author} {\bibinfo {author} {\bibfnamefont {D.}~\bibnamefont
  {Alf{\`e}}}, \bibinfo {author} {\bibfnamefont {M.~J.}\ \bibnamefont
  {Gillan}},\ and\ \bibinfo {author} {\bibfnamefont {G.~D.}\ \bibnamefont
  {Price}},\ }\href@noop {} {\bibfield  {journal} {\bibinfo  {journal}
  {Nature}\ }\textbf {\bibinfo {volume} {401}},\ \bibinfo {pages} {462}
  (\bibinfo {year} {1999})}\BibitemShut {NoStop}%
\bibitem [{\citenamefont {Grabowski}\ \emph {et~al.}(2009)\citenamefont
  {Grabowski}, \citenamefont {Ismer}, \citenamefont {Hickel},\ and\
  \citenamefont {Neugebauer}}]{Grabowski2009}%
  \BibitemOpen
  \bibfield  {author} {\bibinfo {author} {\bibfnamefont {B.}~\bibnamefont
  {Grabowski}}, \bibinfo {author} {\bibfnamefont {L.}~\bibnamefont {Ismer}},
  \bibinfo {author} {\bibfnamefont {T.}~\bibnamefont {Hickel}},\ and\ \bibinfo
  {author} {\bibfnamefont {J.}~\bibnamefont {Neugebauer}},\ }\href@noop {}
  {\bibfield  {journal} {\bibinfo  {journal} {Phys. Rev. B}\ }\textbf {\bibinfo
  {volume} {79}},\ \bibinfo {pages} {134106} (\bibinfo {year}
  {2009})}\BibitemShut {NoStop}%
\bibitem [{\citenamefont {Widom}(1963)}]{Widom1963}%
  \BibitemOpen
  \bibfield  {author} {\bibinfo {author} {\bibfnamefont {B.}~\bibnamefont
  {Widom}},\ }\href@noop {} {\bibfield  {journal} {\bibinfo  {journal} {J.
  Chem. Phys.}\ }\textbf {\bibinfo {volume} {39}},\ \bibinfo {pages} {2808}
  (\bibinfo {year} {1963})}\BibitemShut {NoStop}%
\bibitem [{\citenamefont {Lin}\ \emph {et~al.}(2003)\citenamefont {Lin},
  \citenamefont {Blanco},\ and\ \citenamefont {Goddard}}]{Lin2003}%
  \BibitemOpen
  \bibfield  {author} {\bibinfo {author} {\bibfnamefont {S.-T.}\ \bibnamefont
  {Lin}}, \bibinfo {author} {\bibfnamefont {M.}~\bibnamefont {Blanco}},\ and\
  \bibinfo {author} {\bibfnamefont {W.~A.}\ \bibnamefont {Goddard}},\
  }\href@noop {} {\bibfield  {journal} {\bibinfo  {journal} {J. Chem. Phys.}\
  }\textbf {\bibinfo {volume} {119}},\ \bibinfo {pages} {11792} (\bibinfo
  {year} {2003})}\BibitemShut {NoStop}%
\bibitem [{\citenamefont {Hong}\ and\ \citenamefont {van~de
  Walle}(2012)}]{Hong2012}%
  \BibitemOpen
  \bibfield  {author} {\bibinfo {author} {\bibfnamefont {Q.-J.}\ \bibnamefont
  {Hong}}\ and\ \bibinfo {author} {\bibfnamefont {A.}~\bibnamefont {van~de
  Walle}},\ }\href@noop {} {\bibfield  {journal} {\bibinfo  {journal} {J. Chem.
  Phys.}\ }\textbf {\bibinfo {volume} {137}},\ \bibinfo {pages} {094114}
  (\bibinfo {year} {2012})}\BibitemShut {NoStop}%
\bibitem [{\citenamefont {Hong}\ and\ \citenamefont {van~de
  Walle}(2013)}]{Hong2013}%
  \BibitemOpen
  \bibfield  {author} {\bibinfo {author} {\bibfnamefont {Q.-J.}\ \bibnamefont
  {Hong}}\ and\ \bibinfo {author} {\bibfnamefont {A.}~\bibnamefont {van~de
  Walle}},\ }\href@noop {} {\bibfield  {journal} {\bibinfo  {journal} {J. Chem.
  Phys.}\ }\textbf {\bibinfo {volume} {139}},\ \bibinfo {pages} {094114}
  (\bibinfo {year} {2013})}\BibitemShut {NoStop}%
\bibitem [{\citenamefont {Chen}\ and\ \citenamefont {Ong}(2022)}]{Chen2022}%
  \BibitemOpen
  \bibfield  {author} {\bibinfo {author} {\bibfnamefont {C.}~\bibnamefont
  {Chen}}\ and\ \bibinfo {author} {\bibfnamefont {S.~P.}\ \bibnamefont {Ong}},\
  }\href@noop {} {\bibfield  {journal} {\bibinfo  {journal} {Nat. Comput.
  Sci.}\ }\textbf {\bibinfo {volume} {2}},\ \bibinfo {pages} {718} (\bibinfo
  {year} {2022})}\BibitemShut {NoStop}%
\bibitem [{\citenamefont {Deng}\ \emph {et~al.}(2023)\citenamefont {Deng},
  \citenamefont {Zhong}, \citenamefont {Jun}, \citenamefont {Riebesell},
  \citenamefont {Han}, \citenamefont {Bartel},\ and\ \citenamefont
  {Ceder}}]{Deng2023}%
  \BibitemOpen
  \bibfield  {author} {\bibinfo {author} {\bibfnamefont {B.}~\bibnamefont
  {Deng}}, \bibinfo {author} {\bibfnamefont {P.}~\bibnamefont {Zhong}},
  \bibinfo {author} {\bibfnamefont {K.}~\bibnamefont {Jun}}, \bibinfo {author}
  {\bibfnamefont {J.}~\bibnamefont {Riebesell}}, \bibinfo {author}
  {\bibfnamefont {K.}~\bibnamefont {Han}}, \bibinfo {author} {\bibfnamefont
  {C.~J.}\ \bibnamefont {Bartel}},\ and\ \bibinfo {author} {\bibfnamefont
  {G.}~\bibnamefont {Ceder}},\ }\href@noop {} {\bibfield  {journal} {\bibinfo
  {journal} {Nat. Mach. Intell.}\ }\textbf {\bibinfo {volume} {5}},\ \bibinfo
  {pages} {1031} (\bibinfo {year} {2023})}\BibitemShut {NoStop}%
\bibitem [{\citenamefont {Yang}\ \emph {et~al.}(2024)\citenamefont {Yang} \emph
  {et~al.}}]{MatterSim2024}%
  \BibitemOpen
  \bibfield  {author} {\bibinfo {author} {\bibfnamefont {H.}~\bibnamefont
  {Yang}} \emph {et~al.},\ }\href@noop {} {\bibinfo {title} {{MatterSim}: A
  deep learning atomistic model across elements, temperatures and pressures}}
  (\bibinfo {year} {2024}),\ \Eprint {https://arxiv.org/abs/2405.04967}
  {arXiv:2405.04967} \BibitemShut {NoStop}%
\bibitem [{\citenamefont {Batatia}\ \emph {et~al.}(2024)\citenamefont {Batatia}
  \emph {et~al.}}]{Batatia2024}%
  \BibitemOpen
  \bibfield  {author} {\bibinfo {author} {\bibfnamefont {I.}~\bibnamefont
  {Batatia}} \emph {et~al.},\ }\href@noop {} {\bibinfo {title} {A foundation
  model for atomistic materials chemistry}} (\bibinfo {year} {2024}),\ \Eprint
  {https://arxiv.org/abs/2401.00096} {arXiv:2401.00096} \BibitemShut {NoStop}%
\bibitem [{\citenamefont {Hong}\ and\ \citenamefont {Liu}(2025)}]{HongLiu2025}%
  \BibitemOpen
  \bibfield  {author} {\bibinfo {author} {\bibfnamefont {Q.-J.}\ \bibnamefont
  {Hong}}\ and\ \bibinfo {author} {\bibfnamefont {Z.-K.}\ \bibnamefont {Liu}},\
  }\href {https://doi.org/10.1103/PhysRevResearch.7.L012030} {\bibfield
  {journal} {\bibinfo  {journal} {Phys. Rev. Res.}\ }\textbf {\bibinfo {volume}
  {7}},\ \bibinfo {pages} {L012030} (\bibinfo {year} {2025})}\BibitemShut
  {NoStop}%
\bibitem [{\citenamefont {Hong}(2026{\natexlab{a}})}]{HongUP2026}%
  \BibitemOpen
  \bibfield  {author} {\bibinfo {author} {\bibfnamefont {Q.-J.}\ \bibnamefont
  {Hong}},\ }\href {https://doi.org/10.1016/j.commatsci.2026.115108} {\bibfield
   {journal} {\bibinfo  {journal} {Comput. Mater. Sci.}\ }\textbf {\bibinfo
  {volume} {275}},\ \bibinfo {pages} {115108} (\bibinfo {year}
  {2026}{\natexlab{a}})}\BibitemShut {NoStop}%
\bibitem [{\citenamefont {Hong}\ and\ \citenamefont {van~de
  Walle}(2016)}]{Hong2016}%
  \BibitemOpen
  \bibfield  {author} {\bibinfo {author} {\bibfnamefont {Q.-J.}\ \bibnamefont
  {Hong}}\ and\ \bibinfo {author} {\bibfnamefont {A.}~\bibnamefont {van~de
  Walle}},\ }\href@noop {} {\bibfield  {journal} {\bibinfo  {journal}
  {Calphad}\ }\textbf {\bibinfo {volume} {52}},\ \bibinfo {pages} {88}
  (\bibinfo {year} {2016})}\BibitemShut {NoStop}%
\bibitem [{\citenamefont {Hong}(2022)}]{Hong2022CMS}%
  \BibitemOpen
  \bibfield  {author} {\bibinfo {author} {\bibfnamefont {Q.-J.}\ \bibnamefont
  {Hong}},\ }\href {https://doi.org/10.1016/j.commatsci.2022.111684} {\bibfield
   {journal} {\bibinfo  {journal} {Comput. Mater. Sci.}\ }\textbf {\bibinfo
  {volume} {214}},\ \bibinfo {pages} {111684} (\bibinfo {year}
  {2022})}\BibitemShut {NoStop}%
\bibitem [{\citenamefont {CampBell}\ \emph {et~al.}(2026)\citenamefont
  {CampBell}, \citenamefont {Wang},\ and\ \citenamefont {Hong}}]{CampBell2026}%
  \BibitemOpen
  \bibfield  {author} {\bibinfo {author} {\bibfnamefont {A.}~\bibnamefont
  {CampBell}}, \bibinfo {author} {\bibfnamefont {L.}~\bibnamefont {Wang}},\
  and\ \bibinfo {author} {\bibfnamefont {Q.-J.}\ \bibnamefont {Hong}},\ }\href
  {https://doi.org/10.1111/jace.70398} {\bibfield  {journal} {\bibinfo
  {journal} {J. Am. Ceram. Soc.}\ }\textbf {\bibinfo {volume} {109}},\ \bibinfo
  {pages} {e70398} (\bibinfo {year} {2026})}\BibitemShut {NoStop}%
\bibitem [{\citenamefont {Sun}\ \emph {et~al.}(2015)\citenamefont {Sun},
  \citenamefont {Ruzsinszky},\ and\ \citenamefont {Perdew}}]{Sun2015}%
  \BibitemOpen
  \bibfield  {author} {\bibinfo {author} {\bibfnamefont {J.}~\bibnamefont
  {Sun}}, \bibinfo {author} {\bibfnamefont {A.}~\bibnamefont {Ruzsinszky}},\
  and\ \bibinfo {author} {\bibfnamefont {J.~P.}\ \bibnamefont {Perdew}},\
  }\href@noop {} {\bibfield  {journal} {\bibinfo  {journal} {Phys. Rev. Lett.}\
  }\textbf {\bibinfo {volume} {115}},\ \bibinfo {pages} {036402} (\bibinfo
  {year} {2015})}\BibitemShut {NoStop}%
\bibitem [{\citenamefont {Furness}\ \emph {et~al.}(2020)\citenamefont
  {Furness}, \citenamefont {Kaplan}, \citenamefont {Ning}, \citenamefont
  {Perdew},\ and\ \citenamefont {Sun}}]{Furness2020}%
  \BibitemOpen
  \bibfield  {author} {\bibinfo {author} {\bibfnamefont {J.~W.}\ \bibnamefont
  {Furness}}, \bibinfo {author} {\bibfnamefont {A.~D.}\ \bibnamefont {Kaplan}},
  \bibinfo {author} {\bibfnamefont {J.}~\bibnamefont {Ning}}, \bibinfo {author}
  {\bibfnamefont {J.~P.}\ \bibnamefont {Perdew}},\ and\ \bibinfo {author}
  {\bibfnamefont {J.}~\bibnamefont {Sun}},\ }\href@noop {} {\bibfield
  {journal} {\bibinfo  {journal} {J. Phys. Chem. Lett.}\ }\textbf {\bibinfo
  {volume} {11}},\ \bibinfo {pages} {8208} (\bibinfo {year}
  {2020})}\BibitemShut {NoStop}%
\bibitem [{\citenamefont {Menon}\ \emph {et~al.}(2021)\citenamefont {Menon},
  \citenamefont {Lysogorskiy}, \citenamefont {Rogal},\ and\ \citenamefont
  {Drautz}}]{Menon2021calphy}%
  \BibitemOpen
  \bibfield  {author} {\bibinfo {author} {\bibfnamefont {S.}~\bibnamefont
  {Menon}}, \bibinfo {author} {\bibfnamefont {Y.}~\bibnamefont {Lysogorskiy}},
  \bibinfo {author} {\bibfnamefont {J.}~\bibnamefont {Rogal}},\ and\ \bibinfo
  {author} {\bibfnamefont {R.}~\bibnamefont {Drautz}},\ }\href
  {https://doi.org/10.1103/PhysRevMaterials.5.103801} {\bibfield  {journal}
  {\bibinfo  {journal} {Phys. Rev. Mater.}\ }\textbf {\bibinfo {volume} {5}},\
  \bibinfo {pages} {103801} (\bibinfo {year} {2021})}\BibitemShut {NoStop}%
\bibitem [{\citenamefont {Bocklund}\ \emph {et~al.}(2019)\citenamefont
  {Bocklund}, \citenamefont {Otis}, \citenamefont {Egorov}, \citenamefont
  {Obaied}, \citenamefont {Roslyakova},\ and\ \citenamefont
  {Liu}}]{Bocklund2019ESPEI}%
  \BibitemOpen
  \bibfield  {author} {\bibinfo {author} {\bibfnamefont {B.}~\bibnamefont
  {Bocklund}}, \bibinfo {author} {\bibfnamefont {R.}~\bibnamefont {Otis}},
  \bibinfo {author} {\bibfnamefont {A.}~\bibnamefont {Egorov}}, \bibinfo
  {author} {\bibfnamefont {A.}~\bibnamefont {Obaied}}, \bibinfo {author}
  {\bibfnamefont {I.}~\bibnamefont {Roslyakova}},\ and\ \bibinfo {author}
  {\bibfnamefont {Z.-K.}\ \bibnamefont {Liu}},\ }\href
  {https://doi.org/10.1557/mrc.2019.59} {\bibfield  {journal} {\bibinfo
  {journal} {MRS Commun.}\ }\textbf {\bibinfo {volume} {9}},\ \bibinfo {pages}
  {618} (\bibinfo {year} {2019})}\BibitemShut {NoStop}%
\bibitem [{\citenamefont {Zhu}\ \emph {et~al.}(2025)\citenamefont {Zhu},
  \citenamefont {Sariturk},\ and\ \citenamefont
  {Arr{\'o}yave}}]{Zhu2025PhaseForge}%
  \BibitemOpen
  \bibfield  {author} {\bibinfo {author} {\bibfnamefont {S.}~\bibnamefont
  {Zhu}}, \bibinfo {author} {\bibfnamefont {D.}~\bibnamefont {Sariturk}},\ and\
  \bibinfo {author} {\bibfnamefont {R.}~\bibnamefont {Arr{\'o}yave}},\ }\href
  {https://doi.org/10.1038/s41524-025-01814-z} {\bibfield  {journal} {\bibinfo
  {journal} {npj Comput. Mater.}\ }\textbf {\bibinfo {volume} {11}},\ \bibinfo
  {pages} {340} (\bibinfo {year} {2025})}\BibitemShut {NoStop}%
\bibitem [{\citenamefont {Jain}\ \emph {et~al.}(2013)\citenamefont {Jain},
  \citenamefont {Ong}, \citenamefont {Hautier}, \citenamefont {Chen},
  \citenamefont {Richards}, \citenamefont {Dacek}, \citenamefont {Cholia},
  \citenamefont {Gunter}, \citenamefont {Skinner}, \citenamefont {Ceder},\ and\
  \citenamefont {Persson}}]{Jain2013}%
  \BibitemOpen
  \bibfield  {author} {\bibinfo {author} {\bibfnamefont {A.}~\bibnamefont
  {Jain}}, \bibinfo {author} {\bibfnamefont {S.~P.}\ \bibnamefont {Ong}},
  \bibinfo {author} {\bibfnamefont {G.}~\bibnamefont {Hautier}}, \bibinfo
  {author} {\bibfnamefont {W.}~\bibnamefont {Chen}}, \bibinfo {author}
  {\bibfnamefont {W.~D.}\ \bibnamefont {Richards}}, \bibinfo {author}
  {\bibfnamefont {S.}~\bibnamefont {Dacek}}, \bibinfo {author} {\bibfnamefont
  {S.}~\bibnamefont {Cholia}}, \bibinfo {author} {\bibfnamefont
  {D.}~\bibnamefont {Gunter}}, \bibinfo {author} {\bibfnamefont
  {D.}~\bibnamefont {Skinner}}, \bibinfo {author} {\bibfnamefont
  {G.}~\bibnamefont {Ceder}},\ and\ \bibinfo {author} {\bibfnamefont {K.~A.}\
  \bibnamefont {Persson}},\ }\href {https://doi.org/10.1063/1.4812323}
  {\bibfield  {journal} {\bibinfo  {journal} {APL Mater.}\ }\textbf {\bibinfo
  {volume} {1}},\ \bibinfo {pages} {011002} (\bibinfo {year}
  {2013})}\BibitemShut {NoStop}%
\bibitem [{\citenamefont {{Anthropic}}(2025)}]{ClaudeCode}%
  \BibitemOpen
  \bibfield  {author} {\bibinfo {author} {\bibnamefont {{Anthropic}}},\
  }\href@noop {} {\bibinfo {title} {Claude {Code}}},\ \bibinfo {howpublished}
  {\url{https://claude.com/claude-code}} (\bibinfo {year} {2025}),\ \bibinfo
  {note} {{AI} coding agent; Claude Opus 5.5, Claude Fable 5.2 and Claude Haiku
  5.5 used in this work}\BibitemShut {NoStop}%
\bibitem [{\citenamefont {Xue}\ and\ \citenamefont {Hong}(2024)}]{Xue2024MAPP}%
  \BibitemOpen
  \bibfield  {author} {\bibinfo {author} {\bibfnamefont {S.-D.}\ \bibnamefont
  {Xue}}\ and\ \bibinfo {author} {\bibfnamefont {Q.-J.}\ \bibnamefont {Hong}},\
  }\href {https://doi.org/10.3390/ma17174176} {\bibfield  {journal} {\bibinfo
  {journal} {Materials}\ }\textbf {\bibinfo {volume} {17}},\ \bibinfo {pages}
  {4176} (\bibinfo {year} {2024})}\BibitemShut {NoStop}%
\bibitem [{\citenamefont {Hong}\ \emph {et~al.}(2022)\citenamefont {Hong},
  \citenamefont {Ushakov}, \citenamefont {van~de Walle},\ and\ \citenamefont
  {Navrotsky}}]{Hong2022PNAS}%
  \BibitemOpen
  \bibfield  {author} {\bibinfo {author} {\bibfnamefont {Q.-J.}\ \bibnamefont
  {Hong}}, \bibinfo {author} {\bibfnamefont {S.~V.}\ \bibnamefont {Ushakov}},
  \bibinfo {author} {\bibfnamefont {A.}~\bibnamefont {van~de Walle}},\ and\
  \bibinfo {author} {\bibfnamefont {A.}~\bibnamefont {Navrotsky}},\ }\href@noop
  {} {\bibfield  {journal} {\bibinfo  {journal} {Proc. Natl Acad. Sci. USA}\
  }\textbf {\bibinfo {volume} {119}},\ \bibinfo {pages} {e2209630119} (\bibinfo
  {year} {2022})}\BibitemShut {NoStop}%
\bibitem [{\citenamefont {Becker}\ \emph {et~al.}(2014)\citenamefont {Becker},
  \citenamefont {{\AA}gren}, \citenamefont {Baricco}, \citenamefont {Chen},
  \citenamefont {Decterov}, \citenamefont {Kattner}, \citenamefont {Perepezko},
  \citenamefont {Pottlacher},\ and\ \citenamefont {Selleby}}]{Becker2014}%
  \BibitemOpen
  \bibfield  {author} {\bibinfo {author} {\bibfnamefont {C.~A.}\ \bibnamefont
  {Becker}}, \bibinfo {author} {\bibfnamefont {J.}~\bibnamefont {{\AA}gren}},
  \bibinfo {author} {\bibfnamefont {M.}~\bibnamefont {Baricco}}, \bibinfo
  {author} {\bibfnamefont {Q.}~\bibnamefont {Chen}}, \bibinfo {author}
  {\bibfnamefont {S.~A.}\ \bibnamefont {Decterov}}, \bibinfo {author}
  {\bibfnamefont {U.~R.}\ \bibnamefont {Kattner}}, \bibinfo {author}
  {\bibfnamefont {J.~H.}\ \bibnamefont {Perepezko}}, \bibinfo {author}
  {\bibfnamefont {G.~R.}\ \bibnamefont {Pottlacher}},\ and\ \bibinfo {author}
  {\bibfnamefont {M.}~\bibnamefont {Selleby}},\ }\href
  {https://doi.org/10.1002/pssb.201350149} {\bibfield  {journal} {\bibinfo
  {journal} {Phys. Status Solidi B}\ }\textbf {\bibinfo {volume} {251}},\
  \bibinfo {pages} {33} (\bibinfo {year} {2014})}\BibitemShut {NoStop}%
\bibitem [{\citenamefont {Morozov}(1966)}]{Morozov1966}%
  \BibitemOpen
  \bibfield  {author} {\bibinfo {author} {\bibfnamefont {V.~A.}\ \bibnamefont
  {Morozov}},\ }\href@noop {} {\bibfield  {journal} {\bibinfo  {journal}
  {Soviet Math. Dokl.}\ }\textbf {\bibinfo {volume} {7}},\ \bibinfo {pages}
  {414} (\bibinfo {year} {1966})}\BibitemShut {NoStop}%
\bibitem [{\citenamefont {Hong}(2026{\natexlab{b}})}]{minicalphad}%
  \BibitemOpen
  \bibfield  {author} {\bibinfo {author} {\bibfnamefont {Q.-J.}\ \bibnamefont
  {Hong}},\ }\href@noop {} {\bibinfo {title} {minicalphad: a compact {CALPHAD}
  equilibrium engine}} (\bibinfo {year} {2026}{\natexlab{b}}),\ \bibinfo {note}
  {{SLUSCHI-MAPP LLC}}\BibitemShut {NoStop}%
\bibitem [{\citenamefont {Otis}\ and\ \citenamefont {Liu}(2017)}]{Otis2017}%
  \BibitemOpen
  \bibfield  {author} {\bibinfo {author} {\bibfnamefont {R.}~\bibnamefont
  {Otis}}\ and\ \bibinfo {author} {\bibfnamefont {Z.-K.}\ \bibnamefont {Liu}},\
  }\href@noop {} {\bibfield  {journal} {\bibinfo  {journal} {J. Open Res.
  Softw.}\ }\textbf {\bibinfo {volume} {5}},\ \bibinfo {pages} {1} (\bibinfo
  {year} {2017})}\BibitemShut {NoStop}%
\bibitem [{\citenamefont {van~de Walle}\ \emph {et~al.}(2015)\citenamefont
  {van~de Walle}, \citenamefont {Hong}, \citenamefont {Kadkhodaei},\ and\
  \citenamefont {Sun}}]{vandeWalle2015}%
  \BibitemOpen
  \bibfield  {author} {\bibinfo {author} {\bibfnamefont {A.}~\bibnamefont
  {van~de Walle}}, \bibinfo {author} {\bibfnamefont {Q.-J.}\ \bibnamefont
  {Hong}}, \bibinfo {author} {\bibfnamefont {S.}~\bibnamefont {Kadkhodaei}},\
  and\ \bibinfo {author} {\bibfnamefont {R.}~\bibnamefont {Sun}},\ }\href
  {https://doi.org/10.1038/ncomms8559} {\bibfield  {journal} {\bibinfo
  {journal} {Nat. Commun.}\ }\textbf {\bibinfo {volume} {6}},\ \bibinfo {pages}
  {7559} (\bibinfo {year} {2015})}\BibitemShut {NoStop}%
\bibitem [{\citenamefont {Chen}\ \emph {et~al.}(2025)\citenamefont {Chen},
  \citenamefont {Hong}, \citenamefont {Navrotsky},\ and\ \citenamefont {van~de
  Walle}}]{ChenH2025}%
  \BibitemOpen
  \bibfield  {author} {\bibinfo {author} {\bibfnamefont {H.}~\bibnamefont
  {Chen}}, \bibinfo {author} {\bibfnamefont {Q.-J.}\ \bibnamefont {Hong}},
  \bibinfo {author} {\bibfnamefont {A.}~\bibnamefont {Navrotsky}},\ and\
  \bibinfo {author} {\bibfnamefont {A.}~\bibnamefont {van~de Walle}},\ }\href
  {https://doi.org/10.1016/j.calphad.2025.102869} {\bibfield  {journal}
  {\bibinfo  {journal} {Calphad}\ }\textbf {\bibinfo {volume} {91}},\ \bibinfo
  {pages} {102869} (\bibinfo {year} {2025})}\BibitemShut {NoStop}%
\bibitem [{\citenamefont {Dinsdale}(1991)}]{Dinsdale1991}%
  \BibitemOpen
  \bibfield  {author} {\bibinfo {author} {\bibfnamefont {A.~T.}\ \bibnamefont
  {Dinsdale}},\ }\href@noop {} {\bibfield  {journal} {\bibinfo  {journal}
  {Calphad}\ }\textbf {\bibinfo {volume} {15}},\ \bibinfo {pages} {317}
  (\bibinfo {year} {1991})}\BibitemShut {NoStop}%
\bibitem [{\citenamefont {Massalski}(1990)}]{Massalski1990}%
  \BibitemOpen
  \bibinfo {editor} {\bibfnamefont {T.~B.}\ \bibnamefont {Massalski}},\ ed.,\
  \href@noop {} {\emph {\bibinfo {title} {Binary Alloy Phase Diagrams}}},\
  \bibinfo {edition} {2nd}\ ed.\ (\bibinfo  {publisher} {ASM International},\
  \bibinfo {address} {Materials Park, OH},\ \bibinfo {year} {1990})\BibitemShut
  {NoStop}%
\bibitem [{\citenamefont {Smith}(1989)}]{Smith1989}%
  \BibitemOpen
  \bibinfo {editor} {\bibfnamefont {J.~F.}\ \bibnamefont {Smith}},\ ed.,\
  \href@noop {} {\emph {\bibinfo {title} {Phase Diagrams of Binary Vanadium
  Alloys}}}\ (\bibinfo  {publisher} {ASM International},\ \bibinfo {address}
  {Metals Park, OH},\ \bibinfo {year} {1989})\BibitemShut {NoStop}%
\bibitem [{\citenamefont {Hallstedt}(2025)}]{Hallstedt2025}%
  \BibitemOpen
  \bibfield  {author} {\bibinfo {author} {\bibfnamefont {B.}~\bibnamefont
  {Hallstedt}},\ }\href {https://doi.org/10.1016/j.calphad.2025.102833}
  {\bibfield  {journal} {\bibinfo  {journal} {Calphad}\ }\textbf {\bibinfo
  {volume} {89}},\ \bibinfo {pages} {102833} (\bibinfo {year}
  {2025})}\BibitemShut {NoStop}%
\bibitem [{\citenamefont {Murray}(1987)}]{Murray1987}%
  \BibitemOpen
  \bibinfo {editor} {\bibfnamefont {J.~L.}\ \bibnamefont {Murray}},\ ed.,\
  \href@noop {} {\emph {\bibinfo {title} {Phase Diagrams of Binary Titanium
  Alloys}}}\ (\bibinfo  {publisher} {ASM International},\ \bibinfo {address}
  {Metals Park, OH},\ \bibinfo {year} {1987})\BibitemShut {NoStop}%
\bibitem [{\citenamefont {Okamoto}\ and\ \citenamefont
  {Massalski}(1987)}]{Okamoto1987}%
  \BibitemOpen
  \bibinfo {editor} {\bibfnamefont {H.}~\bibnamefont {Okamoto}}\ and\ \bibinfo
  {editor} {\bibfnamefont {T.~B.}\ \bibnamefont {Massalski}},\ eds.,\
  \href@noop {} {\emph {\bibinfo {title} {Phase Diagrams of Binary Gold
  Alloys}}}\ (\bibinfo  {publisher} {ASM International},\ \bibinfo {address}
  {Metals Park, OH},\ \bibinfo {year} {1987})\BibitemShut {NoStop}%
\bibitem [{\citenamefont {Zhang}\ \emph {et~al.}(2001)\citenamefont {Zhang},
  \citenamefont {Liu},\ and\ \citenamefont {Jin}}]{Zhang2001NbTi}%
  \BibitemOpen
  \bibfield  {author} {\bibinfo {author} {\bibfnamefont {Y.}~\bibnamefont
  {Zhang}}, \bibinfo {author} {\bibfnamefont {H.}~\bibnamefont {Liu}},\ and\
  \bibinfo {author} {\bibfnamefont {Z.}~\bibnamefont {Jin}},\ }\href@noop {}
  {\bibfield  {journal} {\bibinfo  {journal} {Calphad}\ }\textbf {\bibinfo
  {volume} {25}},\ \bibinfo {pages} {305} (\bibinfo {year} {2001})}\BibitemShut
  {NoStop}%
\bibitem [{\citenamefont {J{\"o}nsson}(1996)}]{Jonsson1996TiW}%
  \BibitemOpen
  \bibfield  {author} {\bibinfo {author} {\bibfnamefont {S.}~\bibnamefont
  {J{\"o}nsson}},\ }\href@noop {} {\bibfield  {journal} {\bibinfo  {journal}
  {Z. Metallkd.}\ }\textbf {\bibinfo {volume} {87}},\ \bibinfo {pages} {784}
  (\bibinfo {year} {1996})}\BibitemShut {NoStop}%
\bibitem [{\citenamefont {an~Mey}(1992)}]{anMey1992CuNi}%
  \BibitemOpen
  \bibfield  {author} {\bibinfo {author} {\bibfnamefont {S.}~\bibnamefont
  {an~Mey}},\ }\href@noop {} {\bibfield  {journal} {\bibinfo  {journal}
  {Calphad}\ }\textbf {\bibinfo {volume} {16}},\ \bibinfo {pages} {255}
  (\bibinfo {year} {1992})}\BibitemShut {NoStop}%
\bibitem [{\citenamefont {Redlich}\ and\ \citenamefont
  {Kister}(1948)}]{Redlich1948}%
  \BibitemOpen
  \bibfield  {author} {\bibinfo {author} {\bibfnamefont {O.}~\bibnamefont
  {Redlich}}\ and\ \bibinfo {author} {\bibfnamefont {A.~T.}\ \bibnamefont
  {Kister}},\ }\href@noop {} {\bibfield  {journal} {\bibinfo  {journal} {Ind.
  Eng. Chem.}\ }\textbf {\bibinfo {volume} {40}},\ \bibinfo {pages} {345}
  (\bibinfo {year} {1948})}\BibitemShut {NoStop}%
\bibitem [{\citenamefont {Kingsbury}\ \emph {et~al.}(2022)\citenamefont
  {Kingsbury}, \citenamefont {Rosen}, \citenamefont {Gupta}, \citenamefont
  {Munro}, \citenamefont {Ong}, \citenamefont {Jain}, \citenamefont
  {Dwaraknath}, \citenamefont {Horton},\ and\ \citenamefont
  {Persson}}]{Kingsbury2022}%
  \BibitemOpen
  \bibfield  {author} {\bibinfo {author} {\bibfnamefont {R.~S.}\ \bibnamefont
  {Kingsbury}}, \bibinfo {author} {\bibfnamefont {A.~S.}\ \bibnamefont
  {Rosen}}, \bibinfo {author} {\bibfnamefont {A.~S.}\ \bibnamefont {Gupta}},
  \bibinfo {author} {\bibfnamefont {J.~M.}\ \bibnamefont {Munro}}, \bibinfo
  {author} {\bibfnamefont {S.~P.}\ \bibnamefont {Ong}}, \bibinfo {author}
  {\bibfnamefont {A.}~\bibnamefont {Jain}}, \bibinfo {author} {\bibfnamefont
  {S.}~\bibnamefont {Dwaraknath}}, \bibinfo {author} {\bibfnamefont {M.~K.}\
  \bibnamefont {Horton}},\ and\ \bibinfo {author} {\bibfnamefont {K.~A.}\
  \bibnamefont {Persson}},\ }\href {https://doi.org/10.1038/s41524-022-00881-w}
  {\bibfield  {journal} {\bibinfo  {journal} {npj Comput. Mater.}\ }\textbf
  {\bibinfo {volume} {8}},\ \bibinfo {pages} {195} (\bibinfo {year}
  {2022})}\BibitemShut {NoStop}%
\bibitem [{\citenamefont {Ansara}\ \emph {et~al.}(1998)\citenamefont {Ansara},
  \citenamefont {Dinsdale},\ and\ \citenamefont {Rand}}]{COST507}%
  \BibitemOpen
  \bibinfo {editor} {\bibfnamefont {I.}~\bibnamefont {Ansara}}, \bibinfo
  {editor} {\bibfnamefont {A.~T.}\ \bibnamefont {Dinsdale}},\ and\ \bibinfo
  {editor} {\bibfnamefont {M.~H.}\ \bibnamefont {Rand}},\ eds.,\ \href@noop {}
  {\emph {\bibinfo {title} {{COST 507}: Thermochemical Database for Light Metal
  Alloys}}},\ Vol.~\bibinfo {volume} {2}\ (\bibinfo  {publisher} {European
  Commission},\ \bibinfo {address} {Luxembourg},\ \bibinfo {year} {1998})\
  \bibinfo {note} {{EUR} 18499}\BibitemShut {NoStop}%
\bibitem [{\citenamefont {Bolcavage}\ and\ \citenamefont
  {Kattner}(1996)}]{Bolcavage1996NbNi}%
  \BibitemOpen
  \bibfield  {author} {\bibinfo {author} {\bibfnamefont {A.}~\bibnamefont
  {Bolcavage}}\ and\ \bibinfo {author} {\bibfnamefont {U.~R.}\ \bibnamefont
  {Kattner}},\ }\href@noop {} {\bibfield  {journal} {\bibinfo  {journal} {J.
  Phase Equilib.}\ }\textbf {\bibinfo {volume} {17}},\ \bibinfo {pages} {92}
  (\bibinfo {year} {1996})}\BibitemShut {NoStop}%
\bibitem [{\citenamefont {Bellen}\ \emph {et~al.}(1996)\citenamefont {Bellen},
  \citenamefont {Hari~Kumar},\ and\ \citenamefont {Wollants}}]{Bellen1996NiTi}%
  \BibitemOpen
  \bibfield  {author} {\bibinfo {author} {\bibfnamefont {P.}~\bibnamefont
  {Bellen}}, \bibinfo {author} {\bibfnamefont {K.~C.}\ \bibnamefont
  {Hari~Kumar}},\ and\ \bibinfo {author} {\bibfnamefont {P.}~\bibnamefont
  {Wollants}},\ }\href@noop {} {\bibfield  {journal} {\bibinfo  {journal} {Z.
  Metallkd.}\ }\textbf {\bibinfo {volume} {87}},\ \bibinfo {pages} {972}
  (\bibinfo {year} {1996})}\BibitemShut {NoStop}%
\bibitem [{\citenamefont {Dupin}\ \emph {et~al.}(2001)\citenamefont {Dupin},
  \citenamefont {Ansara},\ and\ \citenamefont {Sundman}}]{Dupin2001AlNi}%
  \BibitemOpen
  \bibfield  {author} {\bibinfo {author} {\bibfnamefont {N.}~\bibnamefont
  {Dupin}}, \bibinfo {author} {\bibfnamefont {I.}~\bibnamefont {Ansara}},\ and\
  \bibinfo {author} {\bibfnamefont {B.}~\bibnamefont {Sundman}},\ }\href@noop
  {} {\bibfield  {journal} {\bibinfo  {journal} {Calphad}\ }\textbf {\bibinfo
  {volume} {25}},\ \bibinfo {pages} {279} (\bibinfo {year} {2001})}\BibitemShut
  {NoStop}%
\bibitem [{\citenamefont {Hong}(2021)}]{Hong2021MAPP}%
  \BibitemOpen
  \bibfield  {author} {\bibinfo {author} {\bibfnamefont {Q.-J.}\ \bibnamefont
  {Hong}},\ }\href@noop {} {\bibinfo {title} {A melting temperature database
  and a neural network model for melting temperature prediction}} (\bibinfo
  {year} {2021}),\ \Eprint {https://arxiv.org/abs/2110.10748}
  {arXiv:2110.10748} \BibitemShut {NoStop}%
\bibitem [{\citenamefont {van~de Walle}\ and\ \citenamefont
  {Hong}(2019)}]{vandeWalle2019JPED}%
  \BibitemOpen
  \bibfield  {author} {\bibinfo {author} {\bibfnamefont {A.}~\bibnamefont
  {van~de Walle}}\ and\ \bibinfo {author} {\bibfnamefont {Q.}~\bibnamefont
  {Hong}},\ }\href {https://doi.org/10.1007/s11669-019-00711-5} {\bibfield
  {journal} {\bibinfo  {journal} {J. Phase Equilib. Diffus.}\ }\textbf
  {\bibinfo {volume} {40}},\ \bibinfo {pages} {170} (\bibinfo {year}
  {2019})}\BibitemShut {NoStop}%
\bibitem [{\citenamefont {Deng}\ \emph {et~al.}(2024)\citenamefont {Deng},
  \citenamefont {Choi}, \citenamefont {Zhong}, \citenamefont {Riebesell},
  \citenamefont {Anand}, \citenamefont {Li}, \citenamefont {Jun}, \citenamefont
  {Persson},\ and\ \citenamefont {Ceder}}]{Deng2024}%
  \BibitemOpen
  \bibfield  {author} {\bibinfo {author} {\bibfnamefont {B.}~\bibnamefont
  {Deng}}, \bibinfo {author} {\bibfnamefont {Y.}~\bibnamefont {Choi}}, \bibinfo
  {author} {\bibfnamefont {P.}~\bibnamefont {Zhong}}, \bibinfo {author}
  {\bibfnamefont {J.}~\bibnamefont {Riebesell}}, \bibinfo {author}
  {\bibfnamefont {S.}~\bibnamefont {Anand}}, \bibinfo {author} {\bibfnamefont
  {Z.}~\bibnamefont {Li}}, \bibinfo {author} {\bibfnamefont {K.}~\bibnamefont
  {Jun}}, \bibinfo {author} {\bibfnamefont {K.~A.}\ \bibnamefont {Persson}},\
  and\ \bibinfo {author} {\bibfnamefont {G.}~\bibnamefont {Ceder}},\
  }\href@noop {} {\bibinfo {title} {Overcoming systematic softening in
  universal machine learning interatomic potentials by fine-tuning}} (\bibinfo
  {year} {2024}),\ \Eprint {https://arxiv.org/abs/2405.07105}
  {arXiv:2405.07105} \BibitemShut {NoStop}%
\bibitem [{\citenamefont {Thompson}\ \emph {et~al.}(2022)\citenamefont
  {Thompson}, \citenamefont {Aktulga}, \citenamefont {Berger} \emph
  {et~al.}}]{Thompson2022}%
  \BibitemOpen
  \bibfield  {author} {\bibinfo {author} {\bibfnamefont {A.~P.}\ \bibnamefont
  {Thompson}}, \bibinfo {author} {\bibfnamefont {H.~M.}\ \bibnamefont
  {Aktulga}}, \bibinfo {author} {\bibfnamefont {R.}~\bibnamefont {Berger}},
  \emph {et~al.},\ }\href {https://doi.org/10.1016/j.cpc.2021.108171}
  {\bibfield  {journal} {\bibinfo  {journal} {Comput. Phys. Commun.}\ }\textbf
  {\bibinfo {volume} {271}},\ \bibinfo {pages} {108171} (\bibinfo {year}
  {2022})}\BibitemShut {NoStop}%
\bibitem [{\citenamefont {Kresse}\ and\ \citenamefont
  {Furthm{\"u}ller}(1996)}]{Kresse1996}%
  \BibitemOpen
  \bibfield  {author} {\bibinfo {author} {\bibfnamefont {G.}~\bibnamefont
  {Kresse}}\ and\ \bibinfo {author} {\bibfnamefont {J.}~\bibnamefont
  {Furthm{\"u}ller}},\ }\href {https://doi.org/10.1103/PhysRevB.54.11169}
  {\bibfield  {journal} {\bibinfo  {journal} {Phys. Rev. B}\ }\textbf {\bibinfo
  {volume} {54}},\ \bibinfo {pages} {11169} (\bibinfo {year}
  {1996})}\BibitemShut {NoStop}%
\bibitem [{\citenamefont {Kresse}\ and\ \citenamefont
  {Joubert}(1999)}]{KresseJoubert1999}%
  \BibitemOpen
  \bibfield  {author} {\bibinfo {author} {\bibfnamefont {G.}~\bibnamefont
  {Kresse}}\ and\ \bibinfo {author} {\bibfnamefont {D.}~\bibnamefont
  {Joubert}},\ }\href {https://doi.org/10.1103/PhysRevB.59.1758} {\bibfield
  {journal} {\bibinfo  {journal} {Phys. Rev. B}\ }\textbf {\bibinfo {volume}
  {59}},\ \bibinfo {pages} {1758} (\bibinfo {year} {1999})}\BibitemShut
  {NoStop}%
\bibitem [{\citenamefont {Hyv{\"a}rinen}\ and\ \citenamefont
  {Oja}(2000)}]{HyvarinenOja2000}%
  \BibitemOpen
  \bibfield  {author} {\bibinfo {author} {\bibfnamefont {A.}~\bibnamefont
  {Hyv{\"a}rinen}}\ and\ \bibinfo {author} {\bibfnamefont {E.}~\bibnamefont
  {Oja}},\ }\href {https://doi.org/10.1016/S0893-6080(00)00026-5} {\bibfield
  {journal} {\bibinfo  {journal} {Neural Netw.}\ }\textbf {\bibinfo {volume}
  {13}},\ \bibinfo {pages} {411} (\bibinfo {year} {2000})}\BibitemShut
  {NoStop}%
\bibitem [{\citenamefont {Hillert}\ and\ \citenamefont
  {Jarl}(1978)}]{Hillert1978}%
  \BibitemOpen
  \bibfield  {author} {\bibinfo {author} {\bibfnamefont {M.}~\bibnamefont
  {Hillert}}\ and\ \bibinfo {author} {\bibfnamefont {M.}~\bibnamefont {Jarl}},\
  }\href@noop {} {\bibfield  {journal} {\bibinfo  {journal} {Calphad}\ }\textbf
  {\bibinfo {volume} {2}},\ \bibinfo {pages} {227} (\bibinfo {year}
  {1978})}\BibitemShut {NoStop}%
\bibitem [{\citenamefont {Nocedal}\ and\ \citenamefont
  {Wright}(2006)}]{Nocedal2006}%
  \BibitemOpen
  \bibfield  {author} {\bibinfo {author} {\bibfnamefont {J.}~\bibnamefont
  {Nocedal}}\ and\ \bibinfo {author} {\bibfnamefont {S.~J.}\ \bibnamefont
  {Wright}},\ }\href@noop {} {\emph {\bibinfo {title} {Numerical
  Optimization}}},\ \bibinfo {edition} {2nd}\ ed.\ (\bibinfo  {publisher}
  {Springer},\ \bibinfo {address} {New York},\ \bibinfo {year}
  {2006})\BibitemShut {NoStop}%
\bibitem [{\citenamefont {Tikhonov}\ and\ \citenamefont
  {Arsenin}(1977)}]{Tikhonov1977}%
  \BibitemOpen
  \bibfield  {author} {\bibinfo {author} {\bibfnamefont {A.~N.}\ \bibnamefont
  {Tikhonov}}\ and\ \bibinfo {author} {\bibfnamefont {V.~Y.}\ \bibnamefont
  {Arsenin}},\ }\href@noop {} {\emph {\bibinfo {title} {Solutions of Ill-Posed
  Problems}}}\ (\bibinfo  {publisher} {Winston},\ \bibinfo {address}
  {Washington, DC},\ \bibinfo {year} {1977})\BibitemShut {NoStop}%
\end{thebibliography}%

\clearpage
\onecolumngrid
\pagestyle{empty}
\sipage{1}
\sipage{2}
\sipage{3}
\sipage{4}
\sipage{5}
\sipage{6}
\sipage{7}
\sipage{8}
\sipage{9}
\sipage{10}
\sipage{11}
\sipage{12}
\sipage{13}
\sipage{14}
\sipage{15}
\sipage{16}
\sipage{17}
\sipage{18}
\sipage{19}
\sipage{20}
\sipage{21}
\sipage{22}
\sipage{23}
\sipage{24}
\sipage{25}
\sipage{26}
\sipage{27}
\sipage{28}
\sipage{29}
\sipage{30}
\sipage{31}
\sipage{32}
\sipage{33}
\sipage{34}
\sipage{35}
\sipage{36}
\sipage{37}
\sipage{38}
\sipage{39}
\sipage{40}
\sipage{41}
\sipage{42}
\sipage{43}
\sipage{44}
\sipage{45}
\sipage{46}
\sipage{47}
\sipage{48}
\sipage{49}
\sipage{50}
\sipage{51}
\sipage{52}
\sipage{53}
\sipage{54}
\sipage{55}
\sipage{56}
\sipage{57}
\sipage{58}
\sipage{59}
\sipage{60}
\sipage{61}
\sipage{62}
\sipage{63}
\sipage{64}
\sipage{65}
\sipage{66}
\sipage{67}
\sipage{68}
\sipage{69}
\sipage{70}
\sipage{71}
\sipage{72}
\sipage{73}
\sipage{74}
\sipage{75}
\sipage{76}
\sipage{77}
\sipage{78}
\sipage{79}
\sipage{80}
\sipage{81}
\sipage{82}
\sipage{83}
\sipage{84}
\sipage{85}
\sipage{86}
\sipage{87}
\sipage{88}
\sipage{89}
\sipage{90}
\sipage{91}
\sipage{92}
\sipage{93}
\sipage{94}
\sipage{95}
\sipage{96}
\sipage{97}
\sipage{98}
\sipage{99}
\sipage{100}
\sipage{101}
\sipage{102}
\sipage{103}
\sipage{104}
\sipage{105}
\sipage{106}
\sipage{107}
\sipage{108}
\sipage{109}
\sipage{110}
\sipage{111}
\sipage{112}
\sipage{113}
\sipage{114}
\sipage{115}
\sipage{116}
\sipage{117}
\sipage{118}
\sipage{119}
\sipage{120}
\sipage{121}
\sipage{122}
\sipage{123}
\sipage{124}
\sipage{125}
\sipage{126}
\sipage{127}
\sipage{128}
\sipage{129}
\sipage{130}
\sipage{131}
\sipage{132}
\sipage{133}
\sipage{134}
\sipage{135}
\sipage{136}
\sipage{137}
\sipage{138}
\sipage{139}
\sipage{140}
\sipage{141}
\sipage{142}
\sipage{143}
\sipage{144}
\sipage{145}
\sipage{146}
\sipage{147}
\sipage{148}
\sipage{149}
\sipage{150}
\sipage{151}
\sipage{152}
\sipage{153}
\sipage{154}
\sipage{155}
\sipage{156}
\sipage{157}
\sipage{158}
\sipage{159}
\sipage{160}
\sipage{161}
\sipage{162}
\sipage{163}
\sipage{164}
\sipage{165}
\sipage{166}
\sipage{167}
\sipage{168}
\sipage{169}
\sipage{170}
\sipage{171}
\sipage{172}
\sipage{173}
\sipage{174}
\sipage{175}
\sipage{176}
\sipage{177}
\sipage{178}
\sipage{179}
\sipage{180}
\sipage{181}
\sipage{182}
\sipage{183}
\sipage{184}
\sipage{185}
\sipage{186}
\sipage{187}
\sipage{188}
\sipage{189}
\sipage{190}
\sipage{191}
\sipage{192}
\sipage{193}
\sipage{194}
\sipage{195}
\sipage{196}
\sipage{197}
\sipage{198}
\sipage{199}
\sipage{200}
\sipage{201}
\sipage{202}
\sipage{203}
\sipage{204}
\sipage{205}
\sipage{206}
\sipage{207}
\sipage{208}
\sipage{209}
\sipage{210}
\sipage{211}
\sipage{212}
\sipage{213}
\sipage{214}
\sipage{215}
\sipage{216}
\sipage{217}
\sipage{218}
\sipage{219}
\sipage{220}
\sipage{221}
\sipage{222}
\sipage{223}
\sipage{224}
\sipage{225}
\sipage{226}
\sipage{227}
\sipage{228}
\sipage{229}
\sipage{230}
\sipage{231}
\sipage{232}
\sipage{233}
\sipage{234}
\sipage{235}
\sipage{236}
\sipage{237}
\sipage{238}
\sipage{239}
\sipage{240}
\sipage{241}
\sipage{242}
\sipage{243}
\clearpage

\end{document}